\pdfoutput=1
\documentclass[aps,prl,twocolumn,floatfix,nofootinbib,longbibliography,amsmath,amssymb]{revtex4-2}

\usepackage[T1]{fontenc}
\usepackage[utf8]{inputenc}
\usepackage{lmodern,microtype}
\usepackage{amsthm,mathtools,bm}
\usepackage{graphicx,booktabs}
\usepackage{xcolor}
\usepackage{tikz}
\usetikzlibrary{arrows.meta,positioning,fit,backgrounds,calc}
\usepackage{quantikz}
\usepackage[colorlinks=true,linkcolor=blue!45!black,citecolor=blue!45!black,urlcolor=blue!45!black]{hyperref}
\usepackage[nameinlink,capitalise]{cleveref}
\makeatletter\g@addto@macro{\UrlBreaks}{\do\-}\makeatother
\crefname{equation}{Eq.}{Eqs.}\Crefname{equation}{Equation}{Equations}
\crefname{figure}{Fig.}{Figs.}\Crefname{figure}{Fig.}{Figs.}
\crefname{section}{Sec.}{Secs.}\Crefname{section}{Section}{Sections}
\crefname{appendix}{Appendix}{Appendices}\Crefname{appendix}{Appendix}{Appendices}
\crefname{table}{Table}{Tables}\Crefname{table}{Table}{Tables}
\crefname{supp}{Sec.}{Secs.}\Crefname{supp}{Section}{Sections}

\definecolor{dblue}{HTML}{2F6DB3}
\definecolor{dred}{HTML}{C9453E}
\definecolor{dgrey}{HTML}{8E8E8E}
\definecolor{ink}{HTML}{222222}

\usetikzlibrary{decorations.pathreplacing}
\definecolor{cblue}{HTML}{A9CCE8}
\definecolor{cgreen}{HTML}{A8DDBF}
\definecolor{corange}{HTML}{F4CF8A}
\definecolor{cthermal}{HTML}{F0B9B4}
\tikzset{
  cline/.style={draw=ink, line width=0.45pt},
  cwire/.style={draw=ink, line width=0.45pt},
  cflag/.style={draw=ink!40, line width=0.45pt},
  cbox/.style={draw=ink, fill=white, line width=0.45pt, minimum size=0.36cm,
    inner sep=0pt, font=\scriptsize, text=ink},
  cbandfill/.style={fill=black!6},
  clabel/.style={font=\footnotesize, text=ink, inner sep=1.5pt},
  csub/.style={font=\scriptsize, text=ink, inner sep=1.5pt},
  cmeter/.pic={
    \node[cbox] at (0,0) {};
    \draw[line width=0.4pt, draw=ink] (-0.115cm,-0.07cm)
      arc[start angle=150, end angle=30, radius=0.133cm];
    \draw[line width=0.4pt, draw=ink] (0,-0.09cm)--(0.085cm,0.105cm);
  },
}

\theoremstyle{plain}
\newtheorem{conjecture}{Conjecture}
\crefname{conjecture}{Conjecture}{Conjectures}\Crefname{conjecture}{Conjecture}{Conjectures}

\providecommand{\ket}{}\renewcommand{\ket}[1]{\lvert #1\rangle}
\providecommand{\bra}{}\renewcommand{\bra}[1]{\langle #1\rvert}
\newcommand{\Tr}{\operatorname{Tr}}
\newcommand{\TV}{\operatorname{TV}}
\newcommand{\KL}{\operatorname{KL}}
\newcommand{\E}{\mathbb E}
\newcommand{\Prob}{\mathbb P}
\newcommand{\Unif}{\mathrm{Unif}}

\newcommand{\ii}{\mathrm i}
\newcommand{\eps}{\varepsilon}
\newcommand{\mt}{\tilde m}

\newcommand{\qt}{\tilde q}

\newcommand{\rh}{\tilde r}

\newcommand{\Fpi}{\mathcal F_{\pi/8}}
\newcommand{\Fsp}{\mathcal F_{\mathrm{sp}}}
\DeclareMathOperator{\diag}{diag}
\begin{document}

\title{Trained classically, deployed on 100-qubit processors: quantum generative models for spin-ensemble thermometry}
\author{Oleksandr Kyriienko}
\affiliation{School of Mathematical and Physical Sciences, University of Sheffield, Sheffield S3 7RH, United Kingdom}
\date{\today}
\begin{abstract}
We propose a quantum generative model that is trained efficiently in total variation distance on probability distributions of interacting spin ensembles. We consider the thermal state of an effective Hamiltonian dressed by a dynamical sequence that corresponds to an instantaneous quantum polynomial-time (IQP) circuit. We show that all spin occupations are learned to high accuracy through a closed-form relation, with guarantees for the full distribution. We demonstrate that datasets can be augmented by deploying the learned model on quantum processors at scale. Running circuits with up to $102$ superconducting qubits, we generate $10^6$ samples within about ten seconds of cloud runtime and recover all $102$ occupations to within $0.004$ in the root mean square. From the dynamics of $100$ interacting qubits we also learn $153$ couplings with a median error of $5\%$. Classical samplers do not keep up at larger scale. For IQP graphs of degree $20$ on $100$ qubits we estimate that exact sampling of $10^4$ bitstrings takes $16$ years on an exascale computer, and spoofers fitted to low-order correlations stay at a total variation distance of $0.3$ from a $24$-qubit model at occupations of one percent. We propose applications in which a model learned with few shots from real molecular or spin ensembles generates larger synthetic datasets and predicts unmeasured correlations and rare collective events, from nuclear-spin thermometry to the characterization of defects.
\end{abstract}

\maketitle
\setlength{\parskip}{0pt}

\emph{Introduction.}---Quantum generative modeling has grown into a major area of quantum machine learning~\cite{Benedetti2019rev,benedetti,rudolph,huanggen}, motivated by the sampling advantages of quantum circuits~\cite{shepherdbremner,bjs,bms16,Arute2019,hangleitereisert,martiel}. The models are typically based on projective measurements of a parameterized circuit, $x \sim p(x)=|\langle x |\hat{U}_\theta|\mathbf 0\rangle|^2$, which leads to samplers of the quantum circuit Born machine type~\cite{liuwang,benedetti,coyle,bakograph,salavrakos}.
\begin{figure*}[t]
  \centering
  \includegraphics[width=\textwidth]{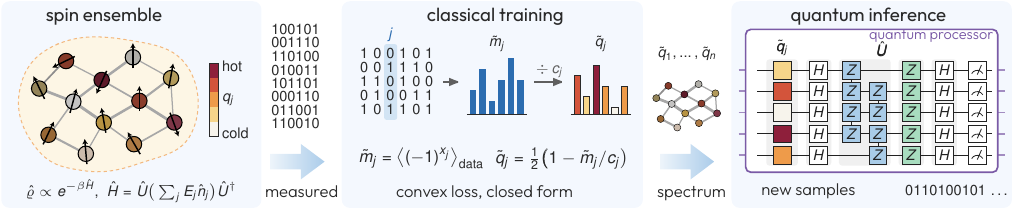}
  \caption{\textbf{Model and workflow.} Left: interacting spins in the thermal state $\hat\varrho$ of a dressed Hamiltonian $\hat H$, with unknown occupations $q_j$ (colors), are measured and return bitstrings. Center: classical training divides one average per qubit by a coefficient $c_j$ set by the couplings in the IQP sequence, and returns the spectrum without running a circuit. Right: a quantum processor prepares input bits drawn with the learned occupations, applies the same circuit $\hat U$, and generates new samples.}
  \label{fig:workflow}
\end{figure*}
Other examples include expectation-value samplers~\cite{Romero2021,barthe,shenevs,hirviniemi} and quantum quantile learning~\cite{paine}. To train quantum generative models (QGMs), different methods were proposed, including quantum generative adversarial networks~\cite{lloydgan,zoufal,Zeng2019,Chang2021,sedrakyan,bacarreza}, training on the maximum mean discrepancy (MMD)~\cite{liuwang,coyle,rudolph}, spectral models with differentiable quantum generative modeling~\cite{dqgm,tuysuz}, and correlation-based training~\cite{herrero,le}.

While learning is typically based on empirical statistics, sampling requires inversion or rejection, and the complexity of training can be separated from that of inference. This was noted for instantaneous quantum polynomial-time (IQP) and forrelation-type circuits~\cite{kasture}, and developed into the train classically, deploy quantumly (TCDQ) approach at scale~\cite{recio,ballo}, where the MMD loss is trained on classical estimates of expectation values~\cite{recio,vandennest,kurkin,kurkinhidden}. Other architectures followed, including quantum spectral models~\cite{tuysuz,huangspectral}, trainable shallow circuits~\cite{huanggen}, and fermionic~\cite{bako} and bosonic~\cite{kolarovszki,kurkinboson,gottlieb,rubioperez} Born machines. Some models become trainable once they have a hidden-visible structure~\cite{tuysuzqbm,demidik} or mimic quantum Boltzmann machines~\cite{amin,coopmans}. Training at scale is often hindered~\cite{Larocca2025,lerch}, however, by a loss that is not faithful, such as an MMD that weights only
correlations of low order~\cite{rudolph,herrero,dunjko}. Recent work shows that classical spoofers then offer scalable alternatives to a model trained on a part of the correlations~\cite{crognaletti,herbst,kurkinadv}.

Many of these models target simple classical distributions, and practical advantages with QGMs are still out of reach~\cite{liuccm}, despite proofs of sampling hardness~\cite{huanggen,liucert}. It remains open what to learn, what to sample, and where classical surrogates such as tensor networks~\cite{napp,graykourtis}, Bernoulli mixtures and Pauli-propagation samplers~\cite{crognaletti,paulipropagation} struggle. In this work, we point in this direction. We draw inspiration from the hardness of Gibbs sampling at constant temperature established by Rajakumar and Watson~\cite{rw} and from the idea of learning hidden single-particle spectra~\cite{chapman2026}. Can effective Gibbs states be trained efficiently? We identify a setting in which they can. For thermal states of spins dressed by an IQP circuit, single-qubit averages of the data give all thermal occupations in closed form (hence, trained classically), with two-sided bounds on the total variation distance (TVD). Training thus requires no joint record of the spins, and the learned model predicts collective statistics that the data resolve poorly, such as correlations of high order and rare configurations. We deploy the learned model quantumly on cloud-based superconducting processors with up to $102$ qubits. We show that classical sampling becomes costly on graphs with long-range gates, and that spoofers fall short at low occupation. The proposed approach can be used for thermometry of spin ensembles and to infer the couplings of $100$-qubit systems from their dynamics.

\emph{Model.}---We consider $n$ qubits with the single-particle Hamiltonian $\hat H_0=\sum_jE_j\hat n_j$, where $\hat n_j=\ket1\bra1_j$. Its Gibbs state $\hat\varrho_0=e^{-\beta\hat H_0}/\mathcal{Z}$ at inverse temperature $\beta$ is a
product state, in which qubit $j$ is found in $\ket1$ with probability $q_j=1/(1+e^{\beta E_j})$. We refer to $q_j$ as the occupation and to $r_j=1-2q_j=\tanh(\beta E_j/2)$ as the polarization of qubit $j$. The
thermal state is dressed by an IQP circuit on a graph $G=(V,E)$,
\begin{equation}
  \hat U=H^{\otimes n}DH^{\otimes n},\;\;
  D=\!\!\prod_{(j,k)\in E}\!\!e^{\ii\theta_{jk}Z_jZ_k}\prod_{j}e^{\ii\varphi_jZ_j},
  \label{eq:U}
\end{equation}
and is then measured in the computational basis (\cref{fig:workflow}). The
model distribution is $p_q(x)=\bra x\hat\varrho\ket x$ with
$\hat\varrho=\hat U\hat\varrho_0\hat U^\dagger$, the Gibbs state of the
dressed Hamiltonian $\hat U\hat H_0\hat U^\dagger$. The circuit is not
trained, and is fixed by the interacting system we study (or provided
as a gate description). The occupations $q=(q_1,\dots,q_n)$ are to be learned from empirical data.

The Hadamard layers turn every $Z$ into $X$, so $\hat U$ commutes with
every product of bit flips $X^y=\prod_jX_j^{y_j}$, and flipping an input bit
has the same effect as flipping the corresponding output bit,
$\bra x\hat U\ket y=\bra{x\oplus y}\hat U\ket{\mathbf 0}$ (\cref{app:flips}). The thermal input draws
each $y_j$ independently with probability $q_j$. We denote this product
distribution by $B_q$ and obtain
\begin{equation}
  p_q(x)=\sum_yB_q(y)\,p_0(x\oplus y),\quad p_0(z)=|\bra z\hat U\ket{\mathbf 0}|^2 .
  \label{eq:xorconv}
\end{equation}
A sample of the model is therefore $x=z\oplus y$, where $z$ is drawn from
the output distribution $p_0$ of the all-zero input, and each $y_j$ is a
hidden flip that occurs with probability $q_j$. The fixed distribution $p_0$
carries all quantum correlations, while the trainable parameters enter as
classical noise.

\emph{Training objective.}---Given $M$ strings $x^{(1)},\dots,x^{(M)}$
drawn from a target distribution $p^\star$, we look for the occupations at
which the model is closest to the target. As a measure of closeness we use
the total variation distance (TVD) between $p^\star$ and $p_q$,
\begin{equation}
  \TV=\tfrac12\sum_x|p^\star(x)-p_q(x)|=\max_A|p^\star(A)-p_q(A)| ,
  \label{eq:tvdef}
\end{equation}
where the maximum is taken over all sets $A$ of bitstrings. A small TVD thus means that no test applied to the samples can tell the model from the data. Hardness of sampling is formulated in this distance~\cite{bms16}, and it is commonly used to assess generative models~\cite{coyle,kasture,tuysuz}. The TVD cannot be minimized directly, as it involves the $2^n$ output probabilities of the circuit and cannot be estimated from $M\ll2^n$ samples. Instead, we use the fact that the TVD does not increase when both distributions are passed through the same channel, since any test on the outputs of a channel is also a test on its inputs (\cref{app:channel}).

\emph{Single-qubit tests.}---The simplest channel keeps one bit of each sample and discards the others. For bit $j$ the event $x_j=1$ has probability $(1-m_j)/2$, where $m_j=\E_{x\sim p_q}[(-1)^{x_j}]=\Tr\{Z_j\hat\varrho\}$ is the magnetization of qubit $j$ in the model, and $m^\star_j$ is the same average over the target. This gives $\TV(p^\star,p_q)\ge\tfrac12\max_j|m^\star_j-m_j|$ for any target. A model that is close to the data must therefore reproduce its $n$ magnetizations, and we next show that each parameter sets one.

\emph{Visibility.}---As $x=z\oplus y$, the parity of any set $S$ of output
bits is the product of the parities of $z$ and of $y$, which are
independent. The correlation functions
$m_S=\Tr\{\prod_{j\in S}Z_j\,\hat\varrho\}$ of the dressed thermal
state therefore factorize as $m_S=c_S\prod_{j\in S}r_j$, where $c_S$ is the
same correlation function in the circuit state $\hat U\ket{\mathbf 0}$
(\cref{app:factor}). For a single qubit ($|S|=1$) the circuit factor is a
product of cosines,
\begin{equation}
  m_j=c_jr_j,\quad
  c_j=\cos(2\varphi_j)\prod_{k\sim j}\cos(2\theta_{jk}) ,
  \label{eq:cj}
\end{equation}
with one factor for each gate acting on qubit $j$ (\cref{app:visibility}). The circuit thus
attenuates the polarization of each qubit by a known factor, and we refer
to $|c_j|$ as the \emph{visibility} of qubit $j$. Importantly, each
magnetization depends on its own occupation only.

\emph{Closed-form training.}---We now match the model to the
magnetizations measured from the data,
$\mt_j=\frac1M\sum_t(-1)^{x^{(t)}_j}$. For $c_j\neq0$ the condition
$c_j(1-2q_j)=\mt_j$ has a unique solution,
\begin{equation}
  \qt_j=\big(1-\mt_j/c_j\big)/2 .
  \label{eq:inversion}
\end{equation}
\Cref{eq:inversion} constitutes the entire training procedure
(\cref{fig:workflow}, center). The visibilities follow from the circuit
description and the magnetizations from a single pass over the data, such
that neither circuit evaluations nor iterative optimization are needed. The
solution passes all $n$ single-qubit tests simultaneously, and it is the
minimum of a convex loss (derivations are given in \cref{app:training}). To
generate new samples from the trained model, we prepare $\ket y$ with
$y\sim B_{\qt}$, apply $\hat U$, and measure.
\begin{figure}[h!]
  \centering
  \includegraphics[width=\columnwidth]{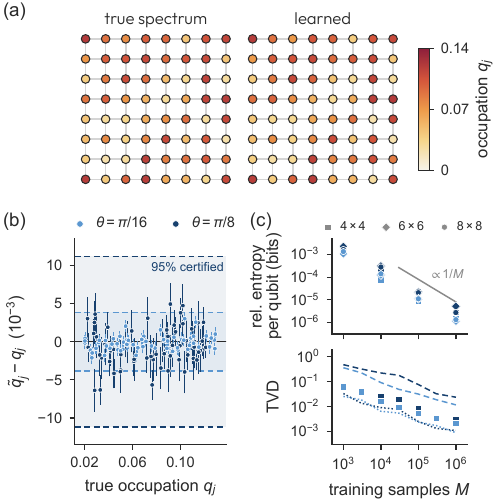}
  \caption{\textbf{Closed-form training}, simulated on square lattices. (a) True and learned occupations on $8\times8$ qubits at $\theta=\varphi=\pi/8$ and $M=10^6$. (b) Errors of the $64$ occupations at two entangling   angles ($\pi/16$ and $\pi/8$), with one standard error. Dashed lines: simultaneous $95\%$ interval [\cref{eq:hoeffding}] for the least visible qubit. (c) Distance between target and learned model against $M$. Top: relative entropy per qubit for three lattice sizes. Bottom: exact TVD on $4\times4$ qubits (markers), between the lower (dotted) and upper (dashed) bounds.}
  \label{fig:training}
\end{figure}

\emph{Two-sided bound.}---Matching $n$ magnetizations does not by itself
guarantee that two distributions over $2^n$ strings are close. For a target
within the model class, $p^\star=p_{q^\star}$, the channel argument closes
this gap. By \cref{eq:xorconv}, the circuit acts as a channel that maps the
hidden flips $y\sim B_q$ to the output $x$, while a single-qubit
measurement maps $x$ to the bit $x_j$. The TVD between two models is
therefore bounded from below by the distance between their output bits
$j$, equal to $|c_j||q_j-q^\star_j|$ by \cref{eq:cj}, and from above by the
distance between their hidden flips, which is at most the sum of the
single-coin distances (\cref{app:twosided}),
\begin{equation}
  \max_j|c_j||q_j-q^\star_j|\le\TV(p_{q^\star},p_q)\le
  \sum_j|q_j-q^\star_j| .
  \label{eq:tv}
\end{equation}
Both bounds vanish only at $q=q^\star$. Thus the distance between two
distributions over $2^n$ strings, which we cannot compute, is controlled by
the errors of the $n$ occupations, which the single-qubit data determine.

\emph{Guarantees.}---The estimate in \cref{eq:inversion} is linear in the
data. It is unbiased with variance $(1-m_j^2)/(4c_j^2M)$, such that the
error decreases as $M^{-1/2}$ and grows with the inverse visibility.
Hoeffding's inequality extends this to all qubits simultaneously. With
probability at least $1-\delta$,
\begin{equation}
  |\qt_j-q^\star_j|\le\frac{1}{2|c_j|}\sqrt{\frac{2\ln(2n/\delta)}{M}}
  \quad\text{for all }j .
  \label{eq:hoeffding}
\end{equation}
Combined with the upper bound of \cref{eq:tv}, this certifies the learned
model on every event. A TVD below $\eps$ requires at most
$M=n^2\ln(2n/\delta)/(2\eps^2c_{\min}^2)$ samples, where
$c_{\min}=\min_j|c_j|$ is the smallest visibility. Similar bounds hold for
the relative entropy $\KL(p^\star\|p_q)$, and a likelihood loss leads to
the same \cref{eq:inversion} (\cref{app:likelihood}).

Simulations on square lattices of up to $8\times8$ qubits, with exact
samples and exact likelihoods, confirm these statements
(\cref{fig:training}). With $M=10^6$ samples all $64$ occupations lie
inside the interval of \cref{eq:hoeffding}, with a largest error of $0.006$
at $\theta=\pi/8$. The relative entropy between target and learned model
falls as $1/M$, to $(1$--$5)\times10^{-6}$ bits per qubit at $M=10^6$ for
every lattice size. The exact TVD at $n=16$ falls from $0.06$ at $M=10^3$
to $0.003$ at $M=10^6$ and stays between the two bounds of \cref{eq:tv}
[\cref{fig:training}(c)].

The guarantees assume that the data come from the model class, and the data
test this assumption. By the factorization of $m_S$, the ratios
$m_{jk}/c_{jk}$ and $(m_j/c_j)(m_k/c_k)$ must agree on every edge, and
their largest discrepancy $D_2$ flags correlated inputs, a wrong circuit
description, and noise that is not of bit-flip type. The same factorization
lets the learned model predict parity averages of every order from $n$
fitted numbers. On 16-qubit lattices it predicts the parities of connected
sets of up to eight qubits to within the sampling resolution, although none
of them entered the fit (\cref{sec:accuracy}). We then use the trained model
in two ways. Deployed on a processor, it augments the dataset with new
samples of the same distribution, and it gives access to rare collective
events that $M$ strings are too few to contain, with a relative guarantee
on their probabilities (\cref{app:rare}).

\emph{Comparison with other models.}---We compared our model, trained through \cref{eq:inversion}, with five alternatives trained on the same samples of a $4\times5$ lattice with $\theta=\varphi=\pi/8$ (\cref{sec:baselines}). The comparison shows how much the closed-form training loses against iterative training, and how much the known circuit gains. The relative entropy of our model falls as $1/M$ to $3\times10^{-6}$ bits per qubit at $M=10^6$, and its TVD to $0.004$. Gradient training of the same model on a kernel loss~\cite{recio} is a quarter to a third more accurate and takes $7\times10^4$ times longer. An IQP circuit with trainable gates contains the target, yet its training succeeds from only $2$ of $10$ random starts at $20$ qubits. Three classical models that are not given the circuit, a pairwise maximum-entropy model, an autoregressive network and a discrete flow, level off at a TVD between $0.08$ and $0.23$. Two classical samplers fitted to the low-order correlations of the trained model~\cite{crognaletti} stop at $0.09$ and $0.07$. Training our model costs $nM$ additions, $0.4$~ms at $n=20$ and $M=10^4$, where the other models take between one second and twelve minutes. The accuracy persists at larger sizes, as from $16$ to $64$ qubits the relative entropy of our model at $M=10^4$ stays between $2\times10^{-4}$ and $3\times10^{-4}$ bits per qubit on average over training sets and training takes at most $4$~ms, while the two networks are $20$ to $70$ times less accurate. We attribute this to the known circuit, a physical prior that turns $n$ numbers into all correlations.
\begin{figure}[b]
  \centering
  \includegraphics[width=\columnwidth]{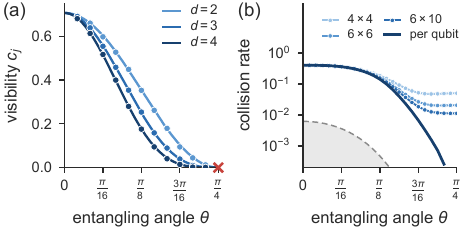}
  \caption{\textbf{Visibility against anticoncentration.} (a) Visibility
  $c_j$ against the entangling angle for qubits with $d$ neighbors and
  vertex phase $\pi/8$. Curves: \cref{eq:cj}. Markers: $10^5$ samples of the
  bare circuit on a $4\times4$ lattice. The cross marks the Clifford point.
  (b) Collision rate $n^{-1}\ln Z_0$ on square lattices, computed exactly,
  and the rate per added qubit on a strip of width six. The lower bound on
  $Z_0$ excludes the shaded region.}
  \label{fig:circuits}
\end{figure}

\emph{Which circuits can be learned.}---By \cref{eq:cj} the gate angles and
the degree of the graph set the visibility [\cref{fig:circuits}(a)]. For small angles and phases $c_j\to1$, but $p_q$ is then close to a product distribution.
At the Clifford angle $\theta=\pi/4$, on which the standard hardness
constructions rely~\cite{fujiitamate,bermejovega,hangleiterac}, every $c_j$
vanishes and no parity of bounded size depends on the spectrum. Learning
therefore requires non-Clifford entanglers. Between the two limits,
visibility trades against the spread of the output distribution. The
collision ratio $Z_0=2^n\sum_zp_0(z)^2=\sum_Sc_S^2$ stays bounded for
anticoncentrating circuits, while on a graph of maximum degree $d$ we prove
$Z_0\ge(1+c_{\min}^2)^{\lceil n/(d^2+1)\rceil}$ (\cref{app:budget}). A
bounded-degree circuit with constant visibility thus cannot anticoncentrate
[\cref{fig:circuits}(b)]. Conversely, anticoncentration only caps the
visibility at $c_{\min}=O(n^{-1/2})$, and by \cref{eq:hoeffding} such a
circuit remains learnable from polynomially many samples.

\emph{Learn classically, sample fast.}---Training requires one pass over the data
at any size, and generation requires one run of a shallow circuit per sample.
We now ask what the same sample costs a classical computer that knows the circuit
and the occupations. The answer depends on the connectivity of the circuit
(\cref{sec:sampling}). On a square lattice the cost is low at learnable
angles. A sampler that sweeps the lattice column by column~\cite{napp}
stores a boundary state whose entanglement stays below one bit for
$\theta\le\pi/8$. We therefore use the lattice to validate each step of the
workflow against exact results.

Graphs with long-range edges behave differently. They are native to trapped-ion processors~\cite{decross} and to reconfigurable atom arrays~\cite{bluvstein}, and long-range couplers are entering superconducting processors~\cite{bravyi}. Exact contraction is limited by the treewidth of the graph, which the angles do not affect. We take the $100$-qubit graph of our processor and add random long-range edges until every qubit has degree $d=12$, $16$, or $20$. One exact sample then costs $2\times10^{19}$, $2\times10^{21}$ or $5\times10^{22}$ operations with the best contraction orders we found, and random regular graphs cost the same within the spread between graphs. For $10^4$ samples, which a processor returns in $10^4$ runs of a shallow circuit, an exascale computer performing $10^{18}$ operations per second is projected to need two days ($d=12$), seven months ($d=16$), or $16$ years ($d=20$). The cost grows by a factor of about $1.5$ with every added qubit. Learning is unchanged, since the visibility depends only on the gates at each qubit.

Approximate samplers compete more strongly, as Ref.~\cite{crognaletti}
shows that IQP models trained on a kernel loss can be spoofed. The loss
sees only correlations of constant order, and a classical sampler fitted to
these correlations of the trained circuit reaches the same loss, so the
quantum device is not needed. Our model faces the same samplers, since the
factorization of $m_S$ gives its correlations of every order in closed
form. It is not trained on a kernel loss, however, and its guarantees are
stated in the TVD, in which a spoofer can be scored. We therefore built
samplers of this kind, a Bayesian network and a mixture of product
distributions fitted to the correlations of the trained model up to order nine or higher (\cref{sec:spoofing}). On the lattice they follow our model up to $M=10^2$ and level off beyond $M=10^3$ at a TVD of $0.09$ and $0.07$, while the trained model itself reaches $0.004$. On graphs with long-range edges their relative entropy to the model grows in proportion to $n$, and added
resources help less as the degree grows. At $24$ qubits and $d=12$ the network is at a TVD of $0.35$ for $q=0$, $0.29$ for $q=0.01$ and
$0.07$ for $q=0.1$, and the mixture agrees with it to within $0.015$. The spoofers thus come close at occupations near $0.1$ and fall short at occupations of one percent, the range of a processor near its ground state. We tested these samplers on up to $24$ qubits, and on single circuits of $26$ qubits. Establishing an advantage in generation at scale requires extending such tests to larger sizes and to stronger samplers of this kind.

One family comes with a conditional proof. Sparse random circuits with
mean degree $\gamma\ln n$, $\gamma>2$, edge angles $\pm\pi/8$ and random
non-Clifford vertex phases keep every qubit visible and anticoncentrate
(\cref{app:sparse}). For spectra with a small constant number of thermal excitations,
polynomially many samples suffice to learn the occupations, and no
efficient classical algorithm samples from $p_q$ under an average-case
conjecture of the standard form~\cite{bms16,bms}. At constant temperature
this route is closed, since bit-flip noise in the final layer makes
anticoncentrating IQP circuits classically simulable~\cite{bms}. Flag
qubits reopen it for the thermal states of Ref.~\cite{rw}
(\cref{app:encoded}).
\begin{figure}[t]
  \centering
  \includegraphics[width=\columnwidth]{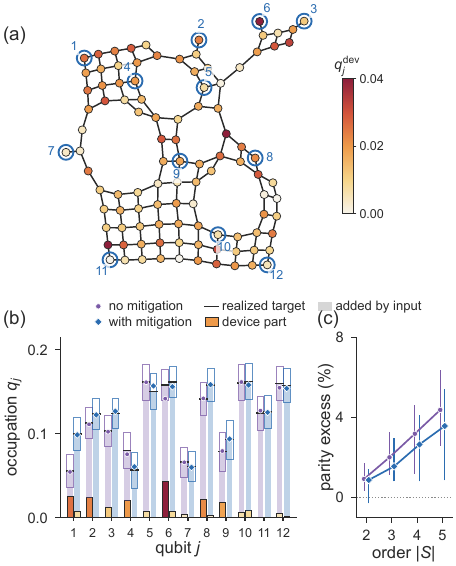}
  \caption{\textbf{Generation on a quantum processor} ($102$ qubits of
  \texttt{ibm\_phoenix}, $\theta=\pi/16$). (a) Graph of the couplers that
  carry a gate. Colors: occupation $q^{\mathrm{dev}}_j$ returned by the bare
  circuit without error mitigation. Rings mark the tracked qubits.
  (b) Spectrum learned back without (circles) and with (diamonds) error
  mitigation. Each bar stacks the device occupation, colored as in (a), and
  the part added through prepared input strings (light tint). Black lines:
  realized target. Markers: learned occupations with one standard error.
  Boxes: interval of \cref{eq:hoeffding}. (c) Relative excess of measured
  correlators of $|S|$ qubits over the prediction of the trained model, for
  sets not used in training. Markers: medians. Bars: quartiles.}
  \label{fig:processor}
\end{figure}

\emph{Thermometry of a processor.}---On hardware the same identity provides
a thermometer. Residual thermal excitation, preparation errors and readout
errors are bit flips, so they add to the intended occupations. We run the
bare circuit and apply \cref{eq:inversion} to its output, which returns the
effective occupations $q^{\mathrm{dev}}_j$ of the device for all qubits at
once and with the gates on. For a qubit at $5$~GHz an occupation of $0.01$
corresponds to $52$~mK. We then reach a target $q_j\ge q^{\mathrm{dev}}_j$
by adding only the missing flips.

We ran this workflow on \texttt{ibm\_phoenix}, a superconducting processor
with $120$ qubits on a square lattice (\texttt{Nighthawk r2} architecture). After leaving out $18$ qubits with flip rates above $0.05$, the model has $102$ qubits and $159$ couplers [\cref{fig:processor}(a)] and compiles to eight layers of native two-qubit gates at
$\theta=\pi/16$, with no routing. The bare circuit returns occupations of
$0.017$ on average. We encoded a heterogeneous target spectrum with
$q^\star_j\in[0.06,0.16]$ through prepared input strings, compensated for
the device part, and learned the spectrum back [\cref{fig:processor}(b)].
The learned occupations deviate from the realized target by $0.004$ in the
root mean square and lie inside the intervals of \cref{eq:hoeffding} for
all $102$ qubits. Correlators of two to five qubits that the training never
used exceed the prediction by a median of $1\%$ for pairs and $4\%$ for
five qubits [\cref{fig:processor}(c)], which indicates correlated errors
beyond independent flips. The processor therefore generates the learned
model to within a few percent on $102$ qubits. Runs on a second processor
of the same type (\texttt{ibm\_chicago}) confirm this on a designed graph of $100$ qubits, on
routed long-range graphs of $16$ to $36$ qubits, and against prepared
occupations and a reading of uncoupled qubits (\cref{sec:deploy}).
\begin{figure}[b]
  \centering
  \includegraphics[width=\columnwidth]{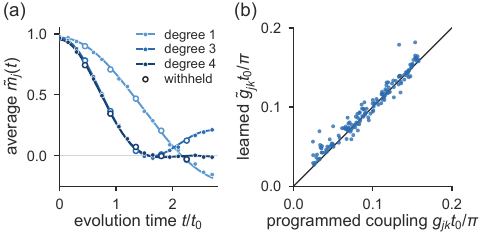}
  \caption{\textbf{Dynamics of $100$ interacting qubits}
  (\texttt{ibm\_chicago}, no error mitigation). (a) Single-qubit averages
  against the evolution time for three qubits of $d=1,3,4$. Filled markers: times used in the fit, with one standard error. Open
  markers: withheld times. Curves: learned model. (b) The $153$ learned
  couplings against the programmed values, in units of $\pi/t_0$.}
  \label{fig:dynamics}
\end{figure}

\emph{Dynamics of interacting spins.}---The identity also turns bitstrings into a probe of a physical system whose evolution is the circuit. For spins with couplings $g_{jk}$ in the form $\sum_{(j,k)}g_{jk}Z_jZ_k$, free evolution for a time $t$ between two $\pi/2$ pulses implements \cref{eq:U} with $\theta_{jk}=g_{jk}t$, and the single-spin averages evolve as $m_j(t)=r_jc_j(t)$. The unknown polarizations set the amplitudes, and the unknown couplings set the modulation. The pair averages separate the two, as on an edge of a graph without triangles the factorization gives $m_jm_k=m_{jk}\cos^2(2g_{jk}t)$ for any occupations, so each coupling follows from its own edge.

We ran this protocol on $100$ qubits and $153$ couplers of
\texttt{ibm\_chicago}. The couplings
differ from edge to edge, between $0.024\pi$ and $0.158\pi$ per time step
$t_0$, and the evolution time takes $18$ values up to $2.7t_0$ with $8192$
shots each. We fit $13$ of these times and withhold five. The pair averages
return all $153$ couplings with a median error of $5\%$ and a correlation
of $0.976$ with the programmed values [\cref{fig:dynamics}(b)]. With the
learned couplings, the single-qubit averages return occupations of $0.020$
on average, equal to the flip rate measured at $t=0$. The learned model
then predicts the averages of all $100$ qubits at the withheld times
[\cref{fig:dynamics}(a)]. The root-mean-square deviation is $0.018$ for the median qubit, about twice the shot noise of $0.009$, and stays below $0.05$ for $95$ qubits. One set of bitstrings thus returns the temperature of every
qubit and the Hamiltonian that couples them, with the interactions on.

\emph{Conclusions.}---We proposed a quantum generative model for thermal spin ensembles dressed by an IQP circuit, whose training is a closed-form relation with guarantees in total variation distance. Deployed on up to $102$ qubits of superconducting processors, the learned model reproduces all occupations with a root-mean-square error of $0.004$, and the dynamics of $100$ qubits returns $153$ couplings with a median error of $5\%$. The quantum processor is needed for generation, since on graphs of large degree exact classical sampling is projected to take years on an exascale computer, and spoofers fitted to low-order correlations stay far from the model at low occupation.

The workflow applies wherever spins with independent populations evolve
under Ising couplings between two $\pi/2$ pulses and are read out one by
one (\cref{sec:applications}). This holds in nuclear-spin
registers~\cite{robledo,bradley}, in atom arrays dressed with a Rydberg
state~\cite{zeiher}, in spin qubits in quantum dots~\cite{huang}, and in
ion crystals~\cite{bohnet} once the ions are read out individually. Simulations of molecular registers recover the polarizations
and couplings of up to $60$ nuclear spins (\cref{sec:molecular}). In
each case a model learned from few shots of the real system, or from the
averages of its spins alone when no joint record exists, generates
larger synthetic datasets on a processor, predicts correlations that were
not measured, and reads the temperature of the
spins and of the defects that couple to them. The same model gives access to rare collective events that a dataset is too small to contain, and testing these predictions on bitstrings from a processor is the next step to take. Processors with long-range gates and longer coherence times or partial error correction would further push such models beyond classical sampling regimes, while keeping the simple classical training.

\emph{Code and data.}---All numerical results are generated with the Python package \texttt{iqpgibbs}. The package, the scripts of the numerical experiments, the data of the figures and of the processor runs, and the independent checks of the formulas are available at \url{https://github.com/kyriienko/Quantum-Generative-Models-for-Spin-Ensemble-Thermometry} and are described in \cref{app:checks}.
\vspace{4pt}

\begin{acknowledgments}
\textit{Acknowledgments.---}I acknowledge the support from the UK EPSRC Open Plus Fellowship award UKRI3937 ``Quantum Generative Modelling: from Foundations to Applications'' and QCi3 Hub (agreement No.~EP/Z53318X/1). I am grateful to the UK National Quantum Computing Centre for providing quantum cloud access within the SparQ Access Programme. I am also thankful to the Haiqu team for providing access to the Haiqu SDK suite for managing hardware jobs and streamlining error mitigation.
\vspace{4pt}

\textit{AI statement.---}This work originated from exploring the idea that thermal states of effective Hamiltonians \cite{rw} can be used as quantum generative models. AI tools were used for assisting with derivations, coding, plotting figures and drafting the manuscript. The author takes responsibility for results and presentation.
\end{acknowledgments}

\begingroup\renewcommand{\addcontentsline}[3]{}
\bibliography{references}
\endgroup
\makeatletter\let\auto@bib\@empty\makeatother

\clearpage
\appendix
\setcounter{secnumdepth}{2}

\section*{Guide to the appendices}
In the appendices we give the derivations, the numerical tests and the
details of the processor runs behind the results of the main text. We
collect extensions of the method and further records of the runs in the
Supplemental Material (SM), which follows the appendices on a new page and
has its own contents. Its sections, equations, figures and tables carry
the prefix S.

In \cref{app:training} we derive the equations of the model and of its
training step by step. We follow the bit flips through the circuit, recall
the properties of the total variation distance, and obtain the visibility,
the two-sided bound, the loss, the finite-sample guarantees and a relative
guarantee for rare events. We close with the circuit coefficients of any
set of qubits and with the pair ratio from which we learn the couplings.

In \cref{app:guarantees} we define the consistency tests, predict
correlations that the fit never used, compare the model with five other
generative models, and describe the exact methods that we use as the
reference. In \cref{sec:deploy} we document the runs on quantum
processors behind Figs.~\ref{fig:processor} and~\ref{fig:dynamics}.

In \cref{sec:whichcircuits} we show why Clifford circuits hide the
spectrum and why a large visibility excludes anticoncentration. In
\cref{sec:sampling} we count the operations of exact and approximate
classical sampling on lattices and on graphs with long-range edges, which
gives the numbers quoted in the main text. In \cref{sec:spoofing} we fit
classical samplers to the low-order correlations of the model and find the
range of occupations in which they fall short.

In \cref{sec:applications} we state the conditions under which the method
applies to a physical system and discuss the candidate platforms.

\tableofcontents

\section{Derivation of the training formula}\label{app:training}

\begin{figure}[b]
  \centering
  \includegraphics{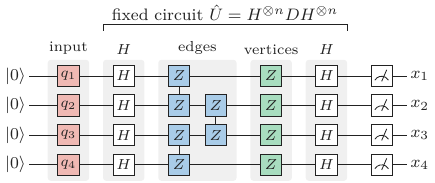}
  \caption{\textbf{The circuit.} The model of \cref{eq:U} on four qubits of
  a chain. A red box prepares qubit $j$ in $\ket1$ with probability $q_j$,
  which gives the thermal product state. Between the two layers of Hadamard
  gates, each connected pair of blue boxes is one rotation
  $e^{\ii\theta ZZ}$ on an edge of the graph, and each green box is a
  rotation $e^{\ii\varphi Z}$ on a vertex. The rotations commute, so their
  order is free. Shaded bands mark the stages. All qubits are measured in
  the computational basis.}
  \label{fig:circuit}
\end{figure}

Here we derive \cref{eq:xorconv,eq:cj,eq:inversion,eq:tv,eq:hoeffding} of
the main text, in the order in which they appear there. We start from the
thermal state and the propagation of bit flips through the IQP circuit shown in \cref{fig:circuit}, collect the properties of the total variation distance
that we use, and derive the two bounds on the distance between the models.
We then show that the training formula is the minimum of a convex loss,
derive its finite-sample guarantees, and extend them to the relative error
of rare events. The last two subsections give the circuit coefficients of
any set of qubits and the pair ratio, on which the consistency tests and
the learning of the couplings rest. We repeat every step, symbolically and
with numerical examples, in a Wolfram Language notebook that follows the
order of this appendix (\texttt{verification/verification.nb} in the
repository~\cite{repo}).

\subsection{Thermal state of independent qubits}\label{app:thermal}

The Hamiltonian $\hat H_0=\sum_jE_j\hat n_j$ is diagonal in the
computational basis, $\hat H_0\ket y=\big(\sum_jE_jy_j\big)\ket y$, and its
Gibbs state is a classical mixture of basis states. The Boltzmann weight is
a product over the qubits, and so is the partition function,
$\mathcal{Z}=\prod_j(1+e^{-\beta E_j})$. The probability of the string $y$ thus
factorizes, with the factor $q_j=e^{-\beta E_j}/(1+e^{-\beta E_j})$ for
$y_j=1$ and $1-q_j$ for $y_j=0$,
\begin{equation}
\begin{split}
  \hat\varrho_0&=\sum_yB_q(y)\ket y\bra y,\\
  B_q(y)&=\prod_jq_j^{y_j}(1-q_j)^{1-y_j} .
\end{split}
  \label{eq:Bq}
\end{equation}
Here $B_q$ is the distribution of $n$ independent coins, where coin $j$
shows $1$ with probability $q_j$. The polarization is the expectation value
\begin{equation}
  r_j=\Tr\{Z_j\hat\varrho_0\}=\sum_yB_q(y)(-1)^{y_j}=1-2q_j ,
  \label{eq:rj}
\end{equation}
which equals $\tanh(\beta E_j/2)$. Only the products $\beta E_j$ enter, and
we treat the occupations as the parameters of the model.

\subsection{Propagation of bit flips}\label{app:flips}

The Hadamard gate satisfies $H^2=1$ and $HZH=X$. Inserting $H^2$ between
the factors of $D$ in \cref{eq:U} gives
\begin{equation}
  \hat U=\prod_{(j,k)\in E}e^{\ii\theta_{jk}X_jX_k}\prod_{j\in V}e^{\ii\varphi_jX_j} .
  \label{eq:UX}
\end{equation}
All factors are functions of the commuting operators $X_j$, and therefore
$[\hat U,X^y]=0$ for every product of bit flips $X^y=\prod_jX_j^{y_j}$. An
input string is a set of flips applied to the all-zero state,
$\ket y=X^y\ket{\mathbf 0}$, and in general $X^y\ket x=\ket{x\oplus y}$. Moving the
flips through the circuit, we get
\begin{equation}
  \bra x\hat U\ket y=\bra xX^y\hat U\ket{\mathbf 0}=\bra{x\oplus y}\hat U\ket{\mathbf 0} .
  \label{eq:amplitude}
\end{equation}
The probability of the output $x$ for the input $y$ is therefore
$p_0(x\oplus y)$, where $p_0(z)=|\bra z\hat U\ket{\mathbf 0}|^2$ is the output
distribution of the all-zero input. With \cref{eq:Bq} the measured state
$\hat\varrho=\hat U\hat\varrho_0\hat U^\dagger$ has the diagonal
\begin{equation}
  p_q(x)=\sum_yB_q(y)\,|\bra x\hat U\ket y|^2=\sum_yB_q(y)\,p_0(x\oplus y) ,
\end{equation}
which is \cref{eq:xorconv}. A sample of the model is thus a sample $z$ of
the circuit with the all-zero input, in which bit $j$ is flipped with
probability $q_j$, independently for each $j$. The flips $y$ are hidden,
and only $x=z\oplus y$ is observed.

\paragraph{Input to the training.}
Training assumes only $M$ independent samples $x^{(t)}\sim p_q$ and the
description of $\hat U$, from which \cref{eq:cj} gives the $c_j$. Deployment
in addition requires a device that applies the same $\hat U$ to freshly
prepared inputs (\cref{sec:deploy}).

\subsection{Total variation distance}\label{app:tvd}

For two distributions $P$ and $Q$ on the bitstrings, the total variation
distance (TVD) is
\begin{equation}
  \TV(P,Q)=\frac12\sum_x|P(x)-Q(x)| .
  \label{eq:tvsum}
\end{equation}
We write $d(x)=P(x)-Q(x)$ and derive the three properties that we use.

\paragraph{Maximum over events.} Let $A_+=\{x:d(x)>0\}$ be the set of
strings that are more likely under $P$. Both distributions are normalized,
$\sum_xd(x)=0$, so the excess of $P$ on $A_+$ equals the excess of $Q$ on
the complement, and each is one half of $\sum_x|d(x)|$. Hence
\begin{equation}
  \TV(P,Q)=\sum_{x\in A_+}\big[P(x)-Q(x)\big] .
  \label{eq:tvplus}
\end{equation}
An event $A$ is a set of bitstrings with probability
$P(A)=\sum_{x\in A}P(x)$. The difference $P(A)-Q(A)=\sum_{x\in A}d(x)$ is
largest for $A=A_+$ and smallest for the complement of $A_+$, where it
takes the values $\pm\TV(P,Q)$. Therefore
\begin{equation}
  \TV(P,Q)=\max_A|P(A)-Q(A)| ,
  \label{eq:tvevent}
\end{equation}
which is the second form in \cref{eq:tvdef}. A test that decides between $P$ and $Q$ from one string is an event, and the TVD is the largest difference between the probabilities with which such a test accepts under $P$ and under $Q$.

\paragraph{Maximum over bounded functions.} For a function $f$ of the
bitstring with $|f(x)|\le1$ we have
$|\E_P[f]-\E_Q[f]|=|\sum_xd(x)f(x)|\le\sum_x|d(x)|$, with equality for
$f=+1$ on $A_+$ and $f=-1$ elsewhere. Hence
\begin{equation}
  \TV(P,Q)=\frac12\max_{|f|\le1}\big|\E_P[f]-\E_Q[f]\big| .
  \label{eq:tvforms}
\end{equation}
The average of any quantity with values in $[-1,1]$, such as a
magnetization or a parity, differs between the two distributions by at most
$2\TV$.

\paragraph{Triangle inequality.} For a third distribution $R$ we have
$|P(x)-R(x)|\le|P(x)-Q(x)|+|Q(x)-R(x)|$ for each $x$, and summing over $x$
gives $\TV(P,R)\le\TV(P,Q)+\TV(Q,R)$.

\paragraph{Direct minimization of the distance.} As stated in the
main text, $\TV(p^\star,p_q)$ contains the output probabilities of the
circuit, and it cannot be estimated from $M\ll2^n$ samples. Already for
three qubits, the frequencies of $20$ samples are at an average distance of
$0.22$ from their own distribution. In addition, the TVD is convex in each
occupation separately but not jointly. For a chain of three qubits with
$\theta=\varphi=\pi/8$ and $q^\star=(0.08,0.15,0.05)$, its value at the
midpoint of two random points exceeds the mean of the two end values for a
quarter of the pairs.

\subsection{Contraction under channels}\label{app:channel}

A channel takes an input $y$ and returns an output $x$ with probability
$W(x|y)\ge0$, where $\sum_xW(x|y)=1$ for every $y$. It maps a distribution
$P$ of inputs to the distribution $P'(x)=\sum_yP(y)W(x|y)$ of outputs.
Applying the same channel to $P$ and to $Q$, we get
\begin{equation}
\begin{split}
  \sum_x|P'(x)-Q'(x)|&\le\sum_{x,y}|P(y)-Q(y)|\,W(x|y)\\
  &=\sum_y|P(y)-Q(y)| ,
\end{split}
  \label{eq:contraction}
\end{equation}
and therefore $\TV(P',Q')\le\TV(P,Q)$.

We use two channels. The first is the circuit acting on the hidden flips.
By \cref{eq:xorconv} the model has the form $p_q(x)=\sum_yB_q(y)W(x|y)$
with
\begin{equation}
  W(x|y)=p_0(x\oplus y) .
  \label{eq:W}
\end{equation}
This is a channel, as $p_0\ge0$ and $\sum_xp_0(x\oplus y)=\sum_zp_0(z)=1$.
It contains the circuit only, and it maps $B_q$ to $p_q$ for every $q$. The
second channel is a single-qubit measurement, which keeps the bit $x_j$ of
the output and discards the others.

\subsection{Single-qubit tests}\label{app:tests}

We apply \cref{eq:tvevent} to the event $x_j=1$, and denote its probability
under the target and under the model by $s^\star_j$ and $s_j$. The
magnetization of bit $j$ is the average of the sign $(-1)^{x_j}$, such that
$m_j=1-2s_j$ and $m^\star_j=1-2s^\star_j$. The bound holds for each of the
$n$ qubits, and hence for the largest gap,
\begin{equation}
  \TV(p^\star,p_q)\ge\max_j|s^\star_j-s_j|=\frac12\max_j|m^\star_j-m_j| .
  \label{eq:tvlower}
\end{equation}
The same follows from \cref{eq:tvforms} with $f(x)=(-1)^{x_j}$, or from the
contraction under the single-qubit measurement. \Cref{eq:tvlower} holds for
any target and uses no property of the model. We select these $n$ events
because the model has $n$ parameters, and each parameter controls one of
them, as we show next.

\subsection{Single-qubit marginal and visibility}\label{app:visibility}

\paragraph{The marginal.} Output bit $j$ is $x_j=z_j\oplus y_j$ with
independent $z_j$ and $y_j$. Let $a_j$ be the probability of $z_j=1$ under
$p_0$, and let $c_j=\E_{z\sim p_0}[(-1)^{z_j}]=1-2a_j$ be the magnetization
of qubit $j$ in the circuit state. The output bit reads $1$ if $z_j=1$ and
the bit is not flipped, or if $z_j=0$ and it is flipped,
$s_j=a_j(1-q_j)+(1-a_j)q_j$. Then $1-2s_j=(1-2a_j)(1-2q_j)$, and
\begin{equation}
  s_j(q_j)=\tfrac12\big[1-c_j(1-2q_j)\big] ,
  \label{eq:marginal}
\end{equation}
which is $m_j=c_jr_j$. The marginal is a linear function of $q_j$ with the
slope $c_j$, and it does not depend on the other occupations.

\paragraph{The coefficient.} As $(-1)^{z_j}$ is the eigenvalue of $Z_j$ on
$\ket z$, we have $c_j=\bra{\mathbf 0}\hat U^\dagger Z_j\hat U\ket{\mathbf 0}$. Consider one
factor $e^{\ii\alpha P}$ of \cref{eq:UX}, where $P$ is a product of $X$
operators. If $P$ does not contain $X_j$, the factor commutes with $Z_j$.
If it does, $P$ anticommutes with $Z_j$, and
$e^{-\ii\alpha P}Z_je^{\ii\alpha P}=Z_je^{2\ii\alpha P}$. The factors that
contain $X_j$ are the single-qubit rotation of qubit $j$ and the gates to
its neighbors $k\sim j$, such that
\begin{equation}
  \hat U^\dagger Z_j\hat U
  =Z_j\,e^{2\ii\varphi_jX_j}\prod_{k\sim j}e^{2\ii\theta_{jk}X_jX_k} .
  \label{eq:heisenberg}
\end{equation}
We expand each exponential as
$e^{2\ii\alpha P}=\cos2\alpha+\ii\sin2\alpha\,P$ and multiply out. Each
term is a product of $X$ operators, and its expectation value in $\ket{\mathbf 0}$
vanishes unless this product is the identity. A term that takes the sine
part of the gate to a neighbor $k$ contains $X_k$ exactly once, as each
neighbor appears in one gate, and a term that takes the sine part of the
rotation alone is proportional to $X_j$. Only the term with all cosines
survives, and with $\bra{\mathbf 0}Z_j=\bra{\mathbf 0}$ we obtain
\begin{equation}
  c_j=\cos(2\varphi_j)\prod_{k\sim j}\cos(2\theta_{jk}) ,
\end{equation}
which is \cref{eq:cj}. The coefficient contains only the angles of the
gates that act on qubit $j$, for any graph. It vanishes if $\varphi_j$ or
one of the $\theta_{jk}$ equals $\pi/4$, the Clifford angle of the main text. In this case $s_j=\tfrac12$ for every $q_j$, and the single-qubit
statistics carry no information on the occupation.

\subsection{Parity averages of any set of qubits}\label{app:factor}

\paragraph{Factorization.} The single-qubit relation is the first member
of a family. For a set $S$ of qubits, the parity
$\chi_S(x)=(-1)^{\sum_{j\in S}x_j}$ is the eigenvalue of
$Z_S=\prod_{j\in S}Z_j$ on $\ket x$. Parities are multiplicative under the
XOR, $\chi_S(z\oplus y)=\chi_S(z)\chi_S(y)$. For a sample $x=z\oplus y$ the
two strings are independent, and so are the bits of $y$. The average of the
product is then the product of the averages,
\begin{equation}
  m_S=c_S\prod_{j\in S}r_j ,
  \label{eq:factor}
\end{equation}
where $m_S=\E_{x\sim p_q}[\chi_S(x)]=\Tr\{Z_S\hat\varrho\}$,
$c_S=\E_{z\sim p_0}[\chi_S(z)]=\bra{\mathbf 0}\hat U^\dagger Z_S\hat U\ket{\mathbf 0}$, and
$\prod_{j\in S}r_j=\Tr\{Z_S\hat\varrho_0\}$. This is the factorization of the
correlation functions stated in the main text. The same result follows from the operators. As the flips commute with $\hat U$ and
$X^yZ_SX^y=\chi_S(y)Z_S$,
\begin{equation}
  \bra y\hat U^\dagger Z_S\hat U\ket y
  =\chi_S(y)\,\bra{\mathbf 0}\hat U^\dagger Z_S\hat U\ket{\mathbf 0} ,
  \label{eq:diagonal}
\end{equation}
and the average over $B_q$ gives \cref{eq:factor}. The coefficients $c_S$
depend only on the circuit, and the polarizations only on the spectrum. The
coefficients of sets of more than one qubit are derived in
\cref{app:moments}.

\paragraph{Parities as characters.} The parities are the characters of
the group of bit flips, and \cref{eq:factor} is the convolution theorem for
\cref{eq:xorconv}. They are orthogonal,
$\sum_x\chi_S(x)\chi_T(x)=2^n\delta_{ST}$, and form a basis for the
functions of a bitstring, such that any distribution is determined by its
parity averages, $P(x)=2^{-n}\sum_Sm^P_S\chi_S(x)$. For the model,
\begin{equation}
  p_q(x)=2^{-n}\sum_Sc_S\Big(\prod_{j\in S}r_j\Big)\chi_S(x) .
  \label{eq:modelwalsh}
\end{equation}
The spectrum multiplies each parity average of the circuit distribution by
the polarizations of the qubits it contains. A parity of $|S|$ qubits at a uniform polarization $r$ is multiplied by $r^{|S|}$, so temperature suppresses the
correlations of high order first.

\paragraph{Parities as tests.} Each parity is a function with values
$\pm1$, and \cref{eq:tvforms} gives
$\TV(P,Q)\ge\tfrac12|m^P_S-m^Q_S|$ for every $S$, which generalizes
\cref{eq:tvlower}. In the other direction, the expansion of $d=P-Q$ in
parities together with the Cauchy--Schwarz inequality gives
$\sum_x|d(x)|\le[\sum_S(m^P_S-m^Q_S)^2]^{1/2}$. The parity gaps
$\Delta m_S=m^P_S-m^Q_S$ therefore bound the distance from both sides,
\begin{equation}
  \frac12\max_S\big|\Delta m_S\big|\le\TV(P,Q)
  \le\frac12\Big[\sum_S(\Delta m_S)^2\Big]^{1/2} .
  \label{eq:paritysandwich}
\end{equation}
For two models,
$\Delta m_S=c_S(\prod_{j\in S}r_j-\prod_{j\in S}r^\star_j)$ by
\cref{eq:factor}, and all $2^n-1$ gaps are functions of the $n$
polarizations. Training uses the single-qubit members, which isolate the
polarizations one by one. The remaining parity averages are predictions of
the trained model.

\paragraph{Example.} Two qubits with one gate of angle $\theta$ and
$\varphi_j=0$ have
$\hat U\ket{00}=\cos\theta\ket{00}+\ii\sin\theta\ket{11}$. This gives
$c_1=c_2=\cos2\theta$ and $c_{12}=1$, such that $m_1=r_1\cos2\theta$,
$m_2=r_2\cos2\theta$, and $m_{12}=r_1r_2$. At the Clifford angle
$\theta=\pi/4$ both single-qubit averages vanish, and the data contain only
the product $r_1r_2$, so that no number of samples separates the inputs
$(r_1,r_2)=(\tfrac12,\tfrac12)$ and $(\tfrac13,\tfrac34)$. Away from this
angle, the ratio $m_{12}/(m_1m_2)=1/\cos^2(2\theta)$ does not contain the
polarizations and returns the angle.

\subsection{Two-sided bound}\label{app:twosided}

Here the target is in the model class, $p^\star=p_{q^\star}$.

\paragraph{Lower bound.} By \cref{eq:marginal} the marginal is linear in
$q_j$, such that $s_j(q_j)-s_j(q^\star_j)=c_j(q_j-q^\star_j)$, and
\cref{eq:tvlower} becomes
$\TV(p_{q^\star},p_q)\ge\max_j|c_j||q_j-q^\star_j|$.

\paragraph{Upper bound.} The channel of \cref{eq:W} maps $B_q$ to $p_q$
and $B_{q^\star}$ to $p_{q^\star}$, and \cref{eq:contraction} gives
\begin{equation}
  \TV(p_{q^\star},p_q)\le\TV(B_{q^\star},B_q) .
  \label{eq:tvcoins}
\end{equation}
The right-hand side contains the coins only. Two coins with probabilities
$a$ and $b$ are at a distance
$\tfrac12(|(1-a)-(1-b)|+|a-b|)=|a-b|$. The same holds for two product
distributions that differ in coin $k$ only, as their difference contains
the common distribution of the other coins as a factor, which sums to one.
We now go from $B_q$ to $B_{q^\star}$ in $n$ steps by changing one
occupation at a time. With $B^{(k)}$ the product distribution with the
occupations $(q^\star_1,\dots,q^\star_k,q_{k+1},\dots,q_n)$, the triangle
inequality gives
\begin{equation}
  \TV(B_q,B_{q^\star})\le\sum_{k=1}^n\TV\big(B^{(k-1)},B^{(k)}\big)
  =\sum_k|q_k-q^\star_k| .
\end{equation}

\paragraph{Result.} Together with \cref{eq:tvcoins} we obtain \cref{eq:tv},
\begin{equation}
  \max_j|c_j||q_j-q^\star_j|\le\TV(p_{q^\star},p_q)\le\sum_j|q_j-q^\star_j| .
  \label{eq:tvsandwich}
\end{equation}
For $c_j\neq0$ both bounds vanish only at $q=q^\star$. The lower bound
does not require the target to be in the model class, while the upper
bound does. Both bounds are attained. For one qubit the lower bound is an equality, $\TV=|c||q-q^\star|$, and the upper bound is an equality if one
occupation differs and the circuit is trivial.

As an illustration we take a chain of three qubits with
$\theta=\varphi=\pi/8$, where $c=(0.5,0.354,0.5)$, with
$q^\star=(0.08,0.15,0.05)$ and $q=(0.20,0.31,0.11)$. The distance is
$0.101$, and \cref{eq:tvsandwich} gives $0.060\le\TV\le0.340$. The bounds
of \cref{eq:paritysandwich}, which use all parities, give
$0.072\le\TV\le0.156$. They are tighter, but \cref{eq:tvsandwich} is
stated in the $n$ quantities that training controls.

\subsection{Loss and its minimum}\label{app:loss}

\paragraph{From the lower bound to a loss.} In \cref{eq:tvlower} the
probabilities $s^\star_j$ are unknown, but the data estimate them. Let
$\tilde s_j=\frac1M\sum_tx^{(t)}_j$ be the fraction of data strings with
bit $j$ equal to $1$, and $\mt_j=1-2\tilde s_j$ the magnetization of the
data. Each gap $|\tilde s_j-s_j(q_j)|$ is a lower bound on the distance
between the data and the model, up to the sampling error of $\tilde s_j$.
We require all $n$ gaps to close and take their sum as the loss,
\begin{equation}
  \mathcal L_1(q)=\sum_j\big|\tilde s_j-s_j(q_j)\big|
  =\frac12\sum_j\big|\mt_j-c_j(1-2q_j)\big| ,
  \label{eq:absloss}
\end{equation}
where the second form uses \cref{eq:marginal}. The sum and the maximum of
the gaps bound each other within a factor $n$, and the sum has a separate
term for each qubit. The loss requires the $n$ frequencies $\tilde s_j$ and
the $n$ coefficients $c_j$. It contains no output probability of the
circuit.

\paragraph{Convexity and minimum.} Each term is the absolute value of a
linear function of one occupation, which is convex, and a sum of convex
functions of separate variables is jointly convex. The loss is
non-negative, and it vanishes only if every term does. For $c_j\neq0$ this
happens at the single point $c_j(1-2q_j)=\mt_j$, whose solution is
\cref{eq:inversion}. The minimum is found exactly, and no gradient is
needed. The result does not depend on how the gaps are measured. Any loss
$\sum_jg(\tilde s_j,s_j(q_j))$ with $g\ge0$, and $g=0$ only for equal
arguments, has the same minimum. The squared gap and the relative entropy
of two coins, for which the loss is the single-qubit likelihood of
\cref{app:likelihood}, are examples.

\paragraph{Clipping.} Sampling noise can produce $|\mt_j|>|c_j|$, and
\cref{eq:inversion} then lies outside $[0,1]$. Term $j$ of the loss is
monotonic on this interval, and its minimum there is at the end point
closest to $\qt_j$, which is the clipped value $\min(1,\max(0,\qt_j))$.
Clipping does not increase $|\qt_j-q^\star_j|$, so the guarantees below
hold for the clipped estimate.

\paragraph{The loss against the distance.} We minimize $\mathcal L_1$ and
not the TVD, and the two are different functions of $q$. To compare them we
take exact frequencies, $\tilde s_j=s^\star_j$, and write
$\mathcal L^\star_1(q)=\sum_j|s^\star_j-s_j(q_j)|$. By \cref{eq:tvlower}
the distance is at least the largest gap, which is at least the average
gap. In the other direction, \cref{eq:marginal} gives
$|q_j-q^\star_j|=|s_j-s^\star_j|/|c_j|$ for a target in the model class,
and the upper bound of \cref{eq:tvsandwich} becomes a bound in terms of the
gaps. Together,
\begin{equation}
  \frac1n\,\mathcal L^\star_1(q)\le\TV(p_{q^\star},p_q)
  \le\frac{1}{c_{\min}}\,\mathcal L^\star_1(q) ,
  \label{eq:faithful}
\end{equation}
with $c_{\min}=\min_j|c_j|$. For the three-qubit example of
\cref{app:twosided} the three numbers are $0.049\le0.101\le0.415$. A model
that the loss rejects is rejected by the distance, and a small loss implies
a small distance. The second statement holds because the occupation
$q_j$ alone sets the marginal of bit $j$, and the known circuit then fixes
all correlations.

\paragraph{Statistical efficiency.} The loss gives up a part of the
statistical efficiency. At a finite number of samples the correlations in
the data carry further information on $q$, which the single-qubit
statistics do not use. The estimator that uses all of it is the maximum of
the full likelihood, which can be computed for a few qubits and whose error
approaches the Cram\'er--Rao bound. For the three-qubit chain with
$q^\star=(0.08,0.15,0.05)$ and $M=2000$, the standard errors of the closed
formula are $(0.020,0.031,0.020)$, against $(0.016,0.025,0.016)$ for the
full maximum likelihood. Both estimators converge as $M^{-1/2}$. The closed
formula has an error larger by about a quarter here, and it requires no
output probability of the circuit. At high temperature the difference
disappears. By \cref{eq:modelwalsh} only the single-qubit parities depend
on the polarizations to first order around $r=0$. The Fisher information of
the full distribution is then $4c_j^2\delta_{jk}$ in the occupations, and
the variance $1/(4c_j^2M)$ of the closed formula attains the Cram\'er--Rao
bound.

\paragraph{Targets outside the model class.} If the data were generated
with a different circuit or with correlated inputs, the formula still
matches every single-qubit frequency, but the full distributions can
differ, and only the first inequality of \cref{eq:faithful} holds. The data
reveal this case through the parities of pairs. \Cref{eq:factor} requires
$m_{jk}/c_{jk}=(m_j/c_j)(m_k/c_k)$, which the fit does not use and which
the data can violate. We turn this condition into a test in
\cref{app:bounds}.

\subsection{Finite-sample guarantees}\label{app:samples}

Let the data be $M$ independent samples of $p_{q^\star}$, and let all
$c_j\neq0$.

\paragraph{Bias and variance.} Each sign $(-1)^{x^{(t)}_j}=\pm1$ has the
mean $m_j=c_j(1-2q^\star_j)$ and the variance $1-m_j^2$. As
\cref{eq:inversion} is linear in the data,
$\qt_j-q^\star_j=-(\mt_j-m_j)/(2c_j)$, and
\begin{equation}
  \E[\qt_j]=q^\star_j,\qquad
  \operatorname{Var}[\qt_j]=\frac{1-m_j^2}{4c_j^2M}\le\frac{1}{4c_j^2M} .
\end{equation}
The estimate is unbiased and consistent, and its error grows as the
inverse visibility.

\paragraph{Simultaneous confidence intervals.} By Hoeffding's inequality,
the mean of $M$ independent variables in $[-1,1]$ deviates from its
expectation by more than $t$ with a probability of at most $2e^{-Mt^2/2}$.
We apply it to $\mt_j$ for each qubit. The probability that at least one
of the $n$ magnetizations deviates by more than $t$ is at most
$2ne^{-Mt^2/2}$, and setting this to $\delta$ gives
$t=\sqrt{2\ln(2n/\delta)/M}$. Dividing by $2|c_j|$ we obtain
\cref{eq:hoeffding}.

\paragraph{Distance of the trained model.} The upper bound of
\cref{eq:tvsandwich} at $q=\qt$ then gives, with probability at least $1-\delta$,
\begin{equation}
  \TV(p_{\qt},p_{q^\star})\le\sum_j|\qt_j-q^\star_j|
  \le\sqrt{\frac{2\ln(2n/\delta)}{M}}\,\sum_j\frac{1}{2|c_j|} .
  \label{eq:tvsamples}
\end{equation}
The $n$ learned occupations control the full distribution over $2^n$
strings. A distance below $\eps$ is guaranteed for
\begin{equation}
  M\ge\frac{\ln(2n/\delta)}{2\eps^2}\Big(\sum_j\frac{1}{|c_j|}\Big)^2 ,
\end{equation}
which is at most $n^2\ln(2n/\delta)/(2\eps^2c_{\min}^2)$. The number of
samples grows polynomially with $n$, and not as $2^n$.

\paragraph{Example.} These are guarantees for the worst case, and typical
errors are smaller. For one dataset of $M=10^5$ samples of the
three-qubit chain, the three terms of \cref{eq:tvsandwich} at $q=\qt$ are
$0.0018\le0.0034\le0.0088$, while \cref{eq:tvsamples} gives $0.033$ for
$\delta=0.05$. A distance below $\eps=0.05$ is guaranteed for
$M\ge4.5\times10^4$.

\subsection{Relative guarantee for rare events}\label{app:rare}

The upper bound of \cref{eq:tvsandwich} limits the error of the probability
of any event by $\sum_j|q_j-q^\star_j|$. For an event that is less likely
than this sum the bound is not informative, and these are the events that a
dataset of $M$ strings rarely contains. Here we derive two bounds that
remain informative for rare events, and the error of a typical event. The
target is in the model class, and all occupations lie strictly between $0$
and $1$.

\paragraph{Ratio of probabilities.} Two coins with the probabilities $q_j$
and $q^\star_j$ assign to the two outcomes probabilities with the ratios
$q_j/q^\star_j$ and $(1-q_j)/(1-q^\star_j)$. With
\begin{equation}
  \kappa_j=\max\Big\{\Big|\ln\frac{q_j}{q^\star_j}\Big|,
  \Big|\ln\frac{1-q_j}{1-q^\star_j}\Big|\Big\},\qquad
  \kappa=\sum_j\kappa_j ,
  \label{eq:kappa}
\end{equation}
the product distributions satisfy
$e^{-\kappa}\le B_q(y)/B_{q^\star}(y)\le e^{\kappa}$ for every string $y$.
We multiply these inequalities by $W(x|y)\ge0$ of \cref{eq:W} and sum over
$y$, which gives $e^{-\kappa}p_{q^\star}(x)\le p_q(x)\le
e^{\kappa}p_{q^\star}(x)$ for every output $x$. Summing over the strings of
an event $A$, we obtain
\begin{equation}
  e^{-\kappa}\le\frac{p_q(A)}{p_{q^\star}(A)}\le e^{\kappa} .
  \label{eq:relbound}
\end{equation}
In contrast to \cref{eq:tvsandwich}, this bound does not depend on the
probability of the event. As for the TVD, the circuit can only bring the
two distributions closer than their hidden flips are.

\paragraph{Events of a few qubits.} Let the event depend on the bits of a
set $S$ only. These bits are $x_S=z_S\oplus y_S$ and contain the flips of
the qubits in $S$, such that the marginal distribution of $x_S$ is the
image of the coins in $S$ under a channel. The steps above then give
\cref{eq:relbound} with $\kappa_S=\sum_{j\in S}\kappa_j$ in place of
$\kappa$. For small errors $\kappa_j\approx|q_j-q^\star_j|/q^\star_j$ at
$q^\star_j<1/2$, which is the relative error of the occupation. As an
example, for $n=100$ qubits with $q^\star_j=0.1$ and $|c_j|=0.5$,
\cref{eq:hoeffding} at $M=10^6$ and $\delta=0.05$ gives
$|\qt_j-q^\star_j|\le0.004$ and $\kappa_j\le0.042$. The probability of any
event of eight qubits is then certified within a factor $e^{0.33}=1.4$,
however rare the event is, while for events of all $100$ qubits the factor
is $e^{4.2}$. The guarantee is thus strong for events of few qubits, and it
weakens as $1/q^\star_j$ for cold spins.

\paragraph{Events of all qubits.} For these we use the divergence
$\chi^2(P\|Q)=\sum_x[P(x)-Q(x)]^2/Q(x)$. It does not increase under a
channel, which follows from the Cauchy--Schwarz inequality applied to
$\sum_y[P(y)-Q(y)]W(x|y)$ at a fixed output. For product distributions
$1+\chi^2$ is the product over the factors, and for two coins
$\chi^2=(q_j-q^\star_j)^2/[q^\star_j(1-q^\star_j)]$. With the channel of
\cref{eq:W},
\begin{equation}
  \chi^2(p_q\|p_{q^\star})\le\Xi,\qquad \Xi=\prod_j\Big[1+\frac{(q_j-q^\star_j)^2}{q^\star_j(1-q^\star_j)}\Big]-1 .
  \label{eq:chicoins}
\end{equation}
Applying the Cauchy--Schwarz inequality to
$p_q(A)-p_{q^\star}(A)=\sum_{x\in A}[p_q(x)-p_{q^\star}(x)]$, we get
\begin{equation}
  \big|p_q(A)-p_{q^\star}(A)\big|\le\sqrt{\Xi\,p_{q^\star}(A)} .
  \label{eq:chievent}
\end{equation}
The error of a rare event is thus bounded in proportion to the square root
of its probability, where \cref{eq:tvsandwich} gives a constant. For the
trained model the variance of $\qt_j$ gives
$\E[\Xi]\lesssim\sum_j[4c_j^2Mq^\star_j(1-q^\star_j)]^{-1}$, which grows
linearly with $n$. An event of probability $p$ is therefore predicted to a relative accuracy $\eta$, on average over the data, once $M$ exceeds
$\sum_j[4c_j^2q^\star_j(1-q^\star_j)]^{-1}/(\eta^2p)$.

\paragraph{Typical events.} \Cref{eq:relbound,eq:chievent} hold for the
worst event, and for most events the learned model is far more accurate. To
first order in the errors of the occupations,
\begin{equation}
  \frac{p_{\qt}(A)-p_{q^\star}(A)}{p_{q^\star}(A)}
  =\sum_jg_j\,(\qt_j-q^\star_j),\quad
  g_j=\frac{1}{r^\star_j}\Big[\frac{p_{q^\star}(A^{(j)})}{p_{q^\star}(A)}-1\Big] ,
  \label{eq:sensitivity}
\end{equation}
where $A^{(j)}$ is the event $A$ with bit $j$ flipped in each of its
strings. This follows from \cref{eq:xorconv}, in which $p_q$ is linear in
each occupation. The relative error of the prediction is of the order
$[\sum_jg_j^2/(4c_j^2M)]^{1/2}$, while counting the event in the same $M$
strings has the relative error $(Mp)^{-1/2}$. The model is therefore the
more accurate of the two whenever $p\sum_jg_j^2/(4c_j^2)<1$, which holds
for rare events whose probability changes by a moderate factor when one bit
is flipped. The advantage is lost for events that are themselves a measure
of the occupations.

\paragraph{Example.} We take the $4\times4$ lattice with
$\theta=\varphi=\pi/8$, occupations drawn from $[0.02,0.15]$, and $200$
datasets of $M=10^4$ strings. The event that twelve or more of the $16$
bits read one has the probability $0.014$. The learned model predicts it
with a relative error of $0.8\%$, against $8.7\%$ for counting. For a connected cluster of at least eleven ones ($p=0.024$) the two errors are $0.7\%$ and $6.4\%$, and for at least thirteen ones ($p=0.004$) they are $1.1\%$ and $14\%$. The ratios are similar at $M=10^3$ and $M=10^5$, and
\cref{eq:sensitivity} reproduces the errors of the model. For the event of
at most three ones ($p=0.12$) the errors are $2.7\%$ and $2.6\%$, and the
model has no advantage. At $M=10^4$ the
median values of the bounds are $\kappa=4.5$ and $\Xi=0.10$, such that the
guarantees are far from the typical error, as for the TVD
(\cref{app:samples}).

\paragraph{Role of generated samples.} The model gives the probability of
an event in closed form only if the event is a parity or depends on few
qubits (\cref{app:moments}). For a collective event, such as the size of a
cluster or the outcome of a test applied to the whole string, the
probability is estimated from $N$ generated strings with the relative error
$(Np)^{-1/2}$. Generated strings reduce this error only, and the error of
the learned occupations remains. Rare events are thus the task in which
many samples are needed, and in which the cost of each classical sample
(\cref{sec:sampling}) is multiplied by the largest factor.

\subsection{Circuit coefficients of any set of qubits}\label{app:moments}
The factorization \cref{eq:factor} contains the coefficients
$c_S=\bra{\mathbf 0}\hat U^\dagger Z_S\hat U\ket{\mathbf 0}$ of the circuit, with
$Z_S=\prod_{j\in S}Z_j$. Training uses only the single-qubit coefficients
of \cref{eq:cj}. Here we give $c_S$ for any set, as a local average and as a
sum over even subgraphs. The consistency tests, the predictions of
correlations and the learning of the couplings rest on these two forms.

\paragraph{Cut-term formula.}
We call the edges and the vertex phases of $D$ its terms and write
$\theta_t$ for the angle of term $t$, with $\theta_t=\varphi_j$ for the
vertex term of qubit $j$. The final Hadamard layer turns $Z_S$ into
$X_S=\prod_{j\in S}X_j$, and moving $X_S$ through $D$ reverses the angle of
every term that anticommutes with it. These are the cut terms $C(S)$, the
edges between $S$ and its complement and the vertex terms inside $S$. With
$\hat U\ket{\mathbf 0}=H^{\otimes n}D\ket+^{\otimes n}$ and
$X_S\ket+^{\otimes n}=\ket+^{\otimes n}$, the expansion of
$\ket+^{\otimes n}$ over bitstrings $z$ gives
\begin{equation}
  c_S=\E_{z\sim\Unif}\Big[\prod_{t\in C(S)}e^{-2\ii\theta_t\chi_t(z)}\Big] ,
  \label{eq:cutterm}
\end{equation}
where $\chi_t(z)=\prod_{i\in t}(1-2z_i)$. The product depends only on the
bits of $S$ and of its neighbors, and the average factorizes over the
connected components of the cut terms. The cost of $c_S$ is thus
exponential in the size of this neighborhood only.

\paragraph{Even-subgraph expansion.}
Each factor of \cref{eq:cutterm} equals
$\cos(2\theta_t)-\ii\sin(2\theta_t)\chi_t(z)$. Choosing the sine branch on a
subset $T$ of the cut terms leaves a product of signs $1-2z_v$, and the
average removes every $T$ in which some vertex appears an odd number of
times. We call the remaining subsets even. Their size $|T|$ is even, because
every cut term contains exactly one vertex of $S$. Hence
\begin{equation}
  c_S=\sum_{\substack{T\subseteq C(S)\\ T\ \mathrm{even}}}
  (-1)^{|T|/2}\prod_{t\in T}\sin(2\theta_t)\prod_{t\in C(S)\setminus T}\cos(2\theta_t) .
  \label{eq:even}
\end{equation}
For a single qubit only the empty subset is even, and \cref{eq:even}
reduces to \cref{eq:cj}. For $\theta_{jk}=\varphi_j=\pi/8$ on every edge and vertex, a family that we denote by $\Fpi$, this is $c_j=2^{-(d_j+1)/2}$ for a qubit of degree $d_j$, that is $0.354$, $0.25$ and $0.177$ for degrees two, three
and four, in agreement with the exact coefficients to machine precision (\cref{app:checks}). The empty subset has a classical meaning. It is the parity average of bits that the terms of the circuit flip independently, and the other even subsets describe interference between sets of flips
(\cref{sm:coeff}).

\subsection{Pair ratio and the couplings}\label{app:ratio}
In the main text the couplings are learned from pair averages. By \cref{eq:factor}
the polarizations cancel when a parity average is divided by the
single-qubit averages of its qubits,
\begin{equation}
  R_S=\frac{m_S}{\prod_{j\in S}m_j}=\frac{c_S}{\prod_{j\in S}c_j} .
  \label{eq:ratio}
\end{equation}
For any product input with nonzero single-qubit averages this ratio
depends on the circuit alone. We evaluate it with \cref{eq:even}. Taking
the cosines of all cut terms out of the sum leaves the tangents
$\tau_t=\tan(2\theta_t)$,
\begin{equation}
  \begin{aligned}
  c_S&=N_S\prod_{t\in C(S)}\cos(2\theta_t),\\
  N_S&=\sum_{\substack{T\subseteq C(S)\\ T\ \mathrm{even}}}(-1)^{|T|/2}\prod_{t\in T}\tau_t .
  \end{aligned}
  \label{eq:tangents}
\end{equation}
The product $\prod_{j\in S}c_j$ contains the cosine of every cut term of
$S$ once and of every edge inside $S$ twice, so
$R_S=N_S/\prod_{e}\cos^2(2\theta_e)$ with the product over the edges inside
$S$.

For two qubits we call $R_{jk}$ the pair ratio. An even subset $T$ contains
for each other vertex $l$ both edges $(jl)$ and $(kl)$ or neither, so it
involves only the common neighbors of $j$ and $k$. Three cases cover the edges and the nearby pairs that we use. If $j$ and $k$ are joined by an edge that lies on no
triangle, only the empty subset is even, $N_{jk}=1$, and
\begin{equation}
  m_j\,m_k=m_{jk}\cos^2(2\theta_{jk})
  \label{eq:edgeratio}
\end{equation}
at any angles and for any occupations. If $j$ and $k$ are not joined and
have one common neighbor $l$, the one further even subset consists of the
two edges to $l$ and the two vertex terms, and
$R_{jk}=1+\tau_j\tau_k\tau_{jl}\tau_{kl}$. A pair at distance three or more
has $R_{jk}=1$. The expression for any number of common neighbors is given
in \cref{sm:coeff}.

\Cref{eq:edgeratio} is the relation quoted in the main text. It contains
one angle and no occupation, so each coupling follows from the averages of
its own edge, on the processor (\cref{sec:thermoruns}) and in a register of
spins (\cref{sec:applications}). The two-qubit example of
\cref{app:factor} is its simplest instance.

\section{Consistency tests and validation}\label{app:guarantees}
This appendix supports the paragraphs \emph{Guarantees} and \emph{Comparison
with other models} of the main text. We define the statistic $D_2$, which
tests from the data whether the model class of \cref{app:training} applies.
We then test the learned model on correlations that the fit never used,
against other generative models, with all training times, and on up to
$64$ qubits. The last subsection describes the exact methods that serve as
the reference.

\subsection{Consistency statistics}\label{app:bounds}
The guarantees of \cref{eq:tv,eq:hoeffding} assume that the data are
generated by the assumed circuit with independent input flips. We call such
a source realizable. By \cref{eq:factor} an edge parity of a realizable
source satisfies $m_{jk}=c_{jk}r_jr_k$, so the statistic
\begin{equation}
  D_2=\max_{(j,k)\in E}\Big|\frac{m_{jk}}{c_{jk}}-\frac{m_j}{c_j}\frac{m_k}{c_k}\Big|
  \label{eq:d2}
\end{equation}
is zero up to sampling noise. Correlated inputs, a wrong circuit
description, and device noise that is not of bit-flip type inflate it. As a
test we draw $M=10^6$ samples on a $3\times4$ lattice from a source whose
input flips are correlated while their single-qubit averages remain
compatible with independent flips. The fitted occupations deviate by
$0.016$ in total, which the upper bound of \cref{eq:tv} would report as the
error, but the true total variation distance (TVD) is $0.122$. The
statistic flags this source with $D_2=0.26$, against $0.02$ for realizable
data.

A departure that leaves all single and pair averages intact is caught at
the next order. For a connected set $S$ we define
$D_S=\big|m_S/c_S-\prod_{j\in S}m_j/c_j\big|$, which costs
$2^{O(|S\cup\partial S|)}$ operations through \cref{eq:cutterm}, and we call
$D_3$ its maximum over connected triples. We plant a three-qubit
correlation of strength $\eps$ on three disjoint triples of a $4\times4$
lattice, such that every single and pair average is unchanged, and take
$4\times10^6$ samples. In units of its sampling resolution, $D_2$ stays
below $0.7$ for every $\eps$, while $D_3$ reaches $5$, $10$ and $16$ at
$\eps=0.1$, $0.2$ and $0.3$. At $\eps=0.3$ the true TVD of $0.017$ exceeds
the upper bound of $0.015$. The guarantee is then lost, and $D_3$ detects
it where $D_2$ does not.

\subsection{Prediction of held-out correlations}\label{sec:accuracy}
\begin{figure*}[t]
  \centering
  \includegraphics[width=\textwidth]{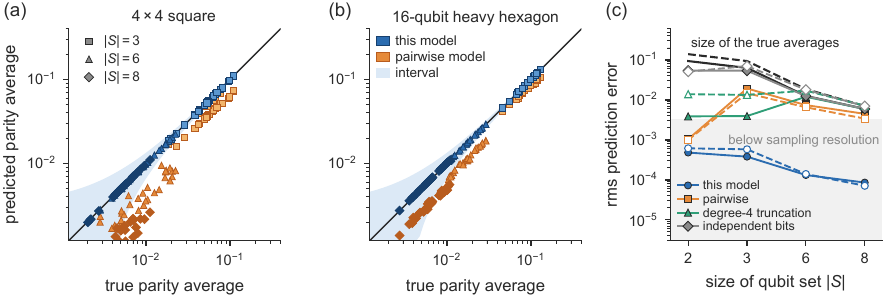}
  \caption{\textbf{Prediction beyond the fit} ($M=10^6$,
  $q_j\in[0.005,0.13]$). (a,b) Predicted against true parity averages of
  connected sets of three, six and eight qubits on a $4\times4$ square and a
  16-qubit heavy-hexagon lattice. Blue: this model, fitted to single-qubit
  averages only. Orange: pairwise maximum-entropy model fitted to the same
  samples. Band: the Hoeffding interval of a parity average measured directly from the $M$ samples. (c) Root-mean-square error of the
  predictions against the size of the set, for this model and three models
  fitted to the same samples (solid: square lattice, dashed: heavy
  hexagon). The pairwise model was trained on the pairs. Black curves:
  root-mean-square size of the true averages. Shaded: below the sampling
  resolution of a direct measurement.}
  \label{fig:heldout}
\end{figure*}

We test the prediction of higher correlations on a $4\times4$ square lattice
and a 16-qubit heavy-hexagon lattice with $\theta=\varphi=\pi/8$, occupations
drawn from $[0.005,0.13]$ and $M=10^6$ samples (\cref{fig:heldout}). From the
$16$ fitted occupations the learned model predicts all $120$ pair parities,
random connected sets of three, six and eight qubits, and the nine
plaquettes of the square lattice. Predictions lie within the Hoeffding interval $\sqrt{2\ln(2/\delta)/M}$ of a direct measurement of that parity
[\cref{fig:heldout}(a,b)]. The root-mean-square errors lie between
$7\times10^{-5}$ and $6\times10^{-4}$, for parity averages of
root-mean-square size $0.006$ to $0.14$ [\cref{fig:heldout}(c)].

We fit three classical models to the same samples: independent bits, a
pairwise maximum-entropy model with $n+\binom n2$ parameters fitted to all
single and pair averages, and a degree-four Fourier truncation that is
given the circuit and the learned occupations. The pairwise model
reproduces the pairs it was trained on. Its error on the triples is $20$ to
$60$ times that of the learned model, and it under-predicts every held-out
set. Its exact TVD to the target is $0.15$ on the square and $0.14$ on the
heavy-hexagon lattice, against $0.002$ for the learned model. The
degree-four truncation errs by $0.004$ to $0.014$ on pairs and triples, and
on sets of six and eight qubits its error equals the size of the parity
itself. The pairwise model has more parameters and uses more of the data
than ours, and we attribute its larger error to the missing circuit.

\subsection{Comparison with other generative models}\label{sec:baselines}
\begin{figure*}[t]
  \centering
  \includegraphics[width=\textwidth]{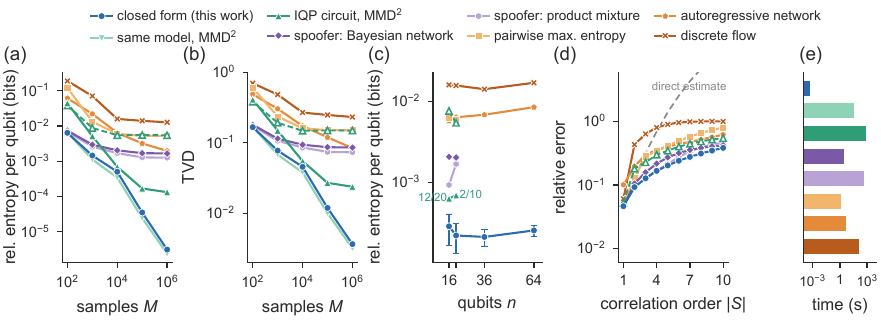}
  \caption{\textbf{Comparison with other generative models} (square
  lattice, $\theta=\varphi=\pi/8$, $q_j\in[0.02,0.13]$, same training samples
  for all models). (a) Exact relative entropy between target and trained
  model per qubit against the number of training samples, on a $4\times5$
  lattice. For the IQP circuit with trainable gates, filled triangles
  average the random starts whose training succeeds and open triangles
  those whose training fails. (b) Exact TVD on the same lattice. (c) The
  relative entropy of (a) at $M=10^4$ against the number of qubits. For our
  model the points are means over $20$ independent training sets ($5$ at
  $64$ qubits) and the bars their standard deviation. The other models are
  trained on one set. Labels
  give the number of successful IQP starts out of all starts. Models that
  need the full distribution stop at $20$ qubits. (d) Relative
  root-mean-square error of predicted correlations of order $|S|$ at $n=20$
  and $M=10^4$. The IQP curve is the start with the median training loss,
  which fails. Gray dashed line: error of estimating each correlation
  directly from the data. The two spoofers are the classical samplers
  fitted to the trained closed-form model~\cite{crognaletti}. (e) Training
  time at $n=20$ and $M=10^4$, in the order of the legend, read column by
  column.}
  \label{fig:baselines}
\end{figure*}

We ask how much the closed form loses against iterative training, and how
much the known circuit gains. \Cref{fig:baselines} compares our model with five
generative models trained on the same samples of a $4\times5$ lattice. Two
are quantum models trained by gradient descent on the squared maximum mean
discrepancy (MMD$^2$)~\cite{gretton,liuwang,recio}: our model with the
occupations as the only parameters, and an IQP circuit Born
machine~\cite{coyle,recio} with trainable gates on the same graph. Three
are classical models trained on the likelihood: a pairwise maximum-entropy
model~\cite{ackley,schneidman}, a masked autoregressive
network~\cite{made}, and a discrete flow~\cite{discreteflows}. Two further
classical samplers, a Bayesian network~\cite{pearl} and a mixture of
product distributions, are fitted to the trained closed-form model as in
Ref.~\cite{crognaletti}. We first give the results and then define every
model, with its equations and training settings, such that the comparison
can be repeated. The code of all models is in the
repository~\cite{repo}.

\paragraph{Results.}
The relative entropy of the closed form falls as $1/M$, from
$6\times10^{-3}$ bits per qubit at $M=10^2$ to $3\times10^{-6}$ at $M=10^6$
[\cref{fig:baselines}(a)], and its TVD falls to $0.004$
[\cref{fig:baselines}(b)]. Gradient training of the same model reaches a
relative entropy that is lower by a quarter to a third for $M\ge10^3$,
because its loss also uses the higher correlations in the data. It takes
$7\times10^4$ times longer, $32$~s against $0.44$~ms on the same laptop
processor [\cref{fig:baselines}(e)]. We specify the processor and what
each time includes under \emph{Training times} below.

The IQP circuit with trainable gates contains the target, yet its training
outcome is set by the random starting point. At $M=10^4$ and $16$ or $20$
qubits a start ends either within a factor of three of the closed form,
between $5.6\times10^{-4}$ and $7.8\times10^{-4}$ bits per qubit, or ten
times higher, between $4.5\times10^{-3}$ and $1.1\times10^{-2}$, where the
pairwise model also saturates. Training succeeds from $12$ of $20$ starts
at $16$ qubits and from $2$ of $10$ at $20$ qubits. With so few starts we
cannot determine how the success rate depends on the size, and we restrict
our statements to $20$ qubits.

At $M=10^6$ the autoregressive network and the flow reach
$2\times10^{-3}$ and $10^{-2}$ bits per qubit, and the three classical
models level off at a TVD between $0.08$ and $0.23$. At $M=10^4$ the closed
form stays between $2\times10^{-4}$ and $3\times10^{-4}$ bits per qubit from
$16$ to $64$ qubits, averaged over independent training sets, while the two
networks are $20$ to $70$ times less accurate [\cref{fig:baselines}(c)]. The learned model also predicts
correlations of order two and higher more accurately than a direct estimate
from the same data [\cref{fig:baselines}(d)]. Our model is given the circuit
and the classical models are not, so the comparison measures the value of
this prior.

The two classical samplers are given the circuit and the learned
occupations and are fitted to the correlations of the trained model, which
\cref{eq:factor} gives in closed form~\cite{crognaletti}. Both level off
beyond $M=10^3$, at $1.7\times10^{-3}$ and $1.3\times10^{-3}$ bits per
qubit. At $M=10^6$ they are $530$ and $400$ times less accurate than the
model they were fitted to, with a TVD of $0.09$ and $0.07$. These samplers are given the trained model, so their error is an error of generation and not of training (\cref{sec:spoofing}).

\paragraph{Target and data.}
The occupations are drawn uniformly from $[0.02,0.13]$. All models receive
the same $M$ strings, with one instance and one training set per size, and
the training sets at $n=20$ are nested. On four further
$4\times5$ instances the closed form, the gradient training of the same
model, the pairwise model and the autoregressive network give relative
entropies within a factor of $3.5$ of those in \cref{fig:baselines}(a) at
every $M$, in the same order.

\paragraph{MMD$^2$ loss.}
The maximum mean discrepancy~\cite{gretton} compares a model $p$ with the
data distribution $\tilde p$ through a kernel $k$,
\begin{equation}
  \begin{aligned}
  \mathrm{MMD}^2={}&\E_{x,x'\sim p}[k(x,x')]-2\,\E_{x\sim p,\,x'\sim\tilde p}[k(x,x')]\\
  &+\E_{x,x'\sim\tilde p}[k(x,x')] .
  \end{aligned}
\end{equation}
It was introduced as a loss for circuit Born machines in
Ref.~\cite{liuwang}, and for IQP circuits every term is computed
classically~\cite{recio}. For the Gaussian kernel
$k(x,x')=\exp(-|x-x'|^2/2\sigma^2)$ on bitstrings the loss is a weighted
sum over parities,
\begin{equation}
  \begin{aligned}
  \mathrm{MMD}^2&=\sum_{S\neq\emptyset}w(S)\,(m_S-\mt_S)^2,\\
  w(S)&=p_\sigma^{|S|}(1-p_\sigma)^{n-|S|},
  \end{aligned}
  \label{eq:mmdparity}
\end{equation}
where $m_S$ and $\mt_S$ are the parity averages of the model and of the
data and $p_\sigma=(1-e^{-1/2\sigma^2})/2$. We average
\cref{eq:mmdparity} over three bandwidths,
$\sigma=\sqrt n\times\{1,\tfrac12,\tfrac14\}$, and evaluate the sum over
all $2^n$ subsets exactly, with $\mt_S$ from the Walsh--Hadamard transform
of the empirical distribution. The loss therefore has no estimator noise.
All gradient trainings use the Adam optimizer~\cite{adam}.

\paragraph{Same model trained on MMD$^2$.}
The first quantum model is the model of this work with the circuit known.
Its parities are $m_S=c_S\prod_{j\in S}(1-2q_j)$ by \cref{eq:factor}, with
the exact coefficients $c_S$, and the $n$ occupations are the only
parameters. We write $q_j=1/(1+e^{-u_j})$, start from $q_j=0.25$, and
minimize \cref{eq:mmdparity} over $u$ by $2000$ Adam steps with a learning
rate of $0.05$.

\paragraph{IQP circuit trained on MMD$^2$.}
The second quantum model is an IQP circuit Born
machine~\cite{coyle,recio}, $p(x)=|\bra x H^{\otimes n}\hat D
H^{\otimes n}\ket{\mathbf 0}|^2$, with a trainable angle $\theta_{jk}$ of
the gate $e^{\ii\theta_{jk}Z_jZ_k}$ on every edge of the same graph and a
trainable vertex phase $\varphi_j$. A further $ZZ$ gate of trainable angle
$\alpha_j$ couples each qubit to its own unmeasured ancilla. Tracing out
the ancilla is a bit flip of the qubit with probability $\sin^2\alpha_j$,
so the parities are
$m_S=c_S(\theta,\varphi)\prod_{j\in S}\cos2\alpha_j$ and the family
contains the target exactly. On the $4\times5$ lattice it has $31$ edge
angles, $20$ phases and $20$ ancilla angles. We train it by $3000$ Adam
steps with a learning rate that decays from $0.02$ to $10^{-3}$ on a
cosine schedule, and keep the parameters of the lowest loss. The gate
angles and phases start from random values of standard deviation $0.2$,
and the ancilla angles from $0.30\pm0.05$. We use $20$ independent starts
at $n=16$, $10$ at $n=20$ and $M=10^4$, and $3$ at the other values of $M$.

The outcomes fall into two groups, which we separate at the largest gap in
the final training loss, so a user can recognize a failed start without
knowing the target. The failed starts end with several gate angles and
phases far from their target values. \Cref{fig:baselines}(a,b,c) shows the
geometric mean within each group. Away from $M=10^4$ a start belongs to the
group it falls into at $M=10^4$, which leaves one successful and two failed
starts, and we do not interpret the IQP results there.

Ref.~\cite{recio} uses wider kernels and sets the initial angles from the
means and covariances of the data, and both choices may raise the success
rate. For bandwidths $\sigma^2\ge cn$ with constant $c$, as here, a
classical sampler matches the MMD$^2$ to any fixed accuracy in polynomial
time~\cite{crognaletti}. Our comparison does not rely on the loss, because
every model is scored by its exact distance to the target.

\paragraph{Pairwise maximum-entropy model.}
The distribution of maximal entropy with prescribed single and pair
averages is the Ising model, or fully visible Boltzmann
machine~\cite{ackley,schneidman},
\begin{equation}
  p(x)=\frac{1}{\mathcal Z}\exp\Big[\sum_jh_j\sigma_j+\sum_{j<k}J_{jk}\sigma_j\sigma_k\Big],
  ~\sigma_j=(-1)^{x_j},
\end{equation}
with $n$ fields and all $\binom n2$ couplings. We fit it to the averages
$\mt_j$ and $\mt_{jk}$ of the data by maximizing the likelihood, which is a
convex problem. The partition function $\mathcal Z$ is summed exactly over
the $2^n$ strings, a ridge penalty $(\lambda/2)(\sum_jh_j^2+\sum_{j<k}J_{jk}^2)$
with $\lambda=1/M$ keeps the parameters finite, and a quasi-Newton
optimizer (L-BFGS) runs to convergence.

\paragraph{Autoregressive network.}
An autoregressive model factorizes the distribution by the chain rule,
$p(x)=\prod_{d=1}^np(x_d|x_1,\dots,x_{d-1})$, and a neural network returns
the logit of each conditional probability. We use the masked autoencoder
for distribution estimation (MADE)~\cite{made}: a single network of dense
layers with rectified-linear activations whose weights are masked such
that output $d$ depends on the inputs $1$ to $d-1$ only, with a masked
linear connection from the input to the output added. One pass gives all
$n$ conditionals and thus the exact likelihood of a string. We maximize
the likelihood of the training strings with Adam at a learning rate of
$10^{-3}$ and a weight decay of $10^{-5}$, in batches of $256$ strings
($512$ for $M\ge10^5$) and for at most $2\times10^4$ steps.

\paragraph{Discrete flow.}
A discrete flow~\cite{discreteflows} maps a string $x$ by an invertible
transformation to a latent string $z$ with independent bits. Each layer is
autoregressive, $z_d=x_d\oplus\mu_d(x_1,\dots,x_{d-1})$, where
$\mu_d\in\{0,1\}$ is the thresholded output of a masked network of the
type above ($256$ units, two hidden layers), and consecutive layers run
through the bits in opposite order. A bijection of bitstrings needs no
Jacobian, so $p(x)=\prod_db_d(z_d)$ with trainable probabilities $b_d$ of
the latent bits. The threshold has no gradient, and we train with the
straight-through estimator~\cite{bengiost}, which uses the hard decision in
the forward pass and the gradient of a sigmoid of temperature $\tau$ in
the backward pass. The optimizer settings are those of the autoregressive
network.

\paragraph{Selection of the networks.}
Both networks hold out a tenth of the training strings and stop when the
likelihood of this part has not improved in twelve consecutive
evaluations. For each size we select their hyperparameters at $M=10^4$ by
the validation likelihood, from $\{64,256,1024\}$ hidden units times
$\{1,2,3\}$ hidden layers for the autoregressive network and from
$\{1,2,4\}$ flow layers times $\tau\in\{0.1,0.5\}$ for the flow. The
smallest networks are selected, and the relative entropy varies by less
than a factor of two across each grid.

\paragraph{Classical samplers fitted to the trained model.}
The two samplers of Ref.~\cite{crognaletti} receive the circuit and the
learned occupations $\qt$. They are fitted to the exact parities
$m_S=c_S\prod_{j\in S}(1-2\qt_j)$ of the trained model and see no samples.
The first is a Bayesian network~\cite{pearl},
$p(x)=\prod_jp(x_j|x_{P_j})$, in which bit $j$ depends on a set $P_j$ of
at most eight earlier bits, its parents. The conditional tables are the
exact marginals of the model on a bit and its parents. We add the parents
of each bit one at a time, each time the one that lowers the conditional
entropy most, for three orderings of the bits (breadth-first through the
Chow--Liu tree~\cite{chowliu} of the pair mutual information,
breadth-first through the interaction graph, and the order of the labels),
and we keep the ordering with the lowest cross-entropy. The second sampler
is a mixture of $R=1000$ product distributions with equal weights,
$p(x)=R^{-1}\sum_{a=1}^R\prod_jb_{aj}(x_j)$. Its parities are
$R^{-1}\sum_a\prod_{j\in S}(1-2b_{aj})$ with $b_{aj}$ the probability that
bit $j$ of component $a$ reads one, and $32{,}000$ Adam steps fit them to
the parities of the model up to order ten. We test both samplers on
further circuits in \cref{sec:spoofing}.

\paragraph{Scoring.}
For $n\le20$ every model provides its full distribution, and all relative
entropies, correlation errors and values of the TVD are exact. The errors
in \cref{fig:baselines}(d) are root-mean-square errors over all subsets of
a given size, divided by the root-mean-square size of the true
correlations. For $n=36$ and $64$ the relative entropy is estimated from
$5000$ and $1000$ held-out strings with exact target likelihoods
(\cref{app:transfer}), which requires a model with an explicit likelihood.
For the two networks, \cref{fig:baselines}(b) shows training runs with
default hyperparameters, whose relative entropies agree with those of the
tuned networks to within a quarter at every $M$.

\paragraph{Training times.}
The times in \cref{fig:baselines}(e) are wall-clock times at $n=20$ and
$M=10^4$ on one laptop processor (Intel Core i7-12700H, $14$ cores, $20$
logical processors), with each model running alone. The five trained
models ran with $20$ threads and the fits of the two samplers with $14$.
For the closed form we time the evaluation of \cref{eq:inversion} from the
$M\times n$ array of training bits, including the visibilities of
\cref{eq:cj}, averaged over $200$ repetitions. It takes $0.44$~ms, the time
of $nM=2\times10^5$ additions. A single evaluation at $M=10^4$ takes
$2$~ms at $n=36$ and $4$~ms at $n=64$. For gradient training of the same
model we time the $2000$ optimization steps ($32$~s), and for the pairwise
model the optimization ($1.4$~s). Both exclude the transform of the data
into its $2^n$ parity averages. For the IQP circuit we time $150$ steps of
$0.25$~s each and multiply by the $3000$ steps of a training, which gives
$12$~min for one start. For the networks we time the complete training at
the selected hyperparameters, $4$~s for the autoregressive network and
$2.3$~min for the flow. For the samplers we time the fit to the trained
model, $3$~s for the Bayesian network and $8$~min for the mixture. These
numbers depend on the machine and on the implementation, and we use them
only for the orders of magnitude.

\subsection{Learning curves and exact validation at scale}\label{sec:scale}
\begin{figure}[t]
  \centering
  \includegraphics[width=\columnwidth]{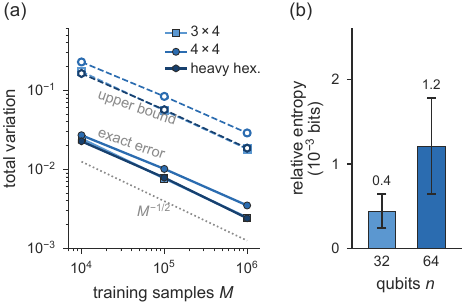}
  \caption{\textbf{Accuracy against data.} (a) Exact TVD between the
  learned model and the target (solid lines, filled markers) and the upper
  bound $\sum_j|\qt_j-q^\star_j|$ of \cref{eq:tv} (dashed lines, open markers)
  against the number of training samples, for $3\times4$ and $4\times4$
  square and 16-qubit heavy-hexagon lattices, averaged over $15$ training
  sets. The dotted line shows the slope $M^{-1/2}$. (b) Relative entropy
  between the target and the learned model on $4\times8$ ($n=32$) and
  $4\times16$ ($n=64$) strips, from exact log-likelihoods on $10^5$ and
  $5\times10^4$ held-out samples. Bars are $95\%$ confidence intervals.
  Training used $2\times10^5$ and $10^5$ samples.}
  \label{fig:learning}
\end{figure}

\Cref{fig:learning}(a) shows the exact TVD between the learned model and
the target against the number of samples, on three lattices with
$\theta=\varphi=\pi/8$ and occupations in $[0.005,0.13]$. The error falls
as $M^{-1/2}$ and reaches $0.002$ to $0.004$ at $M=10^6$. It never exceeds
the upper bound of \cref{eq:tv}, evaluated here with the true occupations,
which is larger by a factor of seven to eight. The bound is loose because it holds for every event simultaneously.

Beyond $n\approx24$ the model distribution can no longer be tabulated, but
on strips a two-replica transfer matrix gives $p_q(x)$ for any string, any
marginal, and exact samples at cost $O(w4^w)$ per column of a strip of
width $w$ (\cref{app:transfer}). On $4\times8$ and $4\times16$ strips with occupations in
$[0.05,0.13]$ the relative entropy between target and learned model,
computed from exact log-likelihoods of held-out samples, is
$(0.4\pm0.2)\times10^{-3}$ and $(1.2\pm0.6)\times10^{-3}$ bits for the
whole register [\cref{fig:learning}(b)]. All $3\times3$ block marginals are
within a TVD of $0.008$ of the target, and the parities of $2\times4$
blocks lie within their confidence intervals.

\subsection{Exact reference methods}\label{app:transfer}
The samples, likelihoods and collision ratios on square lattices
(\cref{fig:training,fig:circuits}) come from exact classical simulations,
which we describe here. We chose these lattices because they are easy to
simulate exactly, and we make no hardness claim for them. The methods
combine known elements. An amplitude of an IQP circuit is a partition
function of Ising spins with imaginary couplings~\cite{bms16,fujiimorimae}.
Bit-flip noise is included by summing over a second copy of the spins, as
in the contraction of the doubled tensor network of a noisy
circuit~\cite{noh}. The sum is contracted along the narrow
direction of the lattice at a cost that is exponential in its width
only~\cite{markovshi}, and samples are drawn by sweeping through the
lattice~\cite{napp}.

\paragraph{Two-replica transfer matrix.}
We write the amplitude $\bra x\hat U\ket{\mathbf 0}$ as a sum over strings $z$ with
the phase $\Phi(z)$ of $D$, square it, and average over the hidden flips,
\begin{equation}
  p_q(x)=2^{-2n}\sum_{z,z'}e^{\ii[\Phi(z)-\Phi(z')]}
  \prod_j(-1)^{x_j(z_j\oplus z'_j)}\,r_j^{z_j\oplus z'_j} .
  \label{eq:tworeplica}
\end{equation}
The two strings $z$ and $z'$ are the two replicas, one from the amplitude
and one from its complex conjugate. Each qubit carries a pair $(z_j,z'_j)$
with four values, and summing over an output bit forces the two replicas
to agree. On a strip of width $w$ we contract \cref{eq:tworeplica} column
by column. The state of a column has $4^w$ entries. The phases within a
column multiply it entrywise, and the gates between neighboring columns
factorize into one $4\times4$ matrix per row, so a step costs $O(w4^w)$
operations. Contracting with all bits observed gives the exact likelihood,
and summing over a part of the bits gives marginals. For sampling, a
backward pass with all later bits summed is combined with a forward pass
that draws one column at a time from its exact conditional distribution.

\paragraph{Qubit-by-qubit sweep.}
On wider lattices we sweep one qubit at a time instead of one column. We
add the qubits in reading order, row by row, on a lattice with $w$ qubits
per row. When qubit $j$ is added, we apply its vertex phase and its gates
to the left and to the upper neighbor. The upper neighbor has then
received all of its gates and can be removed, so the stored state always
covers the last $w+1$ qubits. How a qubit is removed depends on the task.
To sample the bare circuit, we store the $2^{w+1}$ amplitudes of these
qubits and measure the finished qubit in the $X$ basis, which is the
final Hadamard gate followed by the readout. A sample of
$p_q$ follows by flipping each bit with probability $q_j$
[\cref{eq:xorconv}]. To compute the likelihood of a given string $x$, we
store the two-replica state of \cref{eq:tworeplica} with $4^{w+1}$ entries
and sum the pair $(z_j,z'_j)$ of the finished qubit with the weight of its
observed bit $x_j$. In this way we obtain exact samples on lattices of
width up to $20$ (\cref{sec:sampling}) and exact likelihoods up to
$8\times8$ qubits.

\paragraph{Collision ratio.}
The collision ratio $Z_0=2^n\sum_zp_0(z)^2$ of \cref{eq:z0} contains the
fourth power of the amplitude and therefore four copies of the phase
string. Summing over the output forces the bitwise sum of the four copies
to vanish, which leaves three free copies and eight values per qubit. We
run the qubit-by-qubit sweep on this state of $8^{w+1}$ entries and obtain
$Z_0$ exactly for $w\le6$ [\cref{fig:circuits}(b)].

\paragraph{Estimating the relative entropy.}
On lattices too large for enumeration we estimate
$\KL(p_{q^\star}\|p_{\qt})$ from $K$ strings $x\sim p_{q^\star}$ that were
not used in training. With the exact ratio
$\lambda(x)=p_{\qt}(x)/p_{q^\star}(x)$, the average of $-\ln\lambda$ has a statistical
error of the order $\sqrt{2\,\KL/K}$, which exceeds the value itself once
the model is accurate. We average $\lambda-1-\ln\lambda$ instead, which has the same
expectation but non-negative terms of second order in the error of the
model. Its relative error is a few percent for $K\sim10^3$. We quote
relative entropies in bits.

We checked these methods against each other and against exact
enumeration up to $20$ qubits, where they agree to twelve digits or
better. The repository~\cite{repo} contains the code of the methods and
the tests that repeat these checks (\cref{app:checks}).

\section{Deployment on a noisy processor}\label{sec:deploy}
In this appendix we describe how we generate the learned model on quantum
processors. We support two statements of the main text: a processor
generates the model to within a few percent on $102$ qubits
(\cref{fig:processor}), and the same identity reads the occupations and
couplings of $100$ qubits.
We describe the two ways of generating the learned distribution and the
reading and compensation of the device occupations. We then report the run
on a lattice of $102$ qubits, the thermometry and dynamics on $100$ qubits,
and a designed graph on $100$ qubits, and we summarize the runs of routed
graphs. The simulations on processor noise models that preceded the runs,
the further thermometry data and the routed runs in full are in
\cref{sm:hardware}.

\emph{Processors and access.} All processor data are from two IBM Quantum
systems of the Nighthawk~r2 type, \texttt{ibm\_phoenix} (P) and
\texttt{ibm\_chicago} (C). Each has $120$ transmon qubits on a square lattice
with rows of ten, $218$ tunable couplers, and a native controlled-$Z$ gate.
We reached them through the Haiqu SDK~\cite{haiqusdk}, which compiles a circuit once and returns expectation values of chosen Pauli-$Z$ products for every job setting. A job holds up to $64$ settings of typically $2048$ to $8192$ shots. The quoted repetition rate of processor P is $109.7$~kHz, so the largest jobs, with $5\times10^5$ shots, take about $5$~s on the processor itself, and $10^6$ samples take about ten seconds.
The runs took place between 24 November and 5 December 2026. We identify
a run by its processor and graph, and \cref{tab:runs} in \cref{sm:hardware}
names the folder of the repository~\cite{repo} that holds its data.

\subsection{Two routes of generation}
The first route prepares the randomized input on the device: for each input
string $y\sim B_{\qt}$ we prepare $\ket y$ with $X$ gates, run $\hat U$,
and measure. The second route runs only the base circuit on $\ket{\mathbf 0}$ to
obtain samples $z\sim p_0$ and adds an independently drawn $y$ to each in
software. By \cref{eq:xorconv} the two routes give the same distribution on
an ideal device, and on noisy simulators they agree within confidence
intervals. The processor runs below use the first route, with the input
bits as parameters of one compiled circuit.

\subsection{Device thermometry and compensation}
Preparation and readout errors of a device are bit flips and combine with
the intended input flips into one effective occupation per qubit. We therefore
run the base circuit on $\ket{\mathbf 0}$, which we call the bare circuit, once and
obtain the occupations $q^{\mathrm{dev}}_j$ of the device from
\cref{eq:inversion} (\cref{sec:applications} places this \emph{thermometry} among other spin systems). A target occupation
$q^\star_j\ge q^{\mathrm{dev}}_j$ is reached by adding only the
missing flips, at the rate
\begin{equation}
  q^{\mathrm{add}}_j=\frac{q^\star_j-q^{\mathrm{dev}}_j}{1-2q^{\mathrm{dev}}_j},
  \label{eq:compensate}
\end{equation}
since polarizations multiply when independent flips are composed. Added
flips only lower the polarization, so a target below the device occupation
on any qubit requires a run with less noise. If two runs through the same
device differ only in their input flips, the ratio of their single-qubit
averages gives the added polarization without knowledge of the
visibilities $c_j$.

On a noisy simulator with preparation and readout flips, compensated
generation reaches the sampling floor, and the statistic $D_2$ of
\cref{eq:d2} flags noise that is not of bit-flip type
(\cref{sm:hardware}).

\subsection{Lattice run on $102$ qubits}\label{sec:device}
This subsection documents the data of \cref{fig:processor}, taken on
processor P. The state of a processor changes with time, so the run cannot
be repeated exactly, and we record here what was run. \Cref{sm:hardware}
summarizes all processor runs of this work, and the repository~\cite{repo}
stores their measured data.

\emph{Circuit.} Each qubit carries an input rotation $R_X(\pi y_j)$ that
prepares the input bit $y_j$, followed by a Hadamard gate, the gates
$e^{\ii\theta Z_jZ_k}$ on every coupler of the model graph with
$\theta=\pi/16$, and a second Hadamard gate. There are no vertex phases, so
$c_j=\cos^{d_j}2\theta$ for a qubit with $d_j$ couplers. The angle and the
input bits are parameters of one circuit, which is compiled once with the
qubit placement fixed and no routing and serves every run of both arms. For
the $102$-qubit graph it has $318$ controlled-$Z$ gates in eight layers and
$1735$ single-qubit gates.

\begin{figure*}[t]
  \centering
  \includegraphics[width=\textwidth]{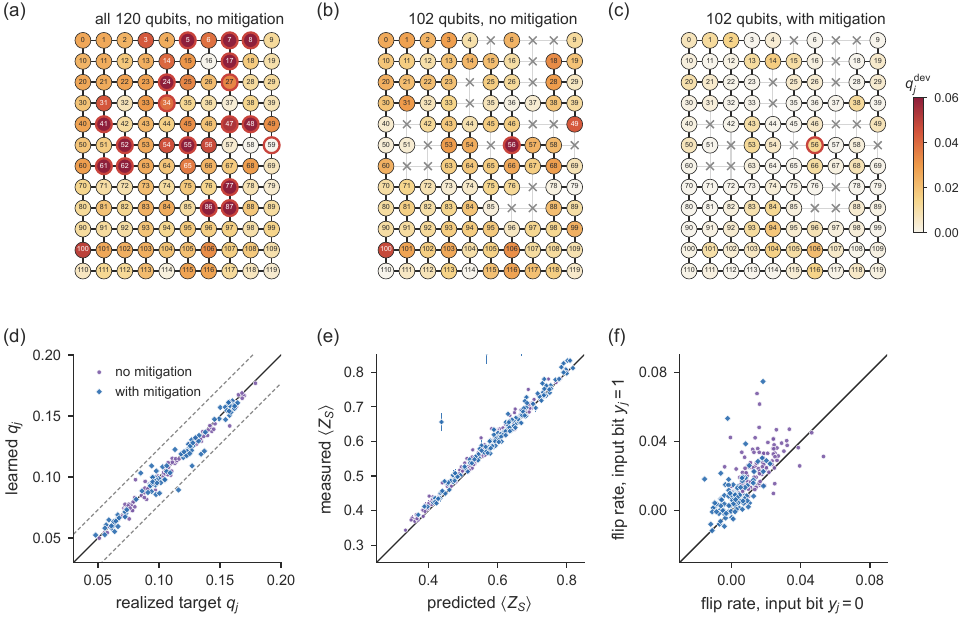}
  \caption{\textbf{Processor run, all qubits} ($\theta=\pi/16$).
  (a) Occupations $q^{\mathrm{dev}}_j$ from the bare circuit on all $120$
  qubits, without mitigation. Numbers are the qubit labels of the device.
  Red rims mark the $18$ qubits that the exclusion rule removes. (b),(c) The
  same for the $102$-qubit run, without and with mitigation. Crosses:
  excluded qubits. The red rim marks the one qubit that the rule flags in
  this run. The color scale ends at $0.06$. (d) Learned against
  realized target occupations for all $102$ qubits. Dashed lines: largest
  half-width of the intervals of \cref{eq:hoeffding}. (e) Measured against
  predicted held-out correlators of two to five qubits, with one standard
  error. Three sets of the mitigated arm that contain one unstable qubit lie
  far above the line. (f) Flip rate of each qubit in the runs where its own
  input bit is set against the runs where it is not.}
  \label{fig:device_all}
\end{figure*}

\emph{Choice of the qubits.} A first pass used all $120$ qubits
[\cref{fig:device_all}(a)]. We excluded a qubit if the magnitude of its
flip rate exceeded $0.05$ with or without mitigation, in the bare circuit or
in a run with $\theta=0$. This rule removes eighteen qubits. It uses only runs
without a target, and we applied it before the run with a target. The remaining
$102$ qubits are connected. The model graph is the device graph restricted
to them: $159$ couplers, with $4$, $12$, $54$ and $32$ qubits of degree one
to four. In the second pass the rule flags one further qubit, at $0.063$
[\cref{fig:device_all}(b),(c)]. We kept it in the spectrum statistics and
left the four held-out sets that contain it out of the correlator
statistics.

\emph{Protocol.} Each of the two arms, without and with error mitigation,
consists of two jobs. The calibration job has seven runs of $8192$ shots:
three at $\theta=0$ (no input, and the first or the last input bit flipped,
which checks that the observables address the intended qubits) and four at
$\theta=\pi/16$ (the bare circuit and three copies with one input bit
flipped). A flipped input bit changes known signs only, which the analysis
undoes, so the four runs give $q^{\mathrm{dev}}_j$ by \cref{eq:inversion}.
The target occupations $q^\star_j$ are drawn once, uniformly from
$[0.06,0.16]$. The input flip rates $q^{\mathrm{add}}_j$ follow from
\cref{eq:compensate}, with negative device occupations set to zero.

On the processor an input string is one setting of the compiled circuit,
so the input flips cannot be drawn anew in every shot. We instead prepare
$K=32$ fixed input strings in the second job and run each for $4096$
shots. Bit $j$ is set to one in $k_j$ of the $32$ strings, chosen at
random, and the fraction $k_j/32$ realizes the rate $q^{\mathrm{add}}_j$.
The product $32\,q^{\mathrm{add}}_j$ is in general not an integer, and we
take for $k_j$ one of its two neighboring integers at random, with the
probabilities that give $32\,q^{\mathrm{add}}_j$ on average. We choose
$K$, which fixes the step $1/32$ of the realized rates and,
with $4096$ shots per string, the $1.3\times10^5$ shots of the job.
Each arm uses its own device occupations and its
own strings and requests $1.9\times10^5$ shots in total. The measured
observables are $Z_j$ for all qubits and $40$ random connected sets of each
size from two to five. The mitigated arm uses the mitigation of the Haiqu
SDK with dynamical decoupling, readout mitigation and its further
post-processing switched on and randomized compiling switched
off~\cite{haiqusdk}.

\emph{Analysis.} A set input bit flips the output bit of its qubit and
changes nothing else. In a run with the input string $y$ the average of
qubit $j$ is therefore $(-1)^{y_j}c_j(1-2q^{\mathrm{dev}}_j)$, and its mean
over the $32$ strings is $c_j(1-2q^{\mathrm{dev}}_j)(1-2k_j/32)$. We apply
\cref{eq:inversion} to this mean and obtain the learned occupation. We
compare it with the target that the strings realize, which is the device
occupation composed with the prepared rate,
$q^{\mathrm{dev}}_j+(1-2q^{\mathrm{dev}}_j)k_j/32$. This realized target
differs from $q^\star_j$ by the rounding of $k_j$, by at most $1/32$. The
intervals are those of \cref{eq:hoeffding} with $\delta=0.05$ jointly over
the qubits, summed for the calibration and for the input runs, and have
half-widths of $0.018$ to $0.023$.

For a held-out set $S$ the input string changes the sign of the
correlator by $\prod_{j\in S}(-1)^{y_j}$. We multiply each run by this
known sign, average over the strings, and compare the result with
$c_S\prod_{j\in S}(1-2q_j)$, where the $q_j$ are the single-qubit values
obtained from the same runs in the same way. The coefficient $c_S$ follows
from the couplers that leave $S$: it is $\cos^{m}2\theta$ for $m$ such
couplers when they contain no cycle, and a sum over their even subgraphs
otherwise [\cref{eq:even}].
\begin{table}[t]
\caption{Processor run on $102$ qubits at $\theta=\pi/16$ on processor P.
Raw: without error mitigation. Polarization of the bare circuit: measured
$\langle Z_j\rangle$ divided by its ideal value $c_j$, which equals
$1-2q^{\mathrm{dev}}_j$. Spectrum error: learned minus realized target
occupation. Correlator excess: measured over predicted held-out correlator,
minus one, for the $156$ sets without the flagged qubit. Input-bit effect:
flip rate of a qubit in the runs where its own input bit is set, minus the
runs where it is not.}
\label{tab:device}
\begin{ruledtabular}
\begin{tabular}{lcc}
 & Raw & Mitigated \\
\hline
Flip rate at $\theta=0$, mean & $0.0117$ & $-0.0005$ \\
$q^{\mathrm{dev}}_j$, mean & $0.0167$ & $0.0025$ \\
$q^{\mathrm{dev}}_j$, smallest & $-0.004$ & $-0.016$ \\
$q^{\mathrm{dev}}_j$, largest & $0.063$ & $0.021$ \\
Polarization of the bare circuit, mean & $0.967$ & $0.995$ \\
Spectrum error, rms & $0.004$ & $0.006$ \\
Spectrum error, largest & $0.017$ & $0.027$ \\
Qubits inside the interval & $102$ & $101$ \\
Correlator excess, median & $2.0\%$ & $1.7\%$ \\
\quad pairs & $0.9\%$ & $0.9\%$ \\
\quad five qubits & $4.4\%$ & $3.6\%$ \\
Sets with excess above $5\%$ & $17\%$ & $14\%$ \\
Input-bit effect & $0.010(1)$ & $0.008(2)$ \\
\end{tabular}
\end{ruledtabular}
\end{table}

\emph{Results.} \Cref{tab:device} and \cref{fig:device_all} give the results
for all qubits. Without mitigation the single-qubit averages of the bare
circuit are $97\%$ of their ideal values $c_j$. This ratio is the
polarization $1-2q^{\mathrm{dev}}_j$ of the device, and it is close to one
because the device occupations are small, $0.017$ on average. The
correlators of five qubits are at $88\%$ of their ideal values. With mitigation both agree with the ideal circuit to within $1\%$
on average. The learned spectrum lies inside the interval of the realized
target for every qubit without mitigation and for all but one with it
[\cref{fig:device_all}(d)].

\emph{Limits of the flip model on this device.} Three effects go beyond
independent flips. First, held-out correlators exceed the prediction, by a
median of $1\%$ for pairs and $4\%$ for five qubits
[\cref{fig:device_all}(e)]. An error that flips several qubits at once
reduces a correlator less than independent flips of the same rate. The
largest deviations, up to $10\%$ without mitigation, cluster in four regions
of the lattice, and the same regions stood out in the first pass. Mitigation
corrects the single-qubit values but leaves this excess. Second, the flip
rate of a qubit is higher by about $0.01$ when its own input bit is set
[\cref{fig:device_all}(f)], as expected when the excited state is read out
less reliably than the ground state. At input occupations near $0.1$ this
shifts the learned spectrum by $0.001$. Third, the mitigation is unstable on
one qubit with a single coupler: the three held-out sets that contain it
deviate by $33\%$ to $51\%$ with mitigation and by at most $5\%$ without
it. We report medians for this reason.

\subsection{Thermometry and dynamics on $100$ qubits}\label{sec:thermoruns}
This subsection documents \cref{fig:dynamics} and the thermometry runs that
the main text cites. All runs are on processor C.

\emph{Protocol.} The following holds for every run on processor C in this
and the next subsection and in the routed runs of \cref{sec:routed}. A common scale multiplies all angles of a
compiled circuit. We write it as $t/t_0$, the evolution time under fixed
couplings, $\theta_{jk}=g_{jk}t$. At scale zero the compiled circuit still
executes every two-qubit gate, so this setting measures the flip rate of
the whole gate sequence. Every setting is measured twice, without and with
a flip of all qubits before readout, which we undo in the analysis.
Averaging the two readings cancels readout errors that favor one outcome,
and half of their difference measures these errors. Every job returns the
averages of all single qubits and of held-out sets of two to five qubits.
We use no error mitigation in the runs on $100$ qubits.

\begin{figure}[t]
  \centering
  \includegraphics[width=\columnwidth]{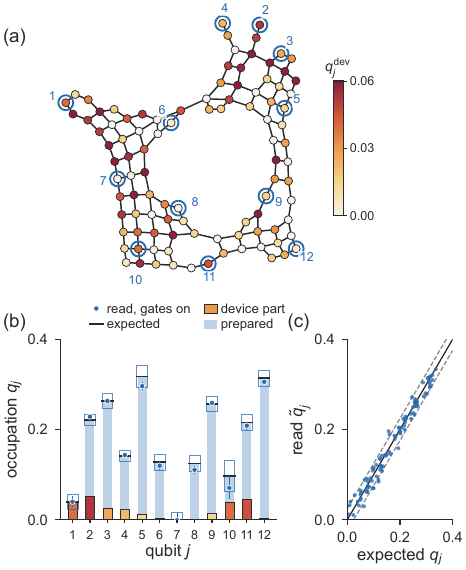}
  \caption{\textbf{Thermometry of interacting qubits} (processor C, no
  error mitigation). (a) Graph T of $100$ qubits and $153$
  couplers. Colors: occupation $q^{\mathrm{dev}}_j$ that the bare circuit
  returns at $\theta=\pi/8$. Numbered rings mark twelve qubits spread over
  the graph. (b) Occupations prepared as a gradient across the processor
  and read with the gates on at $\theta=\pi/8$, for these twelve qubits.
  Each bar stacks the occupation of the device, colored as in (a), and the
  prepared part (light tint). Black lines: their sum. Markers: reading with
  one standard error. Boxes: interval of \cref{eq:hoeffding}. (c) Occupation reading against the expected occupation for all $100$ qubits. Dashed lines:
  median half-width of the intervals.}
  \label{fig:thermo}
\end{figure}

\emph{Choice of the graph.} A time sweep on all $120$ qubits
shows $21$ qubits with flip rates above $0.08$ [\cref{fig:thermoruns}(c)].
We left out $20$ qubits by their most recent flip rate ($0.08$ or more), readout error and relaxation time, and the couplers with a calibrated error above $1\%$. The largest connected piece, graph T, has $100$ qubits and $153$ couplers and compiles to $306$
controlled-$Z$ gates in eight layers [\cref{fig:thermo}(a)]. We write T$_{\mathrm h}$
when the couplings differ from edge to edge and T$_{\mathrm u}$ when all
couplers carry the same angle.

\emph{Couplings.} For an edge $(j,k)$ of a graph without triangles the
pair ratio of \cref{eq:edgeratio} gives, for any occupations and at every
evolution time,
\begin{equation}\label{eq:pairtime}
  m_j(t)\,m_k(t)=m_{jk}(t)\cos^2(2g_{jk}t) .
\end{equation}
Each coupling follows from its own edge by a one-parameter fit over the
times. The single-qubit curves alone fix the set of couplings at a qubit
and not the edge that carries each. On graph T$_{\mathrm h}$ the couplings lie between
$0.024\pi$ and $0.158\pi$ per time step $t_0$. From all $18$ nonzero times
\cref{eq:pairtime} returns the $153$ couplings with a correlation of
$0.976$ with the programmed values, a median error of $4.9\%$ and a
root-mean-square error of $0.029$~rad. The relative error is large only for
the weakest couplings.

\emph{Withheld times.} \Cref{fig:dynamics} repeats this analysis on $13$ of
the $18$ times and withholds $0.45$, $0.9$, $1.35$, $1.8$ and $2.25\,t_0$.
The couplings then have a median error of $5.1\%$ and a correlation of
$0.976$ with the programmed values [\cref{fig:dynamics}(b)]. A bootstrap
over the $153$ edges gives $95\%$ intervals of $4.2\%$ to $5.8\%$ for the
median and $0.965$ to $0.985$ for the correlation, and half of the edges
have errors between $2\%$ and $12\%$. With these
couplings and the programmed vertex phases of $\pi/16$, we fit one
occupation per qubit to the single-qubit averages of the same times. The
mean occupation is $0.020$, against a flip rate of $0.0195$ at $t=0$. At
the withheld times the root-mean-square deviation between measured and
predicted averages is $0.018$ for the median qubit and below $0.05$ for
$95$ qubits. The shot noise is $0.009$. We find the same deviation at the
fitted times, so the excess over the shot noise does not come from
withholding. In \cref{fig:dynamics}(a) we show three qubits, of degree
one, three and four, each with the strongest programmed coupling among the
qubits of its degree.

\emph{Uniform angle.} On graph T$_{\mathrm u}$ all couplers carry the same
angle $\theta$ and the vertex phases are $\theta/2$, which gives
visibilities of $0.23$ to $0.65$ at $\theta=\pi/8$. One occupation per
qubit describes two sweeps of the angle through the Clifford point $\theta=\pi/4$, where every average vanishes, and
\cref{eq:pairtime} places $142$ of the $153$ couplings within $10\%$ of
$\pi/8$ (\cref{sm:thermo}).

\emph{Prepared occupations.} Each qubit is set to one in a fixed number of the $64$ prepared strings, which replaces the random rounding of \cref{sec:device}. The patterns are three
uniform levels, $1/16$, $1/8$ and $1/4$, and a gradient across the ten
columns of the processor from $0$ to $5/16$. We read the total occupation with the ideal
coefficient $c_j$, and the prepared part from the ratio of the single-qubit
average to that of the bare circuit, which contains no angle. On graph
T$_{\mathrm u}$ at $\theta=\pi/8$ the mean error of the prepared part is
$-0.003$ to $-0.005$ for the four patterns, the root-mean-square error per
qubit is $0.014$ to $0.020$, and $91$ to $97$ of the $100$ total
occupations lie inside the interval of \cref{eq:hoeffding}. For the
gradient these are $93$ of $100$ [\cref{fig:thermo}(c)], including all
twelve qubits of \cref{fig:thermo}(b), which are chosen from the graph
alone.

\emph{Low occupations.} In a further run on T$_{\mathrm u}$ each qubit is
set to one in $1$, $2$ or $3$ of $64$ strings, levels that lie below and
just above the device occupation of $0.022$. The strings alternate with
$64$ repeats of the bare circuit in four jobs, and each qubit collects
$524{,}288$ shots in either set. The three groups read $0.017$, $0.031$ and
$0.046$ on average, for prepared values of $0.016$, $0.031$ and $0.047$
[\cref{fig:thermoruns}(g)]. The root-mean-square error per qubit is
$0.010$, against a shot noise of $0.003$. The excess comes from the device:
the average of one qubit under the bare circuit moves by $0.010$ from job
to job. This drift sets the resolution of a single qubit, while the mean
over a group of qubits resolves $1/64$.

\emph{Reference without gates.} On the designed graph G of
\cref{sec:designed} we prepared the same four patterns and read them once
with the gates on and once with no gate between preparation and readout,
which is a reading of uncoupled qubits. The floor of this reading from preparation and
readout is $0.011$ on average. With the floor removed, the interacting and
the uncoupled readings differ by $0.000$ on average and by $0.014$ in the
root mean square, with a correlation of $0.986$
[\cref{fig:thermoruns}(h)]. The gates add $0.004$ to the occupation of the
median qubit. The time sweep on this graph and the further data of these
runs are in \cref{sm:thermo}.

\subsection{Designed graph on $100$ qubits}\label{sec:designed}
\begin{figure*}[t]
  \centering
  \includegraphics[width=\textwidth]{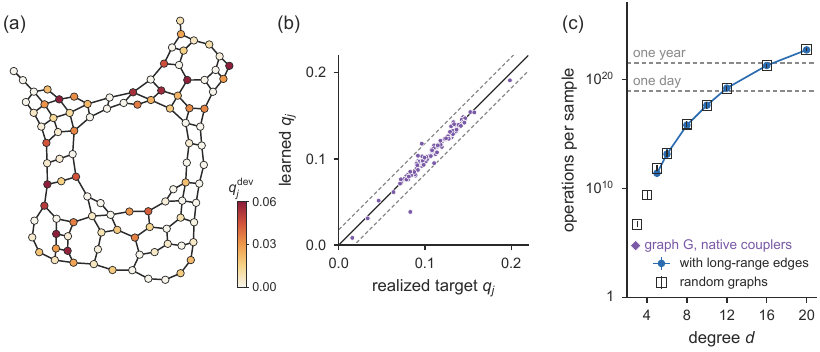}
  \caption{\textbf{A designed graph on $100$ qubits and the step to hard
  graphs.} (a) Graph G of $143$ native couplers. Colors: device occupation
  $q^{\mathrm{dev}}_j$ from the calibration. (b) Learned against realized
  target occupations of all $100$ qubits. Dashed lines: median half-width
  of the intervals of \cref{eq:hoeffding}. (c) Number of operations that
  a classical computer needs for one exact sample (\cref{sec:contraction}),
  against the degree of the graph. Diamond: graph G with the $143$ native
  couplers that were run on the processor (mean degree $2.9$), about
  $6\times10^4$ operations. Circles: graph G with random long-range edges
  added until every
  qubit has degree $d$, mean and spread over ten completions. Squares:
  random regular graphs of $100$ qubits. Dashed lines: the number of
  operations per sample at which $10^4$ samples take one day and one year
  on a computer that performs $10^{18}$ operations per second.}
  \label{fig:rungraph}
\end{figure*}

In this run we encode a target spectrum on a designed graph of $100$
qubits of processor C with native gates and learn it back. In
\cref{sec:contraction} we count the operations of one exact classical
sample of this graph, first with the native couplers of the run and then
with long-range edges added [\cref{fig:rungraph}(c)].

\emph{Graph.} We selected $100$ of the $120$ qubits from the flip rates of
an identity circuit run on all qubits. On them we designed graph G of $143$ couplers with degrees one to four [\cref{fig:rungraph}(a)]. It
combines square patches, a ladder and loops of six to ten qubits, and one
loop of $20$ qubits. The angles are disordered
with random signs, the vertex phases are $\pm\pi/16$, and the least visible
qubit has $|c_j|=0.3$ (median $0.47$). The circuit has $286$ controlled-$Z$
gates in eight layers and needs no routing.

\emph{Results.} We first run a calibration job with two settings of the
common scale of the angles. At scale zero every gate is executed with
zero angle, which gives the flip rate of the gate sequence. At scale one
the circuit is the bare circuit with the designed angles, which gives the
device occupations $q^{\mathrm{dev}}_j$ through \cref{eq:inversion}. We
then run $64$ prepared input strings, which add the flips that
\cref{eq:compensate} prescribes for targets between $0.08$ and $0.15$. The
flip rate at scale zero is $0.021$ on average and $0.072$ at most. The
learned occupations deviate from the realized targets by $0.006$ in the
root mean square, and $98$ of $100$ lie inside the interval of
\cref{eq:hoeffding} [\cref{fig:rungraph}(b)]. The two outside are neighbors
whose device occupation drifted by $0.02$ and $0.05$ between the
calibration and the input runs. Held-out correlators of two to five qubits
agree with the ideal coefficients to within $1.6\%$ on average at each
order. Single sets deviate by $3.6\%$ in the median, and by the same amount
in the calibration and in the input runs (correlation $0.97$ over $160$
sets), so the device runs a circuit whose coefficients differ slightly and
reproducibly from the ideal ones. Measured against the calibration, the
correlators of the input runs follow the product of the added flips to
within $1.3\%$ at every order.

\subsection{Routed graphs}
On a lattice processor a long-range edge needs SWAP gates. To find the size at which routing fails, we ran random regular graphs of degree three to five
on $16$, $24$ and $36$ qubits on both processors.
The runs are documented in \cref{sec:routed}, and we summarize them here.
The closed form holds on every circuit that keeps $|c_j|\ge0.2$: the mean
occupation from \cref{eq:inversion} and the mean flip rate at zero angle
differ by $0.025$ at most. Routing a graph of degree three or four adds no
measurable error to the lattice circuit on the same qubits. Routed circuits
of degree five have device occupations of $0.05$ to $0.24$ on average,
against $0.035$ for the lattice graph, and the error follows the compiled
circuit and not the angles. A target spectrum must lie above the device
occupation, so routing uses up a part of the temperature range that grows
with the size of the circuit. On a degree-five graph of $16$ qubits
compiled to $60$ layers the full protocol of \cref{sec:device} returns all
$16$ occupations within their intervals, and on a compilation of $80$
layers $11$ of $16$. Instances beyond a few tens of qubits call for processors
on which the long-range gates are native.

\section{Which circuits can be learned}\label{sec:whichcircuits}
This appendix supports the two statements behind \cref{fig:circuits} of the
main text. Circuits whose entangling gates are all Clifford hide the spectrum
from every parity of bounded size (\cref{app:clifford}), and on a graph of
bounded degree a constant visibility excludes anticoncentration
(\cref{app:budget}). In both cases we first show what the numerics give and
then state the result with its reason. The one longer argument and a table
that places the model among the known results on noisy commuting circuits
are in \cref{sm:circuits}. As in \cref{app:moments}, $\Fpi$ denotes the circuits with
$\theta_{jk}=\varphi_j=\pi/8$ on every edge and vertex.

\subsection{Clifford circuits and closed sets}\label{app:clifford}
At the Clifford angle $\theta=\pi/4$ the factor $\cos(2\theta)$ in
\cref{eq:cj} vanishes, so $c_j=0$ for every qubit with a Clifford edge, and
its average carries no information on its occupation. The averages of
larger sets do not replace it. \Cref{fig:window}(a) shows the exact
distance of $p_q$ from the uniform distribution on lattices of $16$ and
$20$ qubits. For Clifford entanglers it falls steeply with the
occupation, to below $10^{-4}$ at $q=0.3$ on the $4\times5$ lattice, while
for $\Fpi$ on the same lattices it stays near $0.2$. In exact enumeration of Clifford circuits, every set with a nonzero coefficient is closed in the sense defined below (\cref{app:checks}).

Both observations follow from one rule. We call a set $S$ of qubits
\emph{closed} if every vertex outside $S$ has an even number of neighbors
in $S$. If every edge is Clifford, $\theta_{jk}=\pi/4\pmod{\pi/2}$, then for
arbitrary vertex phases
\begin{equation}
  c_S=0\quad\text{unless $S$ is closed}.
  \label{eq:evencut}
\end{equation}
To see this, we use that $c_S$ is an average over bitstrings $z$ of a
product over the terms of the circuit that $S$ cuts, and that each factor
equals $\cos(2\theta_t)-\ii\sin(2\theta_t)\chi_t(z)$ [\cref{eq:cutterm}].
On a Clifford edge the cosine vanishes, so the product contains the sign
$1-2z_k$ of each vertex $k\notin S$ raised to the number of its neighbors
in $S$. The vertex phases are cut terms only inside $S$. If the number of
neighbors is odd for some $k$, the average over $z_k$ is therefore zero.

\begin{figure}[t]
  \centering
  \includegraphics{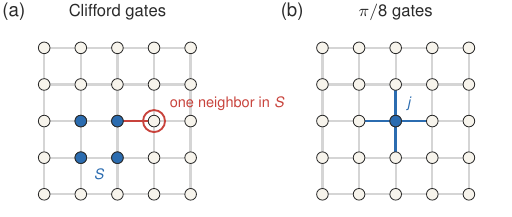}
  \caption{\textbf{Closed sets and visibility.} (a) Clifford circuit. The
  coefficient of a set $S$ (filled) is nonzero only if every outside vertex
  has an even number of neighbors in $S$. A bounded bulk set always has an
  outside vertex (circled) with exactly one. (b) $\pi/8$ circuit. The
  coefficient $c_j=\cos(\pi/4)^{d_j+1}$ is a product over the vertex and its
  $d_j$ edges and is never zero.}
  \label{fig:evencut}
\end{figure}

No bounded set in the bulk of a lattice $\mathbb Z^d$ is closed. Let $v$ be
the lexicographically largest vertex of $S$. Its neighbor $v+e_1$ along the
leading coordinate lies outside $S$, and the other neighbors of $v+e_1$ are
larger than $v$, so $v+e_1$ has exactly one neighbor in $S$
[\cref{fig:evencut}(a)]. Every bulk parity average of bounded size
therefore vanishes for every spectrum. On the $L\times L$ square lattice,
open or periodic, the diagonal $\{(i,i)\}$ is closed, since an outside
vertex $(a,b)$ has two neighbors on it if $a-b=\pm1$ (modulo $L$ on the periodic lattice) and none otherwise.
The smallest non-empty closed set thus has at most $L$ qubits. It has at
least $L/2$ for any $L$ (\cref{sm:circuits}), and the search gives exactly
$L$ for $L\le6$.

\paragraph{Distance to uniform.}
The size $s_{\min}$ of the smallest closed set controls how fast the
distribution approaches the uniform one. By Parseval's identity,
$\chi^2(p_q\|\Unif)=2^n\sum_x(p_q(x)-2^{-n})^2=\sum_{S\neq\emptyset}c_S^2\prod_{j\in S}r_j^2$,
and the total variation distance (TVD) obeys $\TV\le\tfrac12\sqrt{\chi^2}$.
For a Clifford circuit only closed sets contribute. With
$r_{\max}=\max_j|r_j|$ and the collision ratio $Z_0$ of \cref{eq:z0},
\begin{equation}
  \chi^2(p_q\|\Unif)\le Z_0\,r_{\max}^{2s_{\min}},\qquad
  \TV(p_q,\Unif)\le\tfrac12\sqrt{Z_0}\,r_{\max}^{s_{\min}}.
  \label{eq:closedbound}
\end{equation}
If $Z_0$ is bounded, distinguishing two spectra with $r_{\max}<1$ on an
$L\times L$ lattice takes $e^{\Omega(\sqrt n)}$ samples. This is the
collapse seen in \cref{fig:window}(a). In $\Fpi$ the coefficients sit on
small sets [\cref{fig:evencut}(b)], and the distance to uniform is bounded
from below by the single-qubit averages.

\subsection{Visibility against anticoncentration}\label{app:budget}
A circuit \emph{anticoncentrates} when no small set of outcomes carries most
of the probability. The standard measure is the collision ratio
\begin{equation}
  Z_0=2^n\sum_zp_0(z)^2=\sum_Sc_S^2,
  \label{eq:z0}
\end{equation}
Two independent samples of $p_0$ coincide with the probability
$\sum_zp_0(z)^2$, which is $2^{-n}$ for the uniform distribution. The
collision ratio is this probability in units of its uniform value: it is
one for the uniform distribution and $2^n$ when a single string carries
all the probability. The second form of \cref{eq:z0} is Parseval's
identity. The coefficients $c_S=\sum_zp_0(z)\chi_S(z)$ are the
Walsh--Hadamard transform of $p_0$, and the sum of their squares is $2^n$
times the sum of the squared probabilities.
Anticoncentration in the sense of~\cite{bms} means $Z_0\le\alpha$ for a
constant $\alpha$, and a Haar-random state has $Z_0\approx2$.

\paragraph{Numerical values.}
\Cref{fig:circuits} follows the visibility and the collision ratio as the
entangling angle grows at $\varphi=\pi/8$. On a strip of width six,
computed exactly up to $60$ qubits, each added qubit multiplies $Z_0$ by
$e^{0.41}$ at small angles, by $e^{0.14}$ at $\theta=\pi/8$ and by
$e^{0.007}$ at $3\pi/16$. At the Clifford point the growth has stopped,
with $Z_0$ between $1.7$ and $2.3$ on lattices of $16$ to $60$ qubits. From
$\pi/8$ to $3\pi/16$ the smallest visibility on the square lattice falls
from $0.177$ to $0.015$. A larger degree has the same effect at a fixed
angle: a random graph of $16$ qubits with maximum degree $12$ at $\pi/8$
has $c_{\min}=0.011$ and $Z_0=4.2$. In these examples the collision ratio grows exponentially with the size at angles where the visibility is of order one, and it stops growing only where the visibility has become small.

\paragraph{Lower bound on the collision ratio.}
This trade-off holds on every graph of bounded degree. In the sum of \cref{eq:z0} each qubit contributes the term $c_j^2$ of its own set, and the contributions of well-separated qubits multiply. We measure the distance of two qubits by the number of edges on the shortest path between them in the graph. Let $I$ be a set of qubits at pairwise
distances of at least three, and let $d$ be the maximum
degree. Then
\begin{equation}
  Z_0\;\ge\;\prod_{j\in I}\big(1+c_j^2\big)\;\ge\;\big(1+c_{\min}^2\big)^{\lceil n/(d^2+1)\rceil},
  \label{eq:budget2app}
\end{equation}
where the second inequality holds for a suitable $I$. The reason is that
the coefficients factorize over separated sets,
$c_{S_1\cup S_2}=c_{S_1}c_{S_2}$ if every qubit of $S_1$ is at a distance
of at least three from every qubit of $S_2$. No edge
joins $S_1$ to $S_2$, so a term of the circuit is cut by $S_1\cup S_2$ if
and only if it is cut by exactly one of them. In \cref{eq:cutterm} the cut
terms of $S_a$ involve only the bits on $S_a$ and its neighbors. These two
sets of bits are disjoint at distance three or more, and the average
factorizes. We now restrict $\sum_Sc_S^2$ to the subsets $T$ of $I$. The
factorization gives $c_T=\prod_{j\in T}c_j$, and the squares sum to
$\prod_{j\in I}(1+c_j^2)$. A greedy choice of $I$ excludes with each chosen
vertex the at most $d+d(d-1)=d^2$ vertices within distance two, so
$|I|\ge\lceil n/(d^2+1)\rceil$.

A bounded-degree circuit with $c_{\min}=\Theta(1)$ thus has
$Z_0\ge e^{\Omega(n)}$ and does not anticoncentrate. Equivalently, $Z_0\le\alpha$ requires $c_{\min}\le\sqrt{\alpha^{(d^2+1)/n}-1}=O(\sqrt{d^2\ln\alpha/n})$. Anticoncentration thus limits the visibility to order $n^{-1/2}$ and does not exclude learning. The bound \cref{eq:hoeffding} needs only $c_{\min}\ge1/\mathrm{poly}(n)$, so
anticoncentration and learning from polynomially many samples are
compatible, and \cref{app:sparse} exhibits a family that has both. A
learnable family is also far from uniform, since
$\TV(p_q,\Unif)\ge\tfrac12\max_j|c_jr_j|$.

\Cref{eq:budget2app} is rigorous, and the numerics show how much room it
leaves. The bound keeps only the $2^{|I|}$ coefficients of the subsets of
$I$ out of all $2^n$, so the true collision ratio is far larger. In $\Fpi$
the $4\times4$ and $4\times5$ square lattices and a 20-qubit heavy-hexagon
lattice have $Z_0=20.1$, $37.4$ and $102$, against products
$\prod_{j\in I}(1+c_j^2)$ of $1.60$, $1.65$ and $3.86$ over greedy sets
$I$. The exponential growth of $Z_0$ thus sets in at much smaller sizes
than the bound guarantees, with the rates given above. We also confirmed
the inequality by exact enumeration on nine circuits (\cref{app:checks}).

\paragraph{Relation to known results.}
Bremner, Montanaro and Shepherd~\cite{bms} showed that if $Z_0\le\alpha$ and
every qubit suffers depolarizing noise of constant rate after the circuit,
the output distribution can be sampled classically in polynomial time to
any constant accuracy in the TVD. In the computational basis this noise is a
bit flip, and because $[\hat U,X_j]=0$ a flip after the circuit equals a
flip before it. Their noisy distribution is therefore $p_q$ at constant
occupation, and anticoncentration alone decides whether their algorithm
applies. It does not apply to $\Fpi$, whose collision ratio grows
exponentially for the same reason that makes it learnable. The further
known results on noisy commuting circuits are compared with the model in
\cref{tab:compat} of \cref{sm:circuits}.

%
\begin{figure*}[t]
  \centering
  \includegraphics[width=\textwidth]{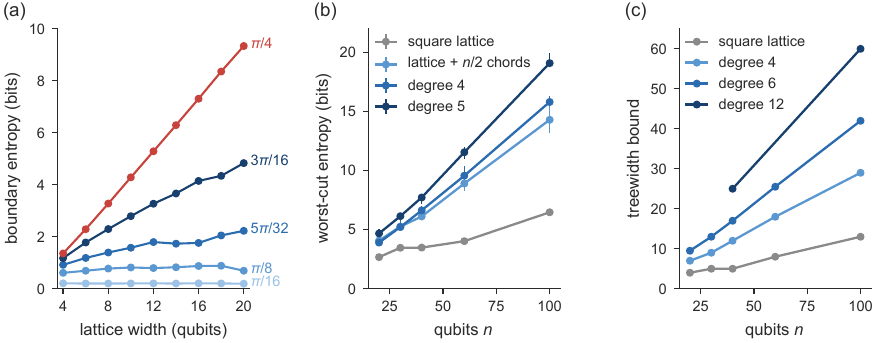}
  \caption{\textbf{Entanglement and treewidth faced by tensor-network
  samplers.} (a) Entanglement entropy across the middle of the boundary
  column in a column-by-column sweep of the square lattice, against the
  lattice width, for five entangling angles (uniform angles, vertex phase
  $\pi/8$). Bars: standard error over trajectories. (b) Entanglement entropy
  across the worst cut of the best qubit ordering found, against the number
  of qubits. Angles are disordered and scaled to a median visibility of
  $0.2$. Markers: median over ten graphs. Bars: quartiles. Chords join random
  pairs of lattice qubits. Degree: random regular graphs. (c) Upper bound on
  the treewidth from the minimum-fill heuristic.}
  \label{fig:cost}
\end{figure*}
\section{Cost of classical sampling}\label{sec:sampling}
This appendix gives the cost of drawing the samples of the model on a
classical computer that knows the circuit and the occupations. It supports
two statements of the main text. On the square lattice a column-by-column
sampler is efficient at learnable angles. On graphs with long-range edges one
exact sample of $100$ qubits costs $10^{19}$ to $10^{23}$ operations, and the
cost grows by a factor of about $1.5$ per added qubit. We also test
surrogate distributions and truncated Fourier expansions. Samplers fitted to
the low-order correlations of the model~\cite{crognaletti} are the subject of
\cref{sec:spoofing}.

A classical sampler can draw the thermal input string first and then simulate the pure circuit with the all-zero input, since by \cref{eq:xorconv} the input string only flips the corresponding output bits. Thermal input therefore never raises the cost of a method that simulates the circuit. It lowers the cost of methods that approximate the distribution, since it damps the correlations of high order.

\subsection{Square lattice}
On a lattice the strongest method we know sweeps the lattice column by
column~\cite{napp}. It stores the state of one column, couples the next
column, and measures the old one. The sweep samples the circuit exactly, and
a matrix-product representation of the stored column needs a bond dimension
that grows exponentially with its entanglement entropy. We ran the sweep with
the full column state on lattices of length $24$ and width $4$ to $20$,
the largest with $20\times24=480$ qubits, and recorded the entropy across the middle of the column [\cref{fig:cost}(a)]. For entangling angles up to $\pi/8$ the entropy
does not grow with the width. It is $0.2$ bits at $\pi/16$ and between $0.7$
and $0.9$ bits at $\pi/8$ for every width from $8$ to $20$, and a bond
dimension of about three keeps $99\%$ of the weight. From $3\pi/16$ upward
the entropy grows in proportion to the width, by $0.19$ bits per qubit at
$3\pi/16$ and by $0.51$ at the Clifford angle $\pi/4$, and there the bulk
visibility is $0.015$ or less. The angle $5\pi/32$ lies between the two
behaviors. Disordered angles with random signs give the same behavior. A
classical sweep therefore samples the lattice efficiently at the angles where
its visibility is $0.18$ or more, and we use the lattice as the test bed of
\cref{sec:device}.
\subsection{Long-range connectivity}
Tensor-network methods are limited by the cuts of the graph. For one layer of
commuting gates the entanglement across a cut depends only on the gates that
cross it, because the gates inside either part and all vertex phases are
local unitaries. The spectrum factorizes over the connected components of the
graph of cut edges, and we compute it from those components. We checked this
against the full state at $12$ qubits and against truncated matrix-product
states at $16$ to $20$ qubits, where a sampler within a total variation
distance (TVD) of $0.1$ needs the bond dimension that keeps $99\%$ of the
weight at the worst cut.

\Cref{fig:cost}(b) shows the entropy at the worst cut of the best qubit
ordering we found. On the lattice it stays small. On every graph with
long-range edges it grows linearly with the number of qubits, by $0.09$ bits
per qubit for random regular graphs of degree three (not shown in the panel) and by $0.18$ for degree
five at a median visibility of $0.2$, and by $0.12$ and $0.24$ at $0.05$. For
degree five at visibility $0.05$ the bond dimension is about $2^{13}$ at $40$
qubits and $2^{30}$ at $100$.

Exact contraction is the stronger method at these sizes. Its cost grows
exponentially with the treewidth of the graph and does not depend on the
angles. On the graphs with long-range edges our treewidth bounds grow linearly with the number of qubits
[\cref{fig:cost}(c)]. At $100$ qubits they are $13$ for the lattice, $29$ and
about $41$ for random regular graphs of degree four and six, and $60$ for
degree $12$. When we raise the degree and lower the angles at a fixed median
visibility of $0.2$, the least visible qubit stays near $0.1$.

\subsection{Cost of an exact sample}\label{sec:contraction}
We now turn the treewidth into a number of operations per sample. An
amplitude of the circuit is a sum over $n$ classical spins with the phase
function of \cref{eq:U} on the interaction graph. Exact contraction
eliminates the spins one at a time, and we count $2^{k+1}$ operations for a
spin with $k$ remaining neighbors. We search the elimination order with the
minimum-fill and minimum-degree rules, eight random restarts each, and keep
the cheapest.

\begin{figure*}[t]
  \centering
  \includegraphics[width=\textwidth]{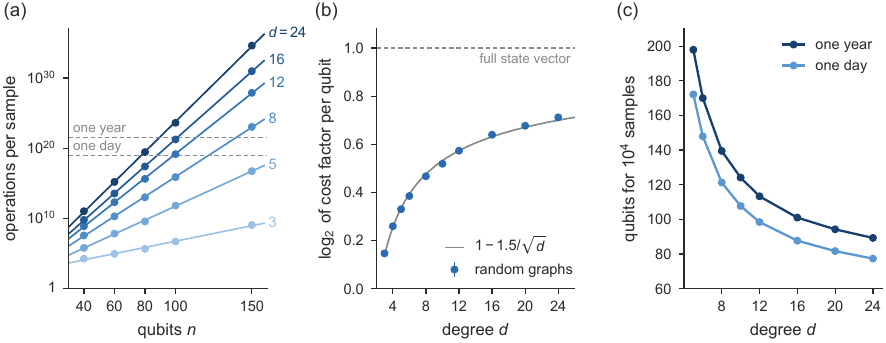}
  \caption{\textbf{Cost of an exact classical sample on random regular
  graphs.} (a) Operations per sample against the number of qubits, for six
  degrees. Markers: mean of the logarithm over ten graphs. Bars: standard
  deviation. Lines: linear fits. Dashed: the cost at which $10^4$ samples
  take one day and one year at $10^{18}$ operations per second. (b) Base-2
  logarithm of the factor by which one added qubit multiplies the cost,
  from the fits in (a), against the degree. Curve: $1-1.5/\sqrt d$. Dashed:
  the value one of a method that stores the full state vector. (c) Number of qubits at which
  $10^4$ samples take one day and one year.}
  \label{fig:contraction}
\end{figure*}
Sampling does not require marginal distributions. The gate-by-gate
method~\cite{bgl} follows one bitstring through the circuit and updates it
after every gate with the help of two amplitudes. In our circuit all gates
between the two Hadamard layers are diagonal and leave the string
unchanged, so only the Hadamard gates of the last layer require
amplitudes. We apply them to one qubit at a time, and each step draws one
output bit from the two amplitudes that differ in this bit. These
amplitudes are cheap for commuting gates. A qubit that has not yet
received its last Hadamard gate is still in the basis of the diagonal
gates, where its spin has a definite value given by the current string.
The sum over spins in the amplitude therefore runs only over the qubits
that have already received the gate, and its cost is that of the subgraph
which these qubits induce.
One exact sample thus requires $2n$ amplitudes on a
nested sequence of subgraphs that ends with the full graph, and its cost is
the sum of their contraction costs. The order of the qubits is free, and with the
orders we found, the steps form a geometric series, and one sample costs
$4.2$ amplitudes of the full circuit on average, between $2.8$ and $6.7$ on
single graphs, for every degree from $4$ to $24$ and every size from $40$ to
$150$ qubits. We verified the sampler against the exact distribution at $10$
qubits.

We convert operations into time at a rate of $10^{18}$ operations per
second. This is the nominal rate of floating-point operations of an
exascale supercomputer, and all times below refer to such a machine and
not to the laptop on which we tested the method. One counted operation is
a complex multiplication and addition, which is several floating-point
operations, so the conversion favors the classical computer. Four further
assumptions enter the counts. First, the orders are the best we found, so every
number below is an upper bound on the cost of exact contraction, and a better
search lowers it. We compared our cost with a general search over
contraction trees~\cite{graykourtis}, the method used for random circuits,
on eight random regular graphs of $100$ qubits. At degree $5$, on three graphs, the two agree
within a factor of three. On three graphs of degree $12$, one of degree $16$
and one of degree $20$ our cost is the lower of the two, by a factor of $5$
to $15$. Second, we count operations along the contraction path and execute
only small instances. We contracted single amplitudes up to $70$ qubits at
degree $5$ and $40$ qubits at degree $12$. The largest took $2^{28}$
counted operations and $12$ seconds on a laptop in an unoptimized Python
implementation, which is $2\times10^7$ operations per second. These runs
validate the count and do not set the rate. On them our count and the
count of the general search
agree within a factor of two, and at $20$ qubits the contracted amplitude
equals the one from the state vector. We did not execute the contractions at
$100$ qubits. The largest intermediate object at $100$ qubits and degree $12$ has $2^{59}$
entries. Slicing the contraction to a memory of $2^{30}$ numbers did not
raise the cost in the general search. Third, every amplitude is counted
separately. Sharing intermediate results between the amplitudes of one sample
can lower the factor $4.2$ toward one, and we count no sharing between
samples. Fourth, the numbers are for exact sampling. Approximate methods
depend on the angles and occupations, and we test them below and in
\cref{sec:spoofing}.
\Cref{fig:contraction} shows the result for $500$ random regular graphs of
degree $d=3$ to $24$ with $40$ to $150$ qubits, ten graphs per point. The
logarithm of the cost grows linearly with the number of qubits at every
degree [\cref{fig:contraction}(a)], and the cost varies between graphs of one
kind by a factor of about $1.5$. Each added qubit multiplies the cost by
$1.26$ at degree $5$, by $1.49$ at degree $12$ and by $1.64$ at degree $24$.
The base-2 logarithm of this factor follows $1-1.5/\sqrt d$ to within
$0.02$ [\cref{fig:contraction}(b)]. It would be one for a method that
stores the full state vector, whose cost doubles with every qubit.

At $100$ qubits one sample costs $1.4\times10^{19}$ operations at degree
$12$, $1.8\times10^{21}$ at degree $16$ and $5.6\times10^{22}$ at degree
$20$, as geometric means over ten graphs. An exascale computer at $10^{18}$
of these operations per second then needs $1.7$ days, $6.8$ months and $18$
years for $10^4$ samples. The main text quotes the $100$-qubit graph of
\cref{sec:designed} completed to the same degrees, for which the counts are
$1.6\times10^{19}$, $1.9\times10^{21}$ and $5.0\times10^{22}$ and the times
are two days, seven months and $16$ years. The two sets agree within the
spread between graphs. The same number of samples takes a year at $113$
qubits for degree $12$, at $101$ qubits for degree $16$ and at $94$ qubits
for degree $20$ [\cref{fig:contraction}(c)].

\paragraph{From the graph of the processor run to hard graphs.}
One exact sample of the designed graph of \cref{sec:designed}, as run on
the processor, costs about $6\times10^4$ operations by this method, so that
run tests the model and is not a classically hard instance. We kept
the $100$ qubits and the $143$ couplers and added random edges between
distant qubits until every qubit had degree $d$ [\cref{fig:rungraph}(c)].
From $d=6$ on the cost equals that of a random regular graph of the same
size and degree within the spread between instances, and at $d=5$ it is
within a factor of three. The local structure of the run graph thus gives
no advantage to the classical sampler once a few long-range edges are
present. The costs at $d=12$, $16$ and $20$ are those quoted above. With the least visible qubit held at $|c_j|=0.3$, the median visibility
stays between $0.41$ and $0.36$ from $d=5$ to $d=20$, so learning does not
change along this sequence. These graphs call for native
long-range gates. On this processor they need the routing of
\cref{sec:routed}.

A quantum processor with native long-range gates runs these circuits in at
most $d+1$ layers. At a repetition rate of $100$~kHz it returns $10^5$ samples in one second, and a slower rate lengthens this time in proportion. Learning is unaffected, since the visibility of a qubit depends only on the angles of the gates that touch it (\cref{eq:cj}). At $20$ qubits and a median
visibility of $0.2$ the learned model is within a TVD of $0.003$ to $0.005$
of the target from $10^6$ samples on every graph family.

\subsection{Surrogates and Fourier truncation}
\begin{figure}[t]
  \centering
  \includegraphics[width=\columnwidth]{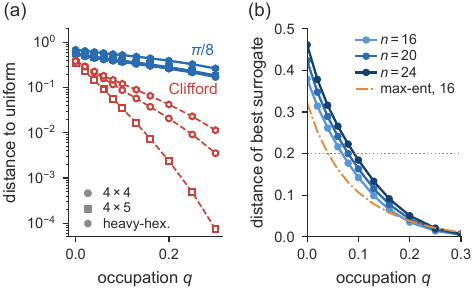}
  \caption{\textbf{Distance to uniform and to simple classical surrogates.} (a) Exact
  total variation distance between $p_q$ and the uniform distribution against
  the mean occupation, for $\Fpi$ (solid) and for a circuit with Clifford (CZ) entanglers and random-sign $\pm\pi/8$ vertex phases on the same graphs
  (dashed): $4\times4$ and $4\times5$ square and 20-qubit heavy-hexagon
  lattices. (b) Smallest exact total variation distance between $p_q$ and four
  surrogates given the circuit and the true occupations (uniform, independent
  bits, Fourier truncation at degree two and four), on square lattices with
  $n=16$, $20$ and $24$. The dotted line marks $0.2$. Dash-dotted: the
  pairwise maximum-entropy model at $n=16$.}
  \label{fig:window}
\end{figure}

The simplest approximate samplers are surrogate distributions: the uniform
distribution, independent bits with the correct biases, the pairwise
maximum-entropy model, and the Fourier expansion of $p_q$ truncated at degree
two or four. \Cref{fig:window}(a) shows the distance of $p_q$ to the uniform
distribution and \cref{fig:window}(b) the smallest TVD of the surrogates to
$p_q$ on square patches. At $n=24$ every surrogate is at least $0.2$ away for
$q\le0.08$. The pairwise maximum-entropy model, computed at $n=16$ only,
narrows this range to $q\lesssim0.04$ there.
Fourier truncation at growing degree is the algorithm behind the classical simulation result of Ref.~\cite{bms}. On the square patches with $n=16$, $20$ and $24$ the
smallest degree that reaches a TVD of $0.1$ is $11$, $14$ and $16$ at
$q=0.02$ and $9$, $11$ and $12$ at $q=0.05$. At $q=0.1$ it is $6$, $7$ and
$7$ and has stopped growing.

A stronger truncation keeps the $K$ largest Fourier coefficients of any
order. We computed the full spectrum for $3{,}004$ circuits with $n=8$ to
$20$ on lattices, lattices with chords, random regular graphs and the sparse
family, with disordered angles scaled to a median visibility of $0.2$ or
$0.05$. At visibility $0.2$ the logarithm of the smallest $K$ that reaches a
TVD of $0.1$ grows by $0.89$ to $1.04$ bits per qubit at $q=0$ and by $0.78$
to $0.97$ at $q=0.05$. A polynomial budget of $n^3$
coefficients ends at a distance of $0.17$ to $0.20$ from $p_q$ at $n=20$ and
$q=0.05$, and this distance grows with $n$.

Nonzero occupations lower the cost of these methods. At $q=0.1$ and visibility $0.05$
the required $K$ does not grow with $n$, because the model is then within
$0.1$ to $0.2$ of the uniform distribution, which is the noise mechanism of Ref.~\cite{bms}. The statements above therefore hold for $q\lesssim0.05$ at a
visibility near $0.2$.

\paragraph{Vertex phases.}
Without vertex phases the phase function of the circuit is even under a flip
of all spins, and the ideal output has even parity in every shot. A classical
method can exploit this symmetry. Small phases remove it at little cost in
visibility. With $\varphi_j=\pm\pi/16$ the parity bias is $\cos^n(\pi/8)$,
which is $0.06$ at $36$ qubits, and each visibility falls by $8\%$.

\subsection{Platforms}
On a lattice processor a nonlocal graph needs SWAP gates. A degree-five graph
on $36$ qubits compiles to $430$ controlled-$Z$ gates, more than the $318$ of
the $102$-qubit lattice run, and the device occupations grow from $0.035$ for
a lattice graph to $0.05$--$0.24$ (\cref{sec:routed}). Routing thus tests
such graphs at small sizes, and larger instances need the native long-range
gates of trapped ions~\cite{decross}, atom arrays~\cite{bluvstein} or
long-range couplers~\cite{bravyi}. The sparse family of \cref{app:sparse}
belongs to these platforms. Its graphs have long-range edges and a mean
degree that grows as $\ln n$, and its angles are multiples of $\pi/8$, the
gate set of logical circuits with $T$-type gates. Logical errors enter the
model as occupations, so with logical qubits the prepared input strings alone
set the temperature.

\section{Classical samplers fitted to low-order correlations}\label{sec:spoofing}
Ref.~\cite{crognaletti} shows that IQP models trained on a kernel loss can
be spoofed: a classical sampler fitted to the low-order correlations of the
trained circuit reaches the same loss. In this appendix we build the two
practical samplers of that work for our model and score them by the exact
total variation distance (TVD) to the model on circuits of $12$ to $26$
qubits. The results support three statements of the main text: the samplers
come close to the model at occupations near $0.1$, they stay at a TVD near
$0.3$ at occupations of $1\%$ on graphs of degree twelve, and added
resources help less as the degree grows.

\subsection{The kernel loss and the two samplers}
The result of Ref.~\cite{crognaletti} concerns the squared maximum mean
discrepancy (MMD) with a Gaussian kernel, $\sum_Sw(S)(m_S-m'_S)^2$. For a
bandwidth $\sigma^2\ge cn$ the weights $w(S)$ concentrate on orders near
$1/(4c)$, so the loss sees correlations of constant order only. Given these
correlations, a greedy algorithm builds in polynomial time a list of
$16/\epsilon^2$ strings whose uniform distribution is within an MMD of
$\epsilon$ of the circuit. The authors note that a small MMD can coexist
with a large TVD. For large circuits they use two heuristics, a mixture of
$10^4$ product distributions fitted by gradient descent and a Bayesian
network with at most twelve parents per bit.

Our model is not trained on this loss, and its guarantees are stated in the
TVD, \cref{eq:tv}. The result therefore bears on generation only. We
give both samplers the exact correlations $m_S=c_S\prod_{j\in S}r_j$ of the
model and no samples.

In the Bayesian network each bit is drawn conditionally on at most $k$
earlier bits, its parents, with a table that follows from the correlations
of the model up to order $k+1$. We choose the parents greedily to minimize
the conditional entropy, try three orderings of the qubits and keep the one
with the lowest cross-entropy. We use $k=2$, $4$, $8$ and $12$.

The mixture picks one of $1000$ components at random and draws independent
bits with the biases of that component. Gradient descent fits its
correlations to those of the model up to order ten. On the full set of
circuits the fit runs for $2000$ steps (the short fit) and leaves errors of
$0.02$ to $0.05$ in single correlations of order four. A long fit of
$32{,}000$ steps on selected circuits lowers them to $0.001$ to $0.005$,
and its TVD is still falling slowly at the last step.

Two numbers show how little the kernel loss constrains the TVD. The short
fit of the mixture to our $24$-qubit models at $q=0$ reaches a squared MMD
below $4\times10^{-8}$ at $\sigma^2=n$ at a TVD of $0.36$.
The greedy algorithm returns a list of bitstrings, and its sampler draws
uniformly from this list. For $\epsilon=0.1$ the list has
$16/\epsilon^2=1600$ strings. We built it for one degree-five circuit of
$20$ qubits, and its distribution is at a TVD above $0.99$ from the model,
because $1600$ strings cover a negligible part of the $2^{20}$ outputs.

\subsection{Samplers fitted to a trained lattice model}
On the $4\times5$ lattice of \cref{fig:baselines} we train the closed form
on $M$ samples and then fit the network with eight parents and the mixture,
with the long fit, to the correlations of the trained model. The relative
entropy from the target to the samplers is $10\%$ to $15\%$ above that of
the trained model at $M=10^2$ and about twice as large at $M=10^3$. It then
levels off, at $1.7\times10^{-3}$ bits per qubit for the network and
$1.3\times10^{-3}$ for the mixture, while the trained model continues as
$1/M$ to $3\times10^{-6}$ at $M=10^6$. There the two samplers are at a TVD
of $0.085$ and $0.073$ from the target against $0.004$.

\subsection{Scaling with size and connectivity}\label{sec:spoofscale}
\begin{figure*}[t]
  \centering
  \includegraphics[width=\textwidth]{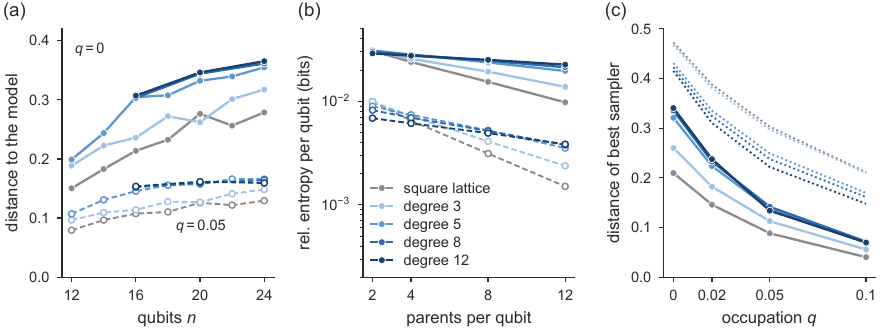}
  \caption{\textbf{Classical samplers fitted to the correlations of the
  model.} Disordered angles, median visibility $0.2$, median of three
  circuits. (a) Exact TVD between the model and a Bayesian network with
  eight parents per qubit against the number of qubits, at $q=0$ (filled)
  and $q=0.05$ (open, dashed). (b) Relative entropy from the model to the
  network, per qubit, against the number of parents at $24$ qubits, for the
  same two occupations. (c) TVD of the best sampler at $24$ qubits, the
  smallest value among the network with twelve parents and the two fits of
  the mixture, against the occupation. Dotted: independent bits. The
  graphs of degree eight and twelve were studied at $16$, $20$ and $24$
  qubits only, so their curves in (a) start at $16$ qubits.}
  \label{fig:spoofers}
\end{figure*}

The second test gives the samplers the exact model and evaluates the TVD
from all $2^n$ probabilities. We use $123$ circuits with $12$ to $24$
qubits: square patches, patches with $n/4$ random chords, random regular
graphs of degree three, five, eight and twelve (the last two at $16$, $20$
and $24$ qubits only), and the sparse family of \cref{app:sparse}, with
three circuits per family and size. The angles are disordered and scaled to
a median visibility of $0.2$, except in the sparse family, which keeps its own angles, and the occupations are uniform, $q=0$,
$0.02$, $0.05$ and $0.1$. \Cref{fig:spoofers} shows the results, and \cref{tab:spoofers} in
\cref{sm:spoofers} lists the TVD of the samplers at $24$ qubits for each graph family at $q=0$, $0.05$ and $0.1$. The patches with chords behave as the graphs
of degree three and are omitted.
Both samplers are closer to the model than every surrogate of
\cref{sec:sampling} on every graph family except the sparse one. Neither
reaches the model, and the TVD grows with the size
[\cref{fig:spoofers}(a)]. On the graphs of degree five to twelve the
relative entropy per qubit for eight parents changes by at most a quarter
between $16$ and $24$ qubits, where it is $0.025$ bits at $q=0$, $0.005$ at
$q=0.05$ and $0.0015$ at $q=0.1$. For twelve parents it rises up to $20$
qubits and is level from there to $24$. The total relative entropy is thus
proportional to the number of qubits over the sizes we can reach.

A network with more parents is closer to the model, and we measure how
fast it improves. The relative entropy per qubit falls roughly
exponentially with the number of parents $k$, as $e^{-k/k_0}$
[\cref{fig:spoofers}(b)]. The scale $k_0$ is the number of added parents
that lowers the relative entropy by a factor $e$, and it grows with the
connectivity. At $q=0$ and $24$ qubits we find $k_0=9$ on the lattice and
$k_0=13$, $22$, $29$ and $40$ on graphs of degree $3$, $5$, $8$ and $12$.
The TVD at a fixed number of parents changes little between degree
five and twelve, and what grows with the degree is the cost of improving on
it. A table with $k$ parents has $2^k$ entries, so if this decay continues
beyond twelve parents the table size for a fixed relative entropy grows as
a power of $n$ whose exponent rises with the degree.

The distance depends most strongly on the occupation [\cref{fig:spoofers}(c)]. At $q=0$ and
$24$ qubits the best sampler is at a TVD of $0.21$ on the lattice and $0.34$
on degree twelve, and at $q=0.1$ it is within $0.04$ to $0.07$ of the model. On the
graphs with long-range edges the mixture with the long fit matches the
network with twelve parents, on three circuits per family. At $q=0.05$ it
improves on the short fit from $0.16$ to $0.14$ on degree five and from
$0.15$ to $0.13$ on degree twelve, where the network is at $0.14$. At $q=0$
it reaches $0.34$ on both, against $0.32$ and $0.35$ for the network. The
three circuits of a family differ by at most $0.01$. On the lattice the
mixture stays behind the network, at $0.15$ against $0.09$ for $q=0.05$ and
at $0.33$ against $0.21$ for $q=0$. Ten times more components do not help, since at $20$ qubits and $q=0.05$ the long
fit with $10^4$ components reaches $0.118$ on degree five and $0.127$ on
degree twelve, against $0.119$ and $0.126$ with $10^3$.

\subsection{Low occupation}\label{sec:lowq}
\begin{figure*}[t]
  \centering
  \includegraphics[width=\textwidth]{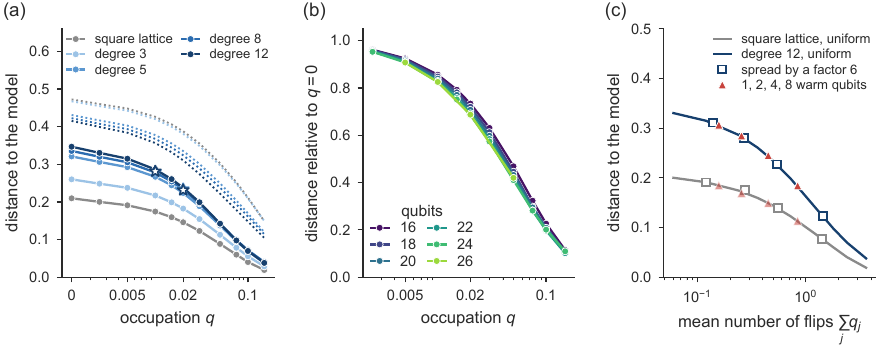}
  \caption{\textbf{Classical samplers at low occupation.} Bayesian network
  with twelve parents per qubit, median visibility $0.2$, median of three
  circuits (one circuit at $26$ qubits). (a) Exact TVD to the model against the occupation at $24$
  qubits. Dotted: independent bits. Stars: mixture of product distributions
  with the long fit, one circuit each of degree five and twelve. (b) TVD
  divided by its value at $q=0$, on graphs of degree twelve with $16$ to
  $26$ qubits. (c) Non-uniform occupations at $24$ qubits against the mean
  number of flips. Curves: uniform occupation. Squares: occupations spread
  over a factor of six. Triangles: one to eight qubits at $q_j=0.1$ and the
  others at $0.0025$.}
  \label{fig:lowq}
\end{figure*}

The occupations of interest for thermometry are between $0.5\%$ and $3\%$
(\cref{sec:deploy,sec:applications}). We therefore repeat the test for the
network with twelve parents on a fine grid, $q=0.0025$ to $0.15$, on the
lattice and the graphs of degree three to twelve, at $16$ to $24$ qubits
with three circuits per point and at $26$ qubits with one circuit of degree
five and one of degree twelve.
At small occupations the distance of the samplers from the model decreases only slightly. At $24$ qubits and degree twelve
the network is at a TVD of $0.35$ at $q=0$, $0.32$ at $q=0.005$, $0.29$ at
$q=0.01$, $0.24$ at $q=0.02$, $0.14$ at $q=0.05$ and $0.07$ at $q=0.1$
[\cref{fig:lowq}(a)]. Relative to $q=0$ these are fractions of $0.91$,
$0.83$, $0.69$, $0.41$ and $0.20$, the same on all five graph families to
within $0.03$. The mixture with the long fit, run on one circuit per family
at $q=0.01$ and $0.02$, agrees with the network to within $0.015$ on degree
five and twelve.

The distance is set by the occupation per qubit and not by the number of flips in the register [\cref{fig:lowq}(b)]. On degree twelve the fraction at $q=0.01$ is
$0.86$ at $16$ qubits and $0.83$ at $22$, $24$ and $26$ qubits, while at a
fixed mean number of flips, $nq=1$, it rises from $0.39$ to $0.50$. The
relative entropy per qubit is constant from $18$ qubits on, at $0.015$ bits
for $q=0.01$ and $0.010$ bits for $q=0.02$. At $q=0.05$ the fraction falls
from $0.47$ at $16$ qubits to $0.41$ at $24$ and is $0.42$ on the one
circuit of $26$ qubits, so the statement is firm for $q\le0.02$ only.

A spread of occupations changes the distance by $0.01$ at most [\cref{fig:lowq}(c)]. With $q_j$
drawn over a factor of six around $0.01$ the TVD at degree twelve is $0.28$,
against $0.29$ for uniform $q=0.01$, and a few warm qubits among cold ones
give the same TVD as a uniform occupation with the same $\sum_jq_j$. In one direction the comparison is exact. Let $q_j\le q_0<1/2$ for all $j$. Flipping each bit of
a sample of $p_q$ once more, with the probability $f_j$ given by
$1-2f_j=r_0/r_j$, turns every polarization in \cref{eq:factor} into $r_0$
and returns a sample of the model with the uniform occupation $q_0$. The
flips are a channel, which does not increase the TVD
(\cref{app:channel}). A sampler within $\delta$ of $p_q$ thus yields one
within $\delta$ of the uniform model, and no spectrum with $q_j\le q_0$ is
easier to sample than the uniform one.

Improving the sampler stays expensive, and a less visible circuit is harder
for it. On degree twelve the relative entropy per qubit falls by a factor
$e$ for every $40$ added parents at $q=0$, $32$ at $q=0.01$ and $27$ at
$q=0.02$, against $17$ at $q=0.05$ and $11$ at $q=0.1$. At $20$ qubits,
degree twelve and $q=0$ the TVD is $0.34$, $0.31$ and $0.23$ for a median
visibility of $0.1$, $0.2$ and $0.4$, and at $q=0.05$ it is $0.13$, $0.13$
and $0.11$.

\subsection{Role of high-order correlations}
Most of the correlation weight of the model lies at high order. At $24$ qubits and $q=0$,
between $56\%$ and $59\%$ of $\sum_{S\ne\emptyset}m_S^2$ comes from orders
above four on the lattice and the graphs of degree three to twelve, and
$11\%$ to $18\%$ from orders above ten. A kernel loss with
$\sigma^2\propto n$ gives these orders no weight. The occupations multiply
a correlation of order $k$ by $(1-2q)^k$, and at $q=0.1$ only $10\%$ to
$14\%$ of the weight remains above order four, which is why the samplers
come close there.

A network with few parents assumes that the parents screen each bit from the earlier ones. It replaces the history of
each bit in the chain rule $p(x)=\prod_jp(x_j|x_1,\dots,x_{j-1})$ by the
parents $P_j$ and leaves out the other earlier bits $R_j$. With exact
conditional tables its relative entropy to the model is
\begin{equation}
  \KL(p\|p_{\mathrm{net}})=\sum_jI\big(x_j;x_{R_j}\,\big|\,x_{P_j}\big),
  \label{eq:screening}
\end{equation}
a sum of conditional mutual informations, one per qubit, which gives the
growth in proportion to $n$. A term vanishes only if the parents screen the
qubit from the rest. On a lattice the correlations decay with distance, and
a few nearby parents remove most of the information. On a graph of degree
$d$ with long-range edges the number of qubits within $\ell$ steps grows as
$d^\ell$, and no small set separates a qubit from the others. The same
property makes the treewidth grow linearly with $n$ [\cref{fig:cost}(c)].

The mixture is not limited by its size. Its correlations pass through the
label of the component, which carries $\log_21000\approx10$ bits, while the
mutual information between two halves of the model output is at most
$1.0$ bits at $q=0$ and $0.4$ bits at $q=0.05$, over six balanced
bipartitions of each $24$-qubit circuit from the lattice to degree twelve.
The fit fixes the orders up to ten and leaves the others to whatever the
components imply, so the weight at high order is what limits the mixture.

\subsection{Statistical tests, sparse family, and scope}
With both probabilities known, a likelihood-ratio test at three standard
errors separates the model from the network with twelve parents at $24$
qubits after $30$ to $65$ samples at $q=0$ and $730$ to $2300$ at $q=0.1$.
This information limit is not reachable efficiently at scale. One efficient
test works against the samplers as we built them: the largest difference
between the correlations of the model and those of a network is always at
order two to five, of size $0.02$ to $0.04$, and $10^4$ to $10^5$ samples
resolve it. A sampler that fits these orders better removes this test, and
the long fit of the mixture already has a largest error of $0.001$ to
$0.005$ at order four. The held-out correlations of order two to five in
\cref{fig:processor}(c) therefore confirm that the device follows the model
and are not a test against samplers of this kind. Finding an efficient
test that separates the model from a well-fitted sampler at scale is an open question.

On the sparse family at $q=0$ no sampler improves on independent bits by
more than $0.01$ (\cref{tab:spoofers} in \cref{sm:spoofers}), since $90\%$ of its correlation
weight lies above order four. At a constant occupation the model itself
approaches independent bits as it grows, with a TVD between the two of
$0.18$, $0.15$ and $0.13$ at $16$, $20$ and $24$ qubits for $q=0.05$. The
separation of \cref{app:sparse} therefore needs its condition
$\sum_jq_j\le\delta$.

Our samplers differ from those of Ref.~\cite{crognaletti} in two details.
That work uses $10^4$ components, which gave no gain in our test at $20$
qubits (\cref{sec:spoofscale}), and it selects the parents of the network
by pairwise mutual information. The numbers of this appendix are distances
reached by the samplers we tested, on circuits of at most $26$ qubits, and
not lower bounds for classical sampling.

\section{Applications of thermometry of interacting spins}\label{sec:applications}
\begin{figure*}[t]
  \centering
  \includegraphics[width=\textwidth]{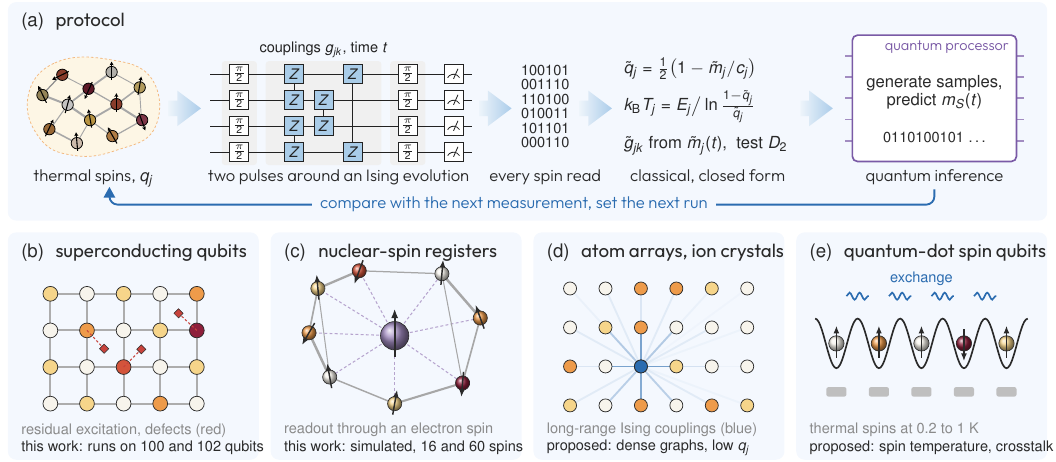}
  \caption{\textbf{Thermometry of interacting spins.} (a) The protocol. Spins
  with unknown occupations $q_j$ (colors) evolve under Ising couplings
  between two $\pi/2$ pulses, and every spin is read. The bitstrings give
  occupations, temperatures and couplings classically. A quantum processor
  loaded with them generates samples and predicts correlations, with which
  the next measurement is compared. (b) Superconducting qubits with nearby
  defects. (c) Nuclear spins around an electron spin. (d) Atom arrays and
  ion crystals with long-range couplings. (e) Electron spins in quantum
  dots.}
  \label{fig:platforms}
\end{figure*}

This appendix supports the statement of the main text that the method
applies wherever spins with independent populations evolve under Ising
couplings between two $\pi/2$ pulses and are read out one by one. We state
the three conditions, what an experiment learns and from how many
bitstrings, where the method ends, and which physical systems meet the
conditions (\cref{fig:platforms,tab:platforms}). Two of these systems are
treated in this work: we ran the protocol on superconducting processors
(\cref{sec:deploy}, with the thermometry runs in \cref{sec:thermoruns})
and simulated it for registers of nuclear
spins (\cref{sec:molecular}). The others are proposals.

\subsection{Experimental requirements}
\emph{(i) Independent populations.} Before the sequence, spin $j$ is in
$\ket1$ with probability $q_j$, independently of the other spins. A thermal
state has this form when the couplings are small against $k_{\mathrm B}T$,
with $q_j=1/(1+e^{E_j/k_{\mathrm B}T_j})$ for a level splitting $E_j$. Any
preparation with independent errors has the same form, such as imperfect
optical pumping or partial dynamic polarization. Then $T_j$ is a spin
temperature, which may differ from spin to spin.

\emph{(ii) Ising evolution between two pulses.} A $\pi/2$ pulse on every
spin, evolution for a time $t$ under $\sum_{(j,k)}g_{jk}Z_jZ_k$, and a
second $\pi/2$ pulse implement \cref{eq:U} with $\theta_{jk}=g_{jk}t$, up to the sign of all angles, which does not change the output probabilities. The
pulses must be short against the inverse couplings. Offsets $\omega_j$ of
the level splittings enter as vertex phases $\varphi_j=\omega_jt$, unless a
refocusing pulse removes them. Couplings of the form $X_jX_k$ need no
pulses. The couplings may have any range, and they need not be known in
advance when data are taken at several evolution times.

\emph{(iii) Readout of every spin.} Occupations and couplings follow from
the average of each spin, so reading one spin at a time, or an ensemble
average for each resolved site, suffices for learning. Pair averages and the consistency test need the two
spins of a pair read in the same shot, and every statement about samples needs all spins read in
the same shot.

\subsection{Learned quantities}
\begin{figure*}[t]
  \centering
  \includegraphics[width=\textwidth]{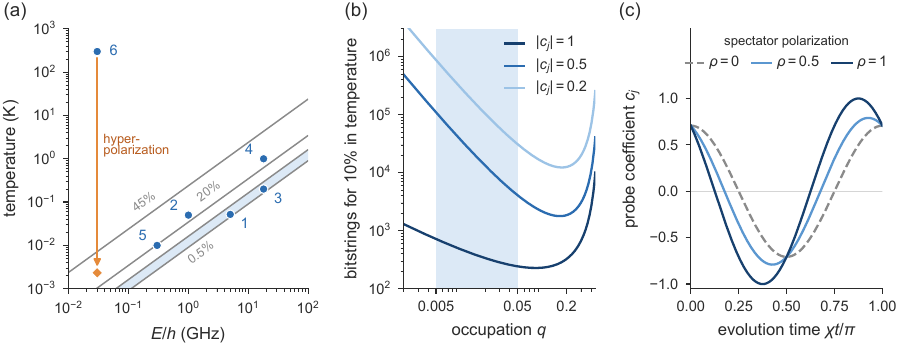}
  \caption{\textbf{Temperatures, sample numbers and spectator response.} (a) Occupation
  $q=1/(1+e^{E/k_{\mathrm B}T})$ in the plane of level splitting $E/h$ and
  temperature. Lines: $q=0.5\%$, $5\%$, $20\%$ and $45\%$. Shaded, here
  and in (b): $0.5\%$ to $5\%$, where the classical samplers of
  \cref{sec:spoofing} fall short of the model. Points: (1)
  transmon qubits at $5$~GHz and $52$~mK, (2) defects at $1$~GHz and
  $50$~mK, (3) and (4) spin qubits at $18$~GHz and $0.2$~K or $1$~K, (5)
  nuclear spins at $300$~MHz and $10$~mK, (6) nuclear spins at $30$~MHz and
  room temperature. Diamond: spin temperature of the nuclear spins of (6)
  after hyperpolarization to $r=0.3$. (b) Number of bitstrings that give
  the temperature of one spin to $10\%$ against its occupation, for three
  visibilities (\cref{eq:temperature}). (c) Coefficient $c_j$ of a probe
  spin with vertex phase $\pi/8$ next to one spectator spin, against the
  evolution time, for three polarizations $\rho$ of the spectator
  (\cref{eq:spectator}).}
  \label{fig:thermometry}
\end{figure*}

\emph{Occupations and temperatures.} For known couplings,
\cref{eq:inversion} returns the occupation of every spin from one setting
of the sequence. For a known splitting the temperature follows as
\begin{equation}
  \begin{aligned}
  k_{\mathrm B}T_j&=\frac{E_j}{\ln[(1-q_j)/q_j]},\\
  \frac{\delta T_j}{T_j}&=\frac{\delta q_j}{q_j(1-q_j)\ln[(1-q_j)/q_j]} .
  \end{aligned}
  \label{eq:temperature}
\end{equation}
\Cref{fig:thermometry}(a) places the systems of \cref{tab:platforms} in the
plane of splitting and temperature. For a qubit at $5$~GHz, occupations of
$0.005$, $0.01$ and $0.03$ correspond to $45$, $52$ and $69$~mK. The
temperature depends on the occupation through a logarithm, so at $q_j=0.01$
an occupation known to $45\%$ gives the temperature to $10\%$. The
estimated polarization has the variance $(1-c_j^2r_j^2)/(c_j^2M)$, so this
accuracy takes $4\times10^4$ bitstrings at a visibility of $0.5$ and
$3\times10^5$ at $0.2$ [\cref{fig:thermometry}(b)], for all spins from the
same bitstrings. The number is smallest near $q_j=0.17$, where
$2\times10^3$ bitstrings suffice at a visibility of $0.5$. It grows toward
$q_j=1/2$, where the occupation no longer depends on the temperature, and
toward small $q_j$, where few shots contain a flip.

\emph{Couplings and their graph.} The average of spin $j$ evolves as
$m_j(t)=r_j\cos(2\omega_jt)\prod_{k\sim j}\cos(2g_{jk}t)$. Its amplitude is
the polarization, and its modulation contains the couplings. A fit of
these curves at several evolution times recovers all couplings and all
polarizations (\cref{sec:molecular}). With joint readout, the pair ratio of
\cref{eq:edgeratio} gives each coupling from its own edge
(\cref{sec:thermoruns}), a comparison of likelihoods selects the
interaction graph among candidates (\cref{sec:sensing}), and the statistic
$D_2$ of \cref{eq:d2} tests whether the description holds
(\cref{app:bounds}).

\subsection{Choice of angle and evolution time}\label{sec:angle}
The single-spin averages and the pair correlations respond in opposite
ways to the angles $\theta_{jk}=g_{jk}t$. The variance of the estimated
polarization is smallest at small angles, where $c_j\to1$. The couplings
are read from a signal that grows with the angle. For an edge whose
endpoints have no common neighbor, the ratio $m_{jk}/(m_jm_k)$ equals
$1/\cos^2(2\theta_{jk})$ for any input (\cref{eq:edgeratio}), which exceeds one
by $4\theta_{jk}^2$ at small angles. Its statistical weight is the
connected pair correlation. On such an edge of a graph with uniform angle $\theta$, zero vertex phases and endpoint degrees $d_j$ and $d_k$,
\begin{equation}
  m_{jk}-m_jm_k=r_jr_k\,\cos^{d_j+d_k-2}(2\theta)\,\sin^2(2\theta).
  \label{eq:pairsignal}
\end{equation}
This is largest at $\cos^2(2\theta)=1-2/(d_j+d_k)$, which is $\theta=\pi/8$
on a chain, $\theta\approx\pi/10$ between two sites of degree three, and
$\theta=\pi/12$ on the square lattice. The maximal values are
$0.25\,r_jr_k$, $0.15\,r_jr_k$ and $0.11\,r_jr_k$.

Occupations are therefore read at short evolution times, and couplings and
the interaction graph at the times that maximize \cref{eq:pairsignal},
with angles between $\pi/12$ and $\pi/8$ on graphs of low degree. A
generative model far from classical surrogates needs a spread-out output
distribution (\cref{app:budget}), which is why our numerical tests use
$\pi/8$ on lattices. On a dense graph with many weak
couplings, $c_j(t)\approx\exp(-2t^2\sum_kg_{jk}^2)$, and the visibility
limits the evolution time to about $(\sum_kg_{jk}^2)^{-1/2}$.

\subsection{Benefits of the learned model}
\emph{Thermometry while the spins interact.} The sequence reads the
populations with the couplings on, for all spins at once, without a fit,
and with the interval of \cref{eq:hoeffding} for every value. In the runs
of \cref{sec:deploy} these intervals contain the realized targets for
$102$ of $102$ and for $98$ of $100$ qubits.

\emph{Changes of temperature without the couplings.} If two sets of
bitstrings differ only in the populations, the ratio of their single-spin
averages is $r'_j/r_j$, and the coefficient $c_j$ cancels. Heating, cooling
and drift of individual spins are therefore visible when the couplings and
even the graph are unknown (\cref{sec:encode}).

\emph{A generative model of the measured system.} The learned numbers
define a circuit, and a processor that runs it generates bitstrings of the
same thermal state at any evolution time, including times that were never
measured. Classically the model predicts every correlation as
$m_S=c_S\prod_{j\in S}r_j$. For a spin register, a pair average at a
withheld time is predicted with an error $8$ to $36$ times below that of a direct measurement (\cref{sec:molecular}). Generated bitstrings carry no
new information about the system, and we use them as the reference with which new
shots are compared.

\emph{Joint statistics without joint records.} Training uses the average of
each spin and nothing else. It therefore applies to data that contain no
bitstrings, such as spins read one at a time, ensemble averages of resolved
sites, or counters that accumulate the statistics of each spin. Within the
model class the $n$ averages fix the full distribution by \cref{eq:tv}, and
a processor generates the joint configurations that were never recorded.
The correlations of these configurations are supplied by the circuit and
not by the data. The circuit description must then be established
separately, from joint readout in a part of the shots through $D_2$, or
from the dynamics (\cref{sec:thermoruns}).

\emph{Rare collective configurations.} A dataset of $M$ bitstrings
resolves an event of probability $p$ only for $Mp\gg1$, whereas the model
predicts it from $n$ occupations that all $M$ strings determine. The
prediction comes with the relative guarantee of \cref{eq:relbound}, and in
our example on $16$ qubits it is ten times more accurate than counting
(\cref{app:rare}). Evaluating a collective event takes about $100/p$
generated samples for an accuracy of $10\%$. This is the task for which
fast generation matters most, as $10^6$ samples of a graph of degree twelve
on $100$ qubits cost $2\times10^{25}$ operations classically
(\cref{sec:sampling}).

\emph{One set of reference samples for many spectra.} By \cref{eq:xorconv}
the spectrum enters a sample only through the flips $y$, which can be added
in software to stored samples $z$ of the circuit (\cref{sec:deploy}). When
the same couplings are studied at several temperatures, or the same device
under several operating conditions, each new spectrum costs one pass over
its data and no further runs of the processor. The stored samples carry the
occupations $q^{\mathrm{dev}}_j$ of the device on which they were taken,
and they serve every spectrum above these through \cref{eq:compensate}.

\emph{Feedback.} In the runs of \cref{sec:deploy} the occupations select
the qubits, set the input of the next run through \cref{eq:compensate},
and expose drift between two jobs (\cref{sec:designed}). Choosing the next
evolution time of a spin register from the Fisher information of the fit
(\cref{sec:molecular}) is a loop that we have not run.

\subsection{Limitations}
\emph{Scope.}
Populations that are correlated before the sequence, as in a thermal state
with couplings comparable to $k_{\mathrm B}T$ or after errors common to
several spins, break the factorization of the averages. Couplings that
exchange excitations, and energy relaxation during the sequence, do not
commute with the bit flips, so the identity $m_j=c_jr_j$ fails. The
statistic $D_2$ reports both departures and does not correct them. Spins
that are not read enter only as spectators (\cref{sec:spectators}), and a
system read only through ensemble averages gives the parameters but no
bitstrings and no consistency test.

\emph{Readout errors.} The sequence returns the
composition of the thermal occupation with the preparation and readout
flips, an upper bound on the thermal part. Separating the two takes an
independent calibration of the readout, or a change of temperature seen
through the ratio above.

\emph{Sample cost at low occupation and drift.} The error of $\qt_j$ is at most $1/(2|c_j|\sqrt M)$. Resolving $q_j=0.01$ to a tenth of its
value at a visibility of $0.2$ takes $6\times10^6$ bitstrings, although
the temperature is known to $10\%$ after $3\times10^5$. On the processor
the reading of one qubit moves by $0.010$ from job to job, which sets the
resolution of a single qubit there (\cref{sec:thermoruns}).

\emph{Dephasing.} Dephasing during the evolution is
a random vertex phase, under which \cref{eq:factor} holds with coefficients
averaged over the phases. The visibility falls by a factor that has to be
calibrated or fitted.

\emph{Dense graphs.} We tested the fit of the
couplings from single-spin curves on trees and on one lattice. We give the details in \cref{sec:loops}.

\emph{Binary data that are not spins.} \Cref{eq:xorconv} can be read as a
statistical model of any set of binary variables, in which a fixed
reference distribution carries the correlations and independent flips adapt
it to the data.
The training does not require a quantum source, but the model class
restricts the data.
By \cref{eq:marginal} the
probability that bit $j$ reads one lies within $|c_j|/2$ of one half. Sparse
data, in which each bit is rarely one, as for the hits of a detector array
or the firing of neurons, require visibilities close to one and thus small
angles. In this limit the circuit approaches its classical counterpart of
independent flips (\cref{sm:coeff}): on the $4\times4$ lattice at an
angle of $0.1$, where each bit of the bare circuit reads one with a
probability of at most $0.05$, the two are at a total variation distance of $0.03$. A reference
circuit for such data would also have to be learned and validated first.
We therefore place the applications in systems where the circuit is the
physics of the source.

\subsection{Spectator spins}\label{sec:spectators}
Some spins cannot be addressed, such as defects, the nuclear spins of a
host crystal, or neighbors outside the register. Let a probe spin $j$
couple with strengths $\chi_{jk}$ to such spectators, each in $\ket0$ or
$\ket1$ with polarization $\rho_k$ and static during one sequence. A
spectator shifts the vertex phase of the probe by $\pm\chi_{jk}t$. The
circuit commutes with the bit flips for every configuration of the
spectators, so \cref{eq:xorconv,eq:factor} hold, with
\begin{equation}
  c_j=\mathrm{Re}\Big[e^{2\ii\varphi_j}\prod_k\big(\cos(2\chi_{jk}t)
      +\ii\rho_k\sin2\chi_{jk}t\big)\Big]\prod_{l\sim j}\cos2\theta_{jl},
  \label{eq:spectator}
\end{equation}
where $l$ runs over the pulsed neighbors [\cref{fig:thermometry}(c)].
Unpolarized spectators, $\rho_k=0$, act like pulsed neighbors and lower
the visibility by a factor $\cos(2\chi_{jk}t)$. Polarized spectators add a
term that is odd in the time and proportional to $\rho_k\sin(2\varphi_j)$.
If the vertex phase is known and nonzero, the probe reads the polarization
of a spin that we never measure, and \cref{eq:temperature} converts it
into a temperature. The effect is the frequency shift of a Ramsey
measurement.

\begin{table*}[t]
\centering\footnotesize
\caption{Systems that meet the three conditions. Occupations are orders of
magnitude. The last column says what this work contains.}
\label{tab:platforms}
\setlength{\tabcolsep}{5pt}
\begin{tabular}{@{}llllll@{}}
\toprule
\parbox[t]{.135\textwidth}{\raggedright\strut System\strut} & \parbox[t]{.18\textwidth}{\raggedright\strut Origin of the occupations\strut} & \parbox[t]{.165\textwidth}{\raggedright\strut Ising couplings\strut} & \parbox[t]{.15\textwidth}{\raggedright\strut Readout\strut} & \parbox[t]{.075\textwidth}{\raggedright\strut $q_j$\strut} & \parbox[t]{\dimexpr.295\textwidth-10\tabcolsep\relax}{\raggedright\strut Status\strut}\\
\midrule
\parbox[t]{.135\textwidth}{\raggedright\strut Superconducting qubits~\cite{geerlings,jin,mundada}\strut} & \parbox[t]{.18\textwidth}{\raggedright\strut residual excitation, with preparation, readout and gate flips\strut} & \parbox[t]{.165\textwidth}{\raggedright\strut programmed gates, or the static couplings of idle qubits\strut} & \parbox[t]{.15\textwidth}{\raggedright\strut dispersive, all qubits in each shot\strut} & \parbox[t]{.075\textwidth}{\raggedright\strut $0.005$--$0.05$\strut} & \parbox[t]{\dimexpr.295\textwidth-10\tabcolsep\relax}{\raggedright\strut run on $100$ and $102$ qubits (\cref{sec:deploy})\strut}\\\addlinespace[2pt]
\parbox[t]{.135\textwidth}{\raggedright\strut Defects near superconducting qubits~\cite{lisenfeld,muller}\strut} & \parbox[t]{.18\textwidth}{\raggedright\strut thermal, for splittings up to a few $k_{\mathrm B}T$\strut} & \parbox[t]{.165\textwidth}{\raggedright\strut shift of the qubit frequency by the state of the defect\strut} & \parbox[t]{.15\textwidth}{\raggedright\strut through the qubit, as a spectator\strut} & \parbox[t]{.075\textwidth}{\raggedright\strut $0.01$--$0.5$\strut} & \parbox[t]{\dimexpr.295\textwidth-10\tabcolsep\relax}{\raggedright\strut proposed (\cref{eq:spectator})\strut}\\\addlinespace[2pt]
\parbox[t]{.135\textwidth}{\raggedright\strut Nuclear spins at a color center~\cite{robledo,bradley,abobeih,randall}\strut} & \parbox[t]{.18\textwidth}{\raggedright\strut dynamic polarization, different for each spin\strut} & \parbox[t]{.165\textwidth}{\raggedright\strut dipolar, secular part\strut} & \parbox[t]{.15\textwidth}{\raggedright\strut single shot, through the electron spin\strut} & \parbox[t]{.075\textwidth}{\raggedright\strut $0.05$--$0.5$\strut} & \parbox[t]{\dimexpr.295\textwidth-10\tabcolsep\relax}{\raggedright\strut simulated, $16$ spins on a lattice (\cref{sec:loops})\strut}\\\addlinespace[2pt]
\parbox[t]{.135\textwidth}{\raggedright\strut Molecules and solids\strut} & \parbox[t]{.18\textwidth}{\raggedright\strut thermal, or hyperpolarized\strut} & \parbox[t]{.165\textwidth}{\raggedright\strut scalar couplings, weak-coupling limit\strut} & \parbox[t]{.15\textwidth}{\raggedright\strut ensemble average of each resolved site\strut} & \parbox[t]{.075\textwidth}{\raggedright\strut $0.2$--$0.5$\strut} & \parbox[t]{\dimexpr.295\textwidth-10\tabcolsep\relax}{\raggedright\strut simulated with bitstrings, $12$ and $60$ spins (\cref{sec:molecular})\strut}\\\addlinespace[2pt]
\parbox[t]{.135\textwidth}{\raggedright\strut Atom arrays~\cite{zeiher}\strut} & \parbox[t]{.18\textwidth}{\raggedright\strut preparation errors\strut} & \parbox[t]{.165\textwidth}{\raggedright\strut van der Waals or dressed, long range\strut} & \parbox[t]{.15\textwidth}{\raggedright\strut fluorescence of every atom\strut} & \parbox[t]{.075\textwidth}{\raggedright\strut $\sim0.01$\strut} & \parbox[t]{\dimexpr.295\textwidth-10\tabcolsep\relax}{\raggedright\strut proposed\strut}\\\addlinespace[2pt]
\parbox[t]{.135\textwidth}{\raggedright\strut Ion crystals~\cite{bohnet}\strut} & \parbox[t]{.18\textwidth}{\raggedright\strut preparation errors\strut} & \parbox[t]{.165\textwidth}{\raggedright\strut mediated by the motion, all pairs\strut} & \parbox[t]{.15\textwidth}{\raggedright\strut fluorescence, of every ion in chains\strut} & \parbox[t]{.075\textwidth}{\raggedright\strut $\lesssim0.01$\strut} & \parbox[t]{\dimexpr.295\textwidth-10\tabcolsep\relax}{\raggedright\strut proposed\strut}\\\addlinespace[2pt]
\parbox[t]{.135\textwidth}{\raggedright\strut Spin qubits in quantum dots~\cite{philips,huang}\strut} & \parbox[t]{.18\textwidth}{\raggedright\strut thermal at $0.1$ to $1$~K\strut} & \parbox[t]{.165\textwidth}{\raggedright\strut exchange with a gradient of the splittings\strut} & \parbox[t]{.15\textwidth}{\raggedright\strut conversion of spin to charge\strut} & \parbox[t]{.075\textwidth}{\raggedright\strut $0.01$--$0.3$\strut} & \parbox[t]{\dimexpr.295\textwidth-10\tabcolsep\relax}{\raggedright\strut proposed\strut}\\\addlinespace[2pt]
\bottomrule
\end{tabular}
\end{table*}

\subsection{Candidate systems}
\Cref{tab:platforms} lists the systems, and Ref.~\cite{mehboudi} reviews
thermometry with quantum probes more broadly.

\emph{Superconducting processors.} The residual excitation of transmon
qubits~\cite{geerlings,jin} lies in or near the shaded range of
\cref{fig:thermometry}(a). The bare circuit of \cref{fig:processor}
returns $0.017$ on average, of which $0.012$ is present at zero angle and
$0.003$ is the readout error of the calibration table (\cref{sec:routed}).
The value is an effective temperature of the circuit and an upper bound on
that of the idle qubits. Idle qubits with static $ZZ$
couplings~\cite{mundada} offer a variant without gates.

\emph{Defects.} A two-level defect in the oxides of a
circuit~\cite{lisenfeld,muller} that is detuned from a qubit shifts the
qubit frequency by an amount that depends on its state. It is a spectator
in the sense of \cref{eq:spectator} when it switches slowly on the scale
of one sequence. Defects near $1$~GHz are thermal at $50$~mK, with
$q=0.28$, and their polarization reports the temperature of the material
that hosts them.

\emph{Nuclear spins.} The carbon nuclear spins around a nitrogen-vacancy
center form registers of about ten qubits~\cite{bradley}. The differences
of their hyperfine shifts suppress the exchange of excitations and leave
the Ising part of the dipolar coupling~\cite{abobeih,randall}, and the
electron spin polarizes them and reads them out in single
shots~\cite{robledo}. The couplings among $27$ such spins have been
measured pair by pair~\cite{abobeih}. The sequence here returns them
together from the single-spin curves (\cref{fig:register}). In a
liquid or a solid the same sequence acts on many copies and returns
$m_j(t)$ without sampling noise.
In thermal equilibrium at room temperature, nuclear spins at $30$~MHz have
a polarization of only $r\approx2\times10^{-6}$. Hyperpolarization
methods, such as dynamic nuclear polarization, transfer the much larger
polarization of electron spins to the nuclei and raise $r$ by orders of
magnitude. A polarization of $r=0.3$ at $30$~MHz
is a spin temperature of $2$~mK [\cref{fig:thermometry}(a)], and a solid
at $10$~mK and $300$~MHz reaches $r=0.6$ in equilibrium. In this ensemble
setting the learning step coincides with established spectroscopy of
couplings, and the model adds the joint statistics of a single molecule.

\emph{Atom arrays and ion crystals.} The sequence of pulses around a
Rydberg-dressed Ising evolution has been run on lattices of up to about
two hundred atoms with readout of every site~\cite{zeiher}. Ion crystals
realize Ising couplings between all pairs on hundreds of
ions~\cite{bohnet}. That experiment reads the total fluorescence, whose
contrast is the average of $m_j(t)$ over the crystal, and readout of every
ion is established in linear chains. In both systems the occupation is
the preparation error of each atom or ion, of order $0.01$, and the graph is
dense. They realize the long-range graphs of \cref{sec:sampling} in the
system itself. One exact sample of a graph of degree twelve on $100$
qubits costs $2\times10^{19}$ operations, and the best fitted sampler
stays at a total variation distance of $0.29$ from the model at $24$
qubits and $q=0.01$ (\cref{sec:lowq}).

\emph{Spin qubits in quantum dots.} Electron spins in silicon quantum dots
have splittings of $10$ to $20$~GHz and are operated from below $0.1$~K to
above $1$~K~\cite{philips,huang}. After a wait longer than the relaxation
time they are thermal, with $q=0.01$ at $0.2$~K and $q=0.3$ at $1$~K for
$18$~GHz. Exchange between neighboring dots reduces to an Ising coupling
when the difference of their splittings exceeds it, the regime of the
controlled-phase gate.

\clearpage
\pdfbookmark[0]{Supplemental Material}{supp}
\renewcommand{\addcontentsline}[3]{}
\makeatletter
\setcounter{section}{0}
\setcounter{equation}{0}
\setcounter{figure}{0}
\setcounter{table}{0}
\counterwithout{equation}{section}
\renewcommand{\thesection}{S\arabic{section}}
\renewcommand{\theequation}{S\arabic{equation}}
\renewcommand{\thefigure}{S\arabic{figure}}
\renewcommand{\thetable}{S\arabic{table}}
\renewcommand{\theHsection}{supp.\arabic{section}}
\renewcommand{\theHequation}{supp.\arabic{equation}}
\renewcommand{\theHfigure}{supp.\arabic{figure}}
\renewcommand{\theHtable}{supp.\arabic{table}}
\def\@sectioncntformat#1{\csname the#1\endcsname}
\makeatother
\crefalias{appendix}{supp}
\crefalias{subappendix}{supp}
\crefalias{subsubappendix}{supp}
\newcommand{\smentry}[2]{\noindent\hyperref[#1]{\ref*{#1}.\ #2}\dotfill\pageref{#1}\par\smallskip}

\onecolumngrid
\begin{center}
  {\large\textbf{Supplemental Material}}\\[6pt]
  \textbf{Trained classically, deployed on 100-qubit processors: quantum
  generative models for spin-ensemble thermometry}
\end{center}
\vspace{6pt}
\twocolumngrid

This Supplemental Material collects results that extend the paper, together with the records that a reader needs only for a specific check. Each section names
the part of the paper that it supplements. Labels without the prefix S
refer to the main text and its appendices.

\emph{Derivations.} \Cref{app:likelihood} rederives the training formula
from the relative entropy. \Cref{sm:coeff} gives the pair ratio for any
number of common neighbors and the classical counterpart of the circuit.
\Cref{sm:circuits} bounds the smallest closed set on a square lattice and
compares the model with the known results on noisy commuting circuits.

\emph{Extensions.} \Cref{app:sparse} constructs the sparse family with a
conditional separation between learning and sampling at low temperature.
\Cref{app:encoded} extends the method with flag qubits to thermal states
that are hard to sample at constant temperature. \Cref{sec:molecular}
simulates the inference of populations and couplings in a nuclear-spin
register.

\emph{Records.} \Cref{sm:hardware} contains a table of the main processor runs, the
simulations on processor noise models, the further thermometry data and the
routed runs.
\Cref{sm:spoofers} tabulates the distances between the model and the
fitted classical samplers. \Cref{app:checks} describes the repository with the code, the data and the independent
numerical checks.

\vspace{8pt}
\noindent\textbf{Contents}\par\smallskip
\smentry{app:likelihood}{Alternative derivation from the relative entropy}
\smentry{sm:coeff}{Circuit coefficients: general pair ratio and classical counterpart}
\smentry{sm:circuits}{Closed sets on the lattice and known results}
\smentry{app:sparse}{The sparse ensemble and the low-temperature separation}
\smentry{app:encoded}{Flag qubits}
\smentry{sec:molecular}{Molecular register}
\smentry{sm:hardware}{Processor runs: simulations and further data}
\smentry{sm:spoofers}{Fitted classical samplers: distances at $24$ qubits}
\smentry{app:checks}{Code, data and checks}
\vspace{8pt}

\section{Alternative derivation from the relative entropy}\label{app:likelihood}

This section supplements \cref{app:loss,app:samples}. It rederives the
training formula from a likelihood loss. It
follows \cref{app:training} with the relative entropy in place of the total
variation distance (TVD), arrives at the same \cref{eq:inversion}, and
gives the bounds on the relative entropy that the main text mentions after
\cref{eq:hoeffding}. Logarithms in the formulas are natural, and numerical values of the relative entropy are converted to bits.

\subsection{Relative entropy and exact likelihood}

The relative entropy of two distributions,
$\KL(P\|Q)=\sum_xP(x)\ln[P(x)/Q(x)]$, is non-negative and vanishes only for
$P=Q$, by $\ln t\le t-1$ at $t=Q(x)/P(x)$. For the target and the model,
$\KL(p^\star\|p_q)=-\E_{x\sim p^\star}\ln p_q(x)$ up to a term that does not
depend on $q$. The data estimate the expectation as
$-\frac1M\sum_t\ln p_q(x^{(t)})$, so minimizing the relative entropy over
$q$ is maximizing the likelihood.

We first follow the direct route. From \cref{eq:Bq},
$\partial_{q_j}B_q(y)=B_q(y)(y_j-q_j)/[q_j(1-q_j)]$, and in
\cref{eq:xorconv} only $B_q$ depends on the occupations. With the
conditional probability $\Prob_q(y|x)=B_q(y)p_0(x\oplus y)/p_q(x)$ of the
hidden flips given the output, we get
$\partial_{q_j}\ln p_q(x)=[\Prob_q(y_j=1|x)-q_j]/[q_j(1-q_j)]$ and
\begin{equation}
  \frac{\partial}{\partial q_j}\KL(p^\star\|p_q)
  =\frac{q_j-\E_{x\sim p^\star}\big[\Prob_q(y_j=1|x)\big]}{q_j(1-q_j)} .
  \label{eq:klgrad}
\end{equation}
The gradient vanishes when each occupation equals the probability that bit
$j$ was flipped, averaged over the data, which holds at $q=q^\star$ for
$p^\star=p_{q^\star}$. The condition is of no direct use, since the
conditional probability contains the output probabilities of the circuit
and a sum over $2^n$ strings. The objective is also not jointly convex.
For a chain of three qubits with $\theta=\varphi=\pi/8$ and
$q^\star=(0.08,0.15,0.05)$ the matrix of second derivatives has a negative
eigenvalue at about $30\%$ of random points of the cube $[0,1]^3$.

\subsection{Data processing and two bounds}

Like the TVD, the relative entropy does not increase under a channel,
$\KL(P'\|Q')\le\KL(P\|Q)$ for $P'(x)=\sum_yP(y)W(x|y)$ and the same for
$Q$. This follows from the log-sum inequality
$\sum_ya_y\ln(a_y/b_y)\ge a\ln(a/b)$ for non-negative numbers with the sums
$a$ and $b$, applied to $a_y=P(y)W(x|y)$ and $b_y=Q(y)W(x|y)$ at a fixed
output $x$ and summed over $x$.

We apply this to the two channels of \cref{app:channel}. The single-qubit
measurement maps $p^\star$ and $p_q$ to coins with the probabilities
$s^\star_j$ and $s_j$ of the outcome $1$. With
$\mathrm{kl}(a\|b)=a\ln\frac ab+(1-a)\ln\frac{1-a}{1-b}$ for the relative
entropy of two coins, we get
$\KL(p^\star\|p_q)\ge\mathrm{kl}(s^\star_j\|s_j)$ for every $j$ and any
target, and the largest of the $n$ right-hand sides is at least their
average. For a target in the model class, the channel of \cref{eq:W} gives
$\KL(p_{q^\star}\|p_q)\le\KL(B_{q^\star}\|B_q)$, and the relative entropy
of two product distributions is the sum over the factors. Together,
\begin{equation}
  \frac1n\sum_j\mathrm{kl}\big(s^\star_j\|s_j(q_j)\big)
  \le\KL(p_{q^\star}\|p_q)\le\sum_j\mathrm{kl}(q^\star_j\|q_j) ,
  \label{eq:klbound}
\end{equation}
which is the counterpart of \cref{eq:tvsandwich}.

\subsection{Single-qubit likelihood loss}

In the lower bound of \cref{eq:klbound} we replace the unknown
$s^\star_j$ by the frequency $\tilde s_j=(1-\mt_j)/2$ of the outcome $1$ in
the data. Up to the factor $1/n$ and a term that does not depend on $q$,
this gives the loss
\begin{equation}
  \mathcal L(q)=-\sum_j\Big[\tilde s_j\ln s_j(q_j)
  +(1-\tilde s_j)\ln\big(1-s_j(q_j)\big)\Big] ,
  \label{eq:loss}
\end{equation}
the negative log-likelihood of the data when each bit is considered on its
own. Term $j$ depends on $q_j$ only, and with
$\partial s_j/\partial q_j=c_j$ from \cref{eq:marginal},
\begin{equation}
  \frac{\partial\mathcal L}{\partial q_j}
  =c_j\,\frac{s_j(q_j)-\tilde s_j}{s_j(q_j)[1-s_j(q_j)]} .
  \label{eq:lossgrad}
\end{equation}
In contrast to \cref{eq:klgrad}, this gradient contains the circuit only
through $c_j$. The matrix of second derivatives is diagonal with the
entries $c_j^2[\tilde s_j/s_j^2+(1-\tilde s_j)/(1-s_j)^2]\ge0$, so the loss
is jointly convex. For $c_j\neq0$ the gradient vanishes only at
$s_j(q_j)=\tilde s_j$, that is, at $c_j(1-2q_j)=\mt_j$, whose solution is
\cref{eq:inversion}, clipped to $[0,1]$ as before. The single-qubit
likelihood and the loss of \cref{eq:absloss} thus have the same minimum. In
statistical terms, $\qt$ maximizes a composite likelihood built from the
single-qubit marginals. At finite $M$ it differs from the maximum of the
full likelihood, which also uses the correlations (\cref{app:loss}).

\subsection{Guarantees and relation to the total variation distance}

For the trained model we combine the upper bound of \cref{eq:klbound} at
$q=\qt$ with $\mathrm{kl}(a\|b)\le(a-b)^2/[b(1-b)]$, which follows from
$\ln t\le t-1$ in both terms, and obtain
\begin{equation}
  \KL(p_{q^\star}\|p_{\qt})\le\sum_j\frac{(\qt_j-q^\star_j)^2}{\qt_j(1-\qt_j)} .
  \label{eq:klchi}
\end{equation}
With \cref{eq:hoeffding} the right-hand side is of the order
$n\ln(2n/\delta)/(c_{\min}^2M)$ as long as the learned occupations stay
away from $0$ and $1$, and of the order $n\ln n$ samples then suffice for a
fixed relative entropy.

The two distances are related by Pinsker's inequality,
$\TV(P,Q)\le\sqrt{\KL(P\|Q)/2}$, with the relative entropy in natural
units, such that a small relative entropy implies a small TVD. As long as the learned occupations stay away from $0$ and $1$, \cref{eq:klchi} combined with Pinsker's inequality lowers the sample count that follows from \cref{eq:tvsamples} by a factor of the order $n$. For the three-qubit chain trained on $M=10^5$
samples (\cref{app:samples}), $\TV=0.0034$ and $\sqrt{\KL/2}=0.0039$, which
corresponds to a relative entropy of about $4\times10^{-5}$ bits. The
converse does not hold, since the relative entropy is unbounded and the upper
bound of \cref{eq:klbound} diverges when a learned occupation is clipped to
$0$ or $1$, while the bounds on the TVD remain finite. The choice of the
distance thus decides only in which quantity the guarantee is stated.

\section{Circuit coefficients: general pair ratio and classical counterpart}\label{sm:coeff}
This section supplements \cref{app:moments,app:ratio}. It gives the pair
ratio for a pair of qubits with any number of common neighbors, and it
identifies the part of the circuit coefficients that a classical model of
independent flips reproduces.

\paragraph{Pair ratio with common neighbors.}
Let $C_{jk}$ be the set of common neighbors of the qubits $j$ and $k$, and
let $\sigma_l=\tau_{jl}\tau_{kl}$ for $l\in C_{jk}$, with the tangents
$\tau_t=\tan(2\theta_t)$ of \cref{eq:tangents}. An even subset $T$ of the
cut terms contains for each other vertex $l$ both edges $(jl)$ and $(kl)$
or neither. It thus selects a subset $C$ of the common neighbors, and it
contains the two vertex terms exactly when $|C|$ is odd. Then $|T|$ is a
multiple of four, every sign in \cref{eq:tangents} is positive, and
\begin{equation}
  \begin{aligned}
  R_{jk}=\big(\cos^2(2\theta_{jk})\big)^{-[jk\in E]}
  \Big[&\sum_{C\subseteq C_{jk},\,|C|\ \mathrm{even}}\prod_{l\in C}\sigma_l\\
  &+\tau_j\tau_k\sum_{C\subseteq C_{jk},\,|C|\ \mathrm{odd}}\prod_{l\in C}\sigma_l\Big],
  \end{aligned}
  \label{eq:pairratio}
\end{equation}
where the bracket $[jk\in E]$ is one if $j$ and $k$ are joined by an edge and zero
otherwise. The three cases of \cref{app:ratio} are $C_{jk}=\emptyset$ with
and without an edge, and a single common neighbor without an edge. On an
edge that lies on a triangle the pair average contains the couplings of
the neighboring edges as well, and \cref{eq:pairratio} replaces the
edge-by-edge relation of \cref{eq:edgeratio}.

\paragraph{Classical counterpart.}
The empty subset in \cref{eq:even} has a classical meaning. Consider $n$
bits, initially zero, on which every term acts independently: with the
probability $\sin^2\theta_t$ the term $t$ flips the bits it contains, one
bit for a vertex term and two for an edge. The parity of a set $S$ changes
sign for each cut term that acts, such that its average is
$\prod_{t\in C(S)}(1-2\sin^2\theta_t)=\prod_{t\in C(S)}\cos(2\theta_t)$,
the term $T=\emptyset$ of \cref{eq:even}. By \cref{eq:UX} the circuit
applies the same flips with the amplitudes $\cos\theta_t$ and
$\ii\sin\theta_t$ in place of probabilities, and the non-empty even subsets
are the interference between sets of flips that lead to the same output.
The classical model has the visibilities of \cref{eq:cj} and, on a graph
without triangles, the same averages on every edge. Without vertex phases
it coincides with the circuit on a forest, where no two sets of flips lead
to the same output. It differs first on pairs of qubits with a common
neighbor. On the $4\times4$ lattice with $\theta=\varphi=\pi/8$ the two
distributions are at a TVD of $0.42$ at $q=0$, $0.38$ at $q=0.01$ and $0.21$ at $q=0.1$, and of $0.19$ at $q=0$ for $\theta=\varphi=\pi/16$. The single-qubit data thus do not distinguish the circuit from
its classical counterpart, and the difference between the two is carried
entirely by the interference terms.

\section{Closed sets on the lattice and known results}\label{sm:circuits}
This section supplements \cref{sec:whichcircuits}. It contains the
argument for the size of the smallest closed set on a square lattice, which
enters \cref{eq:closedbound}, and \cref{tab:compat}, which sets the model
beside the known results on noisy commuting circuits.

\paragraph{Smallest closed set on a square lattice.}
A set $S$ is closed if every vertex outside $S$ has an even number of
neighbors in $S$ (\cref{app:clifford}). On the $L\times L$ square lattice,
open or periodic, the smallest non-empty closed set has a size $s_{\min}$
with
\begin{equation}
  L/2\le s_{\min}\le L .
  \label{eq:smin}
\end{equation}
The upper bound follows from the diagonal $\{(i,i)\}$. For the lower bound we walk
across the lattice inside $S$. Let $S$ be closed and non-empty, and let
$(x,y)\in S$ have the smallest first coordinate (any vertex of $S$ on the
periodic lattice). On the open lattice $x=0$, since otherwise $(x-1,y)$
would have exactly one neighbor in $S$. If $(x+1,y)\in S$ we move there.
Otherwise $(x+1,y)$ has the neighbor $(x,y)$ in $S$ and, $S$ being closed,
a second one among $(x+2,y)$ and $(x+1,y\pm1)$, and we move to it. Each
step raises the first coordinate by one or two, so the walk visits at
least $\lceil L/2\rceil$ distinct vertices of $S$ before it has crossed the
lattice. Exhaustive search gives $s_{\min}=L$ for $L\le6$
(\cref{app:checks}), so the upper bound is the tight one at these sizes.

\paragraph{Known results.}
\Cref{tab:compat} lists the results on the classical simulation and on the
hardness of noisy commuting circuits that are closest to our setting, and
states for each how it relates to the distribution $p_q$. The first two rows are classical simulation algorithms for noisy circuits. The first requires anticoncentration and therefore does not apply to $\Fpi$, while for the sparse family of \cref{app:sparse} it applies at constant temperature only. The second does not cover a single layer of input flips. The
next three rows are families with hardness results, in which the spectrum
is invisible to the single-qubit averages or needs flag qubits
(\cref{app:encoded}). The last three rows are the settings of this work:
the lattice, for which we make no hardness claim, the graphs with
long-range edges of \cref{sec:sampling}, and the sparse family of
\cref{app:sparse}.
\begin{table*}[t]
\centering\small
\begin{tabular}{@{}lll@{}}
\toprule
\parbox[t]{.25\textwidth}{\raggedright\strut Result\strut} & \parbox[t]{.33\textwidth}{\raggedright\strut Setting\strut} & \parbox[t]{\dimexpr.42\textwidth-4\tabcolsep\relax}{\raggedright\strut Relation to this work\strut}\\\midrule
\parbox[t]{.25\textwidth}{\raggedright\strut Classical simulation with noise after the circuit~\cite{bms}\strut} & \parbox[t]{.33\textwidth}{\raggedright\strut depolarizing noise on every qubit after the circuit, anticoncentrating base\strut} & \parbox[t]{\dimexpr.42\textwidth-4\tabcolsep\relax}{\raggedright\strut Same noise as our input flips. Applies to every anticoncentrating circuit. Does not apply to $\Fpi$\strut}\\
\parbox[t]{.25\textwidth}{\raggedright\strut Classical simulation with noise after each layer~\cite{rwl}\strut} & \parbox[t]{.33\textwidth}{\raggedright\strut Pauli noise on every qubit after each layer of gates, depth above a constant threshold\strut} & \parbox[t]{\dimexpr.42\textwidth-4\tabcolsep\relax}{\raggedright\strut Does not cover a single layer of flips at the input\strut}\\
\parbox[t]{.25\textwidth}{\raggedright\strut Clifford hard families~\cite{fujiitamate,bermejovega}\strut} & \parbox[t]{.33\textwidth}{\raggedright\strut Clifford entanglers, random vertex phases\strut} & \parbox[t]{\dimexpr.42\textwidth-4\tabcolsep\relax}{\raggedright\strut Spectrum invisible (\cref{eq:evencut}). Thermal state at constant $q$ classically simulable by Ref.~\cite{bms}\strut}\\
\parbox[t]{.25\textwidth}{\raggedright\strut Clifford families with flag qubits~\cite{rw}\strut} & \parbox[t]{.33\textwidth}{\raggedright\strut single input flip layer on qubits and flags, constant temperature\strut} & \parbox[t]{\dimexpr.42\textwidth-4\tabcolsep\relax}{\raggedright\strut Flag parities carry the spectrum at visibility one. Sampling hard under the conjectures of~\cite{rw} (\cref{app:encoded})\strut}\\
\parbox[t]{.25\textwidth}{\raggedright\strut BMS sparse family~\cite{bms}\strut} & \parbox[t]{.33\textwidth}{\raggedright\strut $\diag(1,1,1,\ii^k)$ entanglers, $k$ uniform in $\{0,\dots,3\}$\strut} & \parbox[t]{\dimexpr.42\textwidth-4\tabcolsep\relax}{\raggedright\strut Anticoncentrates, but a quarter of its pair gates are Clifford CZ: almost all qubits invisible\strut}\\
\parbox[t]{.25\textwidth}{\raggedright\strut $\Fpi$ on a lattice, constant temperature\strut} & \parbox[t]{.33\textwidth}{\raggedright\strut single input flip layer, non-anticoncentrating base\strut} & \parbox[t]{\dimexpr.42\textwidth-4\tabcolsep\relax}{\raggedright\strut No hardness claim: a column sweep samples the lattice efficiently (\cref{sec:sampling})\strut}\\
\parbox[t]{.25\textwidth}{\raggedright\strut Long-range graphs, fixed visibility\strut} & \parbox[t]{.33\textwidth}{\raggedright\strut single input flip layer, non-anticoncentrating base\strut} & \parbox[t]{\dimexpr.42\textwidth-4\tabcolsep\relax}{\raggedright\strut Cost of the tested classical methods grows exponentially with $n$ (\cref{sec:sampling})\strut}\\
\parbox[t]{.25\textwidth}{\raggedright\strut $\Fsp$, low temperature\strut} & \parbox[t]{.33\textwidth}{\raggedright\strut single input flip layer with $\sum_jq_j\le\delta$, anticoncentrating base\strut} & \parbox[t]{\dimexpr.42\textwidth-4\tabcolsep\relax}{\raggedright\strut Separation under \cref{conj:sparse} (\cref{app:sparse})\strut}\\
\bottomrule
\end{tabular}
\caption{\textbf{Known results on noisy commuting circuits and their
relation to $p_q$.} The input flips commute with the circuit, $[\hat U,X_j]=0$, and therefore coincide with the final-layer noise of Ref.~\cite{bms}.}
\label{tab:compat}
\end{table*}

\section{The sparse ensemble and the low-temperature separation}\label{app:sparse}

This section supports the conditional separation quoted in the main text
and supplements \cref{sec:whichcircuits,sec:sampling}.
We define a sparse random ensemble in which every qubit is visible and prove
that it anticoncentrates above a mean degree of $2\ln n$. We then prove that
at low temperature its occupations are learned from polynomially many samples,
while classical sampling is hard under one average-case conjecture.

\paragraph{The sparse family \texorpdfstring{$\Fsp(n,p)$}{F\_sp(n,p)}.}
We draw the edges of an Erd\H{o}s--R\'enyi graph $G(n,p)$, set $\theta_{jk}=\pm\pi/8$ on each edge with an independent uniform sign, and draw each $\varphi_j$ uniformly from $\{\pi/8,3\pi/8,5\pi/8,7\pi/8\}$.
By \cref{eq:cj} a qubit of degree $d_j$ has $|c_j|=2^{-(d_j+1)/2}$, so every
qubit is visible. For $p=\gamma\ln n/n$ the maximum degree is $O(\ln n)$
with high probability and $c_{\min}\ge n^{-O(\gamma)}$. The exponent
follows from the largest degree of the graph, which concentrates at
$\kappa\ln n$ with $\kappa$ the solution of
$\kappa\ln(\kappa/\gamma)-\kappa+\gamma=1$, so that
$c_{\min}\approx n^{-\kappa\ln2/2}$. At $\gamma=3$ this gives $\kappa=5.8$
and $c_{\min}\approx n^{-2.0}$, which we confirmed on sampled graphs with
$10^2$ to $10^5$ vertices (not shown in a figure).

The ensemble is also \emph{hiding}. Since $X^xH^{\otimes n}=H^{\otimes n}Z^x$
and $Z=-\ii e^{\ii\pi Z/2}$, the amplitude $\bra x\hat U\ket{\mathbf 0}$ equals
$\bra{\mathbf 0}\hat U'\ket{\mathbf 0}$ up to a phase, where $\hat U'$ is $\hat U$ with
$\varphi_j$ shifted by $\pi/2$ on the qubits with $x_j=1$. The set of
vertex phases is invariant under this shift modulo $\pi$. Hence $\hat U'$
has the law of $\hat U$, and the moments $\E_U\big[|\bra x\hat U\ket{\mathbf 0}|^{2k}\big]$ do
not depend on $x$.

\begin{figure*}[t]
  \centering
  \includegraphics[width=\textwidth]{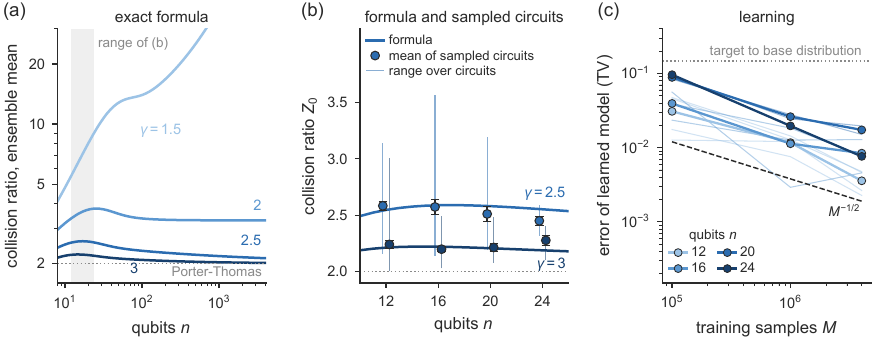}
  \caption{\textbf{The sparse family anticoncentrates while every qubit stays
  visible.} (a) Ensemble mean $\bar Z_0(n,p)$ of the collision ratio of
  $\Fsp(n,\gamma\ln n/n)$ from \cref{eq:fourth}, for four values of
  $\gamma$. Dotted line: Porter--Thomas value $2$. The shaded band marks the
  sizes of panel (b). (b) The same curves on a linear scale with circuits
  sampled from the ensemble and simulated exactly. Markers: mean over $6$ to
  $40$ circuits with its standard error. Thin lines: smallest and largest
  value. (c) Exact total variation distance between the learned model and
  the target against the number of training samples, for ten instances of
  $\Fsp(n,3\ln n/n)$ with $\sum_jq_j=0.5$ (thin curves) and their means at
  each $n$ (markers). Dashed line: slope $M^{-1/2}$. Dotted line: distance
  $0.147$ between the target and $p_0$.}
  \label{fig:sparse}
\end{figure*}

\paragraph{Anticoncentration.}
The random vertex phases make the fourth moment exactly computable. We
write $\bar Z_0(n,p)=\E_U[Z_0]$ for the mean of the collision ratio over the
ensemble, to distinguish it from the collision ratio $Z_0$ of a single
circuit and from the constant $\alpha$ that bounds $Z_0$ in
\cref{app:budget}. It is
\begin{equation}
  \begin{aligned}
  \bar Z_0(n,p)&=\E_{m\sim\mathrm{Bin}(n,1/2)}\big[g_p(m)\big],\\
  g_p(m)&=\sum_{k=0}^m\binom mk(1-p)^{k(m-k)}.
  \end{aligned}
  \label{eq:fourth}
\end{equation}
Here $\mathrm{Bin}(n,1/2)$ is the binomial distribution, the number of
heads in $n$ tosses of a fair coin. \Cref{eq:fourth} is the average over the
random graph of the expression that Ref.~\cite{crognaletti} derives for random two-local commuting circuits.
The formula reproduces exhaustive ensemble averages at $n=3,4$ to ten digits
and averages over sampled circuits up to $n=24$ [\cref{fig:sparse}(b)]. The
curves of \cref{fig:sparse}(a) are the formula itself. For every $p$ it gives $\bar Z_0\ge2-2^{-n}$, and for $p=\gamma\ln n/n$
\begin{equation}
  \bar Z_0(n,p)\to\begin{cases}2,&\gamma>2,\\2\sqrt e,&\gamma=2,\\\infty,&\gamma<2.\end{cases}
  \label{eq:threshold}
\end{equation}
Above mean degree $2\ln n$ the ensemble thus anticoncentrates on average,
with the Porter--Thomas value $2$. The hardness argument below needs this
in a second form, namely that a constant fraction of the output probabilities
is of the order $2^{-n}$. This follows from the Paley--Zygmund inequality,
which states that a non-negative random variable $X$ exceeds a fraction
$\lambda$ of its mean with a probability of at least
$(1-\lambda)^2\,\E[X]^2/\E[X^2]$. For $X=2^np_0(x)$, with $x$ uniform and
$p_0$ the output distribution of the drawn circuit, the mean is one and the
second moment is $\bar Z_0$, so that
$\Prob_{U,x}[p_0(x)\ge\lambda2^{-n}]\ge(1-\lambda)^2/(2+o(1))$ for
$0<\lambda<1$.

We derive the limits for $\gamma\ne2$ below. The value at $\gamma=2$ rests on
the leading term of $g_p(m)$. Only $k=O(1)$ and $m-k=O(1)$ contribute, with
$\binom mk(1-p)^{k(m-k)}\approx(m(1-p)^m)^k/k!$, so that
$\bar Z_0\approx2e^{w}$ with $w=\tfrac n2(1-\tfrac p2)^{n-1}$, the ensemble
mean of $\sum_jc_j^2$. The excess over the Porter--Thomas value is thus set
by the visibilities, and $\gamma=2$ is where $w\to\tfrac12$. At $n=8192$
the formula gives $\bar Z_0=3.296$ for $\gamma=2$ against $2\sqrt e=3.297$,
and $2.107$ for $\gamma=2.5$ equal to $2e^{w}$ to the digits shown.

\paragraph{Low temperature.}
At constant temperature, where every $q_j$ exceeds a constant, the
occupations act as bit-flip noise on the output, and a circuit with bounded
collision ratio is then simulated classically in polynomial
time~\cite{bms}. The sparse family can therefore be hard only at low
temperature, $\sum_jq_j\le\delta$ for a small constant $\delta$, which
corresponds to $\beta E_j\approx\ln(n/\delta)$. The hardness input is a
conjecture of the standard form.

\begin{conjecture}[Average-case hardness of $\Fsp$]\label{conj:sparse}
For every $\gamma>2$ there is a constant $a<1/12$ such that it is $\#\mathrm P$-hard to approximate $|\bra{\mathbf 0}\hat U\ket{\mathbf 0}|^2$ to relative error $1/4+o(1)$ for a fraction $a$ of the circuits $\hat U\sim\Fsp(n,\gamma\ln n/n)$.
\end{conjecture}

This is the analog of Conjecture~8 of Ref.~\cite{bms} and of the
Ising-model conjecture of Ref.~\cite{bms16}, and it is not implied by them.
The ensemble of Ref.~\cite{bms} draws $\diag(1,1,1,\ii^k)$ with $k$ uniform
in $\{0,\dots,3\}$ and so contains Clifford CZ gates, which make almost all
of its qubits invisible by \cref{eq:evencut} (at $\gamma=4$ and $n=20$,
about $1\%$ have $c_j\neq0$). $\Fsp$ replaces them by
$\sqrt{\mathrm{CZ}}$-type gates and non-Clifford vertex phases. Worst-case
$\#\mathrm P$-hardness holds because the gate set is universal under
postselection~\cite{bjs}.

\paragraph{Separation between learning and sampling.}
We fix $\gamma>2$, draw $\hat U\sim\Fsp(n,\gamma\ln n/n)$, and consider spectra with $\sum_jq_j\le\delta$. The separation follows in three steps, which we derive at the end of this section.

(1) \emph{Learnability.} \Cref{eq:inversion} with $M$ samples returns
$\qt$ with $\TV(p_{\qt},p_q)\le\tau$ with probability at least $1-\delta'$
once
\begin{equation}
  M\ge\frac{2\ln(2n/\delta')}{\tau^{2}}\Big(\sum_j\frac1{2|c_j|}\Big)^2 .
  \label{eq:sepsamples}
\end{equation}
Since $\E_U\big[\sum_j1/|c_j|\big]\approx\sqrt2\,n^{1+0.414\gamma}$, this is
$M=\tilde O(n^{2+0.83\gamma}\tau^{-2})$ with high probability over $\hat U$.

(2) \emph{Transfer.} $\TV(p_q,p_0)\le\sum_jq_j\le\delta$, so a classical
sampler within a TVD $\tau'$ of $p_q$ is within
$\delta+\tau'$ of $p_0$.

(3) \emph{Hardness.} Under \cref{conj:sparse}, no classical
polynomial-time algorithm samples from $p_0$ to within $1/192$ in $\ell_1$
distance, which is twice the TVD, unless the
polynomial hierarchy collapses.

Together, under \cref{conj:sparse} and for $\delta<1/384$, the occupations
are learned from polynomially many samples, while no classical
polynomial-time algorithm samples from $p_q$ to within a total variation
distance of $1/384-\delta$.

Three qualifications belong to the statement. First, what is learned is the
low-temperature excitation spectrum, a perturbation of the fixed
distribution $p_0$ by at most $\delta$ in TVD,
and not the hard structure itself. Second, the polynomial is steep,
$n^{4.5}$ at $\gamma=3$, and the qubits of highest degree dominate it.
Third, the numerical illustration lies outside the range of the hardness
statement. \Cref{fig:sparse}(c) uses $\sum_jq_j=0.5$, a TVD of $0.147$ from
$p_0$, on ten instances with $n=12$ to $24$ and $\gamma=3$. There
$\sum_j1/|c_j|$ grows as $n^{2.20}$ against the predicted $n^{2.24}$, and
every instance has $Z_0\in[2.0,2.5]$. The TVD of the learned model at
$M=4\times10^6$ lies between $0.002$ and $0.02$, $20$ to $100$ times below
the certificate of \cref{eq:hoeffding,eq:tv}.

\subsection{Derivations}

\paragraph{Derivation of \cref{eq:fourth}.}
We write the amplitude as a sum over the configurations of $n$ classical
spins $s_j=\pm1$,
\begin{equation}
  \begin{aligned}
  \bra{\mathbf 0}\hat U\ket{\mathbf 0}&=2^{-n}\sum_{s}e^{\ii\Phi(s)},\\
  \Phi(s)&=\sum_{(a,b)\in E}\theta_{ab}s_as_b+\sum_j\varphi_js_j .
  \end{aligned}
\end{equation}
Its fourth power contains four copies $s^1,\dots,s^4$ of the spins, two
from the amplitude and two from its complex conjugate,
\begin{equation}
  |\bra{\mathbf 0}\hat U\ket{\mathbf 0}|^4=2^{-4n}\sum_{s^1,\dots,s^4}
  e^{\ii[\Phi(s^1)-\Phi(s^2)+\Phi(s^3)-\Phi(s^4)]} .
\end{equation}
The angles are independent, so we average this expression vertex by vertex
and pair by pair.

\emph{Vertices.} The phase of vertex $j$ enters as
$e^{\ii\varphi_j\tau_j}$ with $\tau_j=s^1_j-s^2_j+s^3_j-s^4_j$. The average
over the four values of $\varphi_j$ is one if $\tau_j=0$ and zero
otherwise. Six of the sixteen configurations of a vertex have $\tau_j=0$.
In two of them the four copies agree, $s^1_j=s^2_j=s^3_j=s^4_j$, and we
call the vertex \emph{aligned}. In the other four, $s^3_j=-s^1_j$ and
$s^4_j=-s^2_j$, and we call the vertex \emph{mixed}, with the two free
signs $u_j=s^1_j$ and $v_j=s^2_j$.

\emph{Pairs.} A pair $(a,b)$ is an edge with probability $p$, and its
angle is then $\pm\pi/8$ with equal probability. It enters as
$e^{\ii\theta_{ab}\sigma_{ab}}$ with
$\sigma_{ab}=s^1_as^1_b-s^2_as^2_b+s^3_as^3_b-s^4_as^4_b$, and its average is
\begin{equation}
  1-p+p\cos(\pi\sigma_{ab}/8) .
\end{equation}
If $a$ or $b$ is aligned, then $\sigma_{ab}=0$ and the factor is one. If
both are mixed, $\sigma_{ab}=2(u_au_b-v_av_b)$. With $w_j=u_jv_j$ this is
zero for $w_a=w_b$ and $\pm4$ for $w_a\ne w_b$, and the factor is one in
the first case and $1-p$ in the second.

\emph{Counting.} Let $m$ of the $n$ vertices be mixed, which happens for
$\binom nm$ choices. The aligned vertices contribute $2^{n-m}$
configurations. The mixed vertices contribute $2^m$ choices of the signs
$u_j$ and a sum over the signs $w_j$, in which every pair with
$w_a\ne w_b$ gives a factor $1-p$. A configuration with $k$ negative signs
$w_j$ has $k(m-k)$ such pairs, so the sum is $g_p(m)$ of \cref{eq:fourth}.
Together,
\begin{equation}
  \E_U\big[|\bra{\mathbf 0}\hat U\ket{\mathbf 0}|^4\big]
  =2^{-3n}\sum_{m=0}^n\binom nm\,g_p(m) .
\end{equation}
By hiding, every output string has the same fourth moment, so
$\E_U[Z_0]=2^{2n}\,\E_U[|\bra{\mathbf 0}\hat U\ket{\mathbf 0}|^4]
=2^{-n}\sum_m\binom nmg_p(m)$, which is \cref{eq:fourth}.

\paragraph{Derivation of \cref{eq:threshold} for $\gamma\ne2$.}
\emph{Lower bounds.} The terms $k=0$ and $k=m$ of $g_p(m)$ equal one, so
$g_p(m)\ge2$ for $m\ge1$ and $\bar Z_0\ge2-2^{-n}$. For $\gamma<2$ we
keep the term $k=1$ only,
\begin{equation}
  \bar Z_0\ge\E_m\big[m(1-p)^{m-1}\big]=\frac n2\Big(1-\frac p2\Big)^{n-1}
  \approx\frac12\,n^{1-\gamma/2} ,
\end{equation}
which diverges.

\emph{Bound on $g_p(m)$ for $\gamma>2$.} We fix $\eps\in(0,1-2/\gamma)$.
The terms of $g_p(m)$ are symmetric under $k\leftrightarrow m-k$, so
$g_p(m)\le2\sum_{k\le m/2}\binom mk(1-p)^{k(m-k)}$, and we split this sum
at $k=\eps m$. For $k\le\eps m$ we use $m-k\ge(1-\eps)m$ and
$\binom mk\le m^k/k!$, and this part is at most $e^{a_m}$ with
$a_m=m(1-p)^{(1-\eps)m}$. For $\eps m<k\le m/2$ we use
$k(m-k)\ge\eps m^2/2$ and the fact that the binomial coefficients sum to at
most $2^m$, and this part is at most $b_m=2^me^{-p\eps m^2/2}$. The term
$k=0$ equals one, so
\begin{equation}
  g_p(m)-2\le2\,(e^{a_m}-1)+2\,b_m .
  \label{eq:gbound}
\end{equation}
The first bound with $\eps=\tfrac12$ covers the whole sum and gives the
cruder estimate $g_p(m)\le2\exp[m(1-p)^{m/2}]$ for every $m$. Its exponent
is at most $\max_xx\,n^{-\gamma x/(2n)}=2n/(e\gamma\ln n)$, which grows
more slowly than $n$.

\emph{Average over $m$.} The binomial variable $m$ concentrates at $n/2$,
and we treat four ranges. (i) For $|m-n/2|\le n^{3/4}$ both terms of
\cref{eq:gbound} vanish uniformly, because
$a_m\le\tfrac n2\,n^{-(1-\eps)\gamma/2}(1+o(1))$ with $(1-\eps)\gamma>2$
and $b_m\le\exp[m(\ln2-\eps\gamma\ln n/8)]$. (ii) For $m<n/4$ we use the
cruder estimate. Its exponent grows more slowly than $n$, while
$\Prob[m<n/4]\le2^{-0.189n}$, so the contribution vanishes. (iii) For
$n/4\le m<n/2-n^{3/4}$ we have $a_m\le\sqrt n/2$ and $b_m=o(1)$, while
$\Prob[m<n/2-n^{3/4}]\le e^{-2\sqrt n}$, so this range contributes $o(1)$.
(iv) For $m>n/2+n^{3/4}$ both $a_m$ and $b_m$ are smaller than in range
(i). Hence $\bar Z_0\le2+o(1)$.

\paragraph{Derivation of the three steps.}
(1) \Cref{eq:hoeffding} bounds every $|\qt_j-q_j|$ by
$\sqrt{2\ln(2n/\delta')/M}/(2|c_j|)$, and the upper bound of \cref{eq:tv}
sums these errors. The degree of a vertex is binomial,
$d\sim\mathrm{Bin}(n-1,p)$, for which
$\E[2^{d/2}]=(1+p(\sqrt2-1))^{n-1}$. Hence
$\E_U\big[\sum_j2^{(d_j+1)/2}\big]\approx\sqrt2\,n^{1+0.414\gamma}$, and Markov's
inequality gives the statement with high probability. (2) is the upper
bound of \cref{eq:tv} with $q^\star=0$. (3) follows
Refs.~\cite{bms16,bms}. A sampler with $\ell_1$ error $1/192$, combined
with approximate counting in $\mathrm{FBPP}^{\mathrm{NP}}$, estimates
$p_0(x)$ to within $2^{-n}/8$, up to a relative error $o(1)$, for all but a
fraction $1/24$ of the strings $x$. By the Paley--Zygmund inequality with
$\lambda=\tfrac12$, $p_0(x)\ge2^{-n}/2$ with probability at least $1/8-o(1)$
over $\hat U$ and $x$, and the estimate then has relative error
$1/4+o(1)$. Hiding maps the pair $(\hat U,x)$ to a circuit with the law of
the ensemble and the string $\mathbf 0$. The algorithm thus succeeds on a fraction
$1/12-o(1)$ of the circuits, which contradicts \cref{conj:sparse} unless
the polynomial hierarchy collapses.

\section{Flag qubits for thermal states that are hard to sample}\label{app:encoded}

This section supports the statement of the main text that flag qubits
reopen the route to hardness at constant temperature for the thermal states
of Ref.~\cite{rw}. Those states are built from circuits with Clifford
entanglers, for which no single-qubit average depends on the spectrum
(\cref{app:clifford}). We show that the flag qubits which Ref.~\cite{rw}
adds to protect the hardness of sampling also carry the spectrum, at
visibility one, so the occupations of all qubits and flags follow from
samples in closed form.
We treat this scenario as an extension of the method. The hardness of
sampling is the result of Ref.~\cite{rw}, and we state its assumptions
below.

\subsection{Model with flags}
Let $\hat U_L=H^{\otimes n_L}D_LH^{\otimes n_L}$ be a logical circuit on
$n_L$ qubits. Each logical qubit $a$ receives a block $B_a$ of $b$ physical
qubits, the qubit itself and $b-1$ flags, such that $n=bn_L$. Let $F$ be
the layer of CNOT gates from each qubit to its flags. The circuit
of~\cite{rw} is $C=(\hat U_L\otimes I)F$, and the model is the thermal
state $\hat\varrho=Ce^{-\beta\hat H_0}C^\dagger/\mathcal{Z}$ of the dressed
Hamiltonian $C\hat H_0C^\dagger$, with $\hat H_0=\sum_jE_j\hat n_j$ on all
$n$ qubits. Its parameters are the $n$ occupations $q_j$, one for every
qubit and every flag. Ref.~\cite{rw} considers equal energies, and we
allow them to differ.

\begin{figure*}[t]
  \centering
  \includegraphics{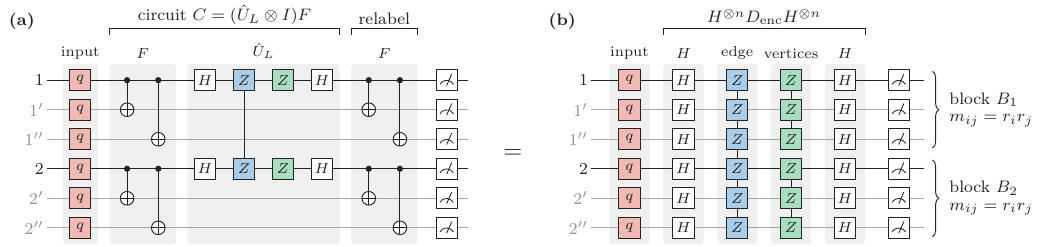}
  \caption{\textbf{Flag qubits.} Two logical qubits (black wires), each
  with two flags (gray wires). A red box prepares its qubit in $\ket1$ with
  probability $q_j$. (a) The construction of~\cite{rw}: a layer $F$ of CNOT
  gates copies each qubit onto its flags, and the logical circuit
  $\hat U_L$ acts on the black wires. The second $F$ relabels the measured
  bits. (b) The same circuit in the form of \cref{eq:fanout}. The edge
  rotation (blue) acts on six qubits and each vertex rotation (green) on
  three. Connected boxes are one rotation. The parity of any two qubits of
  a block is a check.}
  \label{fig:flagcircuit}
\end{figure*}

The same state has the form of \cref{eq:U} with phases of higher weight.
Substituting $Z_a\to\prod_{j\in B_a}Z_j$ in $D_L$ gives a diagonal
$D_{\mathrm{enc}}$ with~\cite{bms}
\begin{equation}
  H^{\otimes n}D_{\mathrm{enc}}H^{\otimes n}=F\,\big(\hat U_L\otimes I\big)\,F ,
  \label{eq:fanout}
\end{equation}
as shown in \cref{fig:flagcircuit}(a) and (b) for two logical qubits. The
final $F$ acts on measured bits and only relabels the outcomes. We use the
left-hand form, in which \cref{eq:xorconv} holds as it stands. The output
is a logical sample repeated on every qubit of its block, with each of the
$n$ bits flipped independently with probability $q_j$.

\subsection{Check parities}
\Cref{eq:xorconv,eq:factor} hold for any diagonal $D$. We write
$D=e^{\ii f(z)}$ with a sum $f$ of products of the signs $z_j=\pm1$, and
call a set $S$ of qubits a \emph{check} if reversing the signs on $S$
changes $f$ by a multiple of $2\pi$ for every $z$. The checks form a linear
space over $\mathbb F_2$.

A check has the coefficient $c_S=1$, and no other set does. To see this,
let $z^S$ denote $z$ with the signs on $S$ reversed. Since
$H^{\otimes n}Z_SH^{\otimes n}=X_S$, we have
$c_S=\bra{\mathbf 0}\hat U^\dagger Z_S\hat U\ket{\mathbf 0}=2^{-n}\sum_ze^{\ii[f(z)-f(z^S)]}$.
An average of unit complex numbers equals one only if each of them does.
The output of the all-zero input therefore has even parity on a check with
certainty, and by \cref{eq:factor}
\begin{equation}
  m_S=\prod_{j\in S}r_j\qquad\text{for a check $S$ and any occupations.}
  \label{eq:checkparity}
\end{equation}

A single qubit is a check only if it is idle, but in $D_{\mathrm{enc}}$
every pair of qubits in one block is a check, whatever the logical circuit.
In the form $C$ of~\cite{rw} these parities are the flag bits and their
pairwise sums.

\subsection{Learning the spectrum}\label{sec:flaglearn}
For three qubits $i,j,k$ of one block, \cref{eq:checkparity} gives
$m_{ij}=r_ir_j$ and hence
\begin{equation}
  r_i^2=\frac{m_{ij}\,m_{ik}}{m_{jk}},\qquad
  \qt_i=\frac12\Big(1-\sqrt{\frac{\mt_{ij}\,\mt_{ik}}{\mt_{jk}}}\Big).
  \label{eq:pairformula}
\end{equation}
This replaces \cref{eq:inversion}. It contains no coefficient of the
circuit, and the parities it divides by are of order one. With two qubits
per block the data give only the product $r_ir_j$, that is, one occupation
per pair.

Learning and sampling now concern the same thermal state. Let $b\ge3$, let
all occupations satisfy $q_j\le q_{\max}<1/2$, and write
$r_{\min}=1-2q_{\max}$.

\emph{Learning.} For $\eps\le1/4$, the estimate of \cref{eq:pairformula}
from $M$ samples of $p_q$ satisfies $|\qt_j-q_j|\le\eps$ for every qubit
with probability at least $1-\delta$ once
\begin{equation}
  M\ge8\,r_{\min}^{-4}\eps^{-2}\ln(nb/\delta) ,
  \label{eq:flagsamples}
\end{equation}
and by \cref{eq:tv} the learned model then obeys
$\TV(p_{\qt},p_q)\le n\eps$. The reason is that each pair parity is an
average of $M$ signs. By Hoeffding's inequality and a union bound over at
most $nb/2$ pairs, all of them are within $\eta=\eps r_{\min}^2/2$ of their
means with probability at least $1-\delta$. Since $m_{ij}\ge r_{\min}^2$, each has a
relative error $u\le\eps/2\le1/8$. Then $\rh_i^2/r_i^2$ lies between
$(1-u)^2/(1+u)\ge1-3u$ and $(1+u)^2/(1-u)\le1+4u$, the square root changes
$r_i$ by at most $4u$, and $|\qt_i-q_i|\le2u\le\eps$.

\emph{Sampling.} Suppose that no efficient classical algorithm samples the
output of $\hat U_L$ to $\ell_1$ distance $\eps_0$. Then none samples $p_q$
to $\ell_1$ distance $\eps_0-2n_L[4q_{\max}(1-q_{\max})]^{b/2}$. To see
this, we take a majority vote in each block of a sample of $p_q$. A block
is decoded wrongly only if at least $b/2$ of its bits are flipped. The
number of flips is dominated by a binomial variable with rate $q_{\max}$,
and the Chernoff bound gives a probability of at most
$[4q_{\max}(1-q_{\max})]^{b/2}$, as in~\cite{rw} for equal occupations. The
decoded sample therefore equals a sample of $\hat U_L$ except with
probability $n_L[4q_{\max}(1-q_{\max})]^{b/2}$. Decoding is classical and
efficient and does not increase the $\ell_1$ distance, so a sampler for
$p_q$ would give one for $\hat U_L$.

The sampling statement is the argument of~\cite{bms,rw}, extended to unequal occupations,
and it is conditional on a logical circuit that is hard to sample.
Reference~\cite{rw} takes the constant-depth circuits on a square lattice
of~\cite{hangleiterac}, for which $\eps_0=1/192$ holds under the
average-case hardness of a family of partition functions and the
non-collapse of the polynomial hierarchy. With $b=O(\log n_L)$ the
correction is below any constant, and sampling the thermal state
is hard at any constant $q_{\max}<1/2$ under the same two assumptions. We
add no hardness result of our own.

Both statements concern the same distribution $p_q$ of all physical bits,
including the flags, and the decoding appears only in the argument. A quantum
device that prepares input bits with the learned occupations and runs $C$
generates new samples of the thermal state, and the sampling statement applies to the learned model as well. Without the flags these states cannot be learned from local statistics, because the circuits
of~\cite{hangleiterac} entangle neighbors with CZ gates and
\cref{eq:evencut} applies.

\subsection{Numerical example}
We tested the learning on the gate content of the lattice family
of~\cite{hangleiterac}: a square lattice with the entangling angle $\pi/4$
on every edge and vertex phases $-k\pi/8$ with $k$ drawn uniformly from
$\{0,1,2,3\}$, without the fixed boundary qubits of that work. Logical
lattices of $3\times3$, $4\times4$, and $4\times5$ qubits carry two flags
per qubit, which gives up to $60$ physical qubits. Samples are drawn
exactly, as logical samples repeated on each block with independent flips.
These sizes test the estimator and are trivial to sample.

In the logical circuits every single-qubit coefficient vanishes, and on
the two larger lattices so do all $696$ and $1350$ parities of up to three
qubits, while the collision ratio lies between $1.5$ and $1.9$. The flag
parities nevertheless return every occupation (\cref{tab:flaglearn}), with
a median error of $0.0014$ to $0.0019$ from $10^4$ samples. On $60$ qubits
with occupations up to $0.2$ the upper bound $\sum_j|\qt_j-q_j|$ of
\cref{eq:tv} is $0.20$ at $10^4$ and $0.07$ at $10^5$ samples.
\begin{table}[t]
\caption{Occupations learned from flag parities, \cref{eq:pairformula}, on
square lattices with Clifford entanglers and two flags per qubit. Median
and largest absolute error over all qubits, three circuits per size.}
\label{tab:flaglearn}
\begin{ruledtabular}
\begin{tabular}{ccccc}
qubits & $q_j$ & samples & median & largest\\
\hline
$27$ & $0.02$--$0.10$ & $10^4$ & $0.0019$ & $0.006$\\
$48$ & $0.02$--$0.10$ & $10^4$ & $0.0019$ & $0.007$\\
$60$ & $0.02$--$0.10$ & $10^4$ & $0.0014$ & $0.008$\\
$60$ & $0.02$--$0.10$ & $10^5$ & $0.0004$ & $0.002$\\
$60$ & $0.05$--$0.20$ & $10^4$ & $0.0027$ & $0.016$\\
$60$ & $0.05$--$0.20$ & $10^5$ & $0.0012$ & $0.004$\\
\end{tabular}
\end{ruledtabular}
\end{table}

Blocks of four qubits also test the assumption of independent flips, which
requires $m_{ij}m_{kl}=m_{ik}m_{jl}$ within a block. At $10^5$ samples the
statistic $\mt_{ij}\mt_{kl}-\mt_{ik}\mt_{jl}$ averages to zero within its error
for independent flips, and to $0.007$, more than ten standard errors, when
two qubits of each block flip together with probability $0.003$. We
verified \cref{eq:fanout,eq:checkparity,eq:pairformula} to machine precision
on $50$ exact circuits of $12$ to $20$ qubits.

\subsection{Error detection and lattice layout}\label{sec:flagbonus}
The same parities also allow error detection, which the learning above
does not use. Detection changes the generated distribution, since the kept
samples follow the logical circuit at a lower temperature.
Keeping only the samples that satisfy every
check leaves one residual occupation per block,
\begin{equation}
  q^{\mathrm{eff}}_a=\frac{\prod_{j\in B_a}q_j}{\prod_{j\in B_a}q_j+\prod_{j\in B_a}(1-q_j)} ,
  \label{eq:qeff}
\end{equation}
where the denominator is the probability that the block is kept. At
$q=0.05$ two qubits per block lower the occupation to $0.003$ and three to
$1.5\times10^{-4}$. This restores the cost of the classical samplers that
exploit noise. For $58$ logical circuits of $8$ to $20$ qubits on random
$4$-regular graphs, the logarithm of the number of Fourier coefficients that a truncation sampler needs (\cref{sec:sampling}) grows by $0.84$ bits per qubit at
$q=0.05$ and by $0.37$ at $q=0.10$ without flags, and by $0.97$ to $0.98$
for the kept samples, as for the circuit without noise. Detection discards samples, and with two qubits per block on $100$ physical qubits the kept fraction is
$13\%$, $0.7\%$, and $0.005\%$ at $q=0.02$, $0.05$, and $0.10$, so
detection is a tool for present sizes, while the majority vote of
\cref{sec:flaglearn} keeps every sample.

With two qubits per block on a square lattice all gates act on neighbors,
since a logical $ZZ$ gate between adjacent pairs is a four-body phase. On
$40$ such lattices of $18$ and $20$ physical qubits the occupation of
every pair is learned to about $0.001$ from $10^4$ samples at every
logical angle from $\pi/8$ to $\pi/4$.

The checks detect flips at the input and at the readout but not the
errors of the gates, and the flags add gates. In a Pauli-error simulation
of a logical brick lattice of $50$ pairs on $10\times10$ qubits, with
depolarizing rates scaled to the flip rate measured in \cref{sec:designed},
the checks lower the fraction of samples with a readout flip from $38\%$
to $0.5\%$, while the fraction with a flip from a two-qubit gate error
rises from $24\%$ to $29\%$. On a device, detection therefore pays off
only if the gate errors are well below the thermal
occupations~\cite{rwl}.

\section{Molecular register: populations and couplings from projective bitstrings}\label{sec:molecular}
This section supports the statement of the main text that simulations
recover the polarizations and couplings of up to $60$ spins. We simulate
site-resolved projective readouts of a register of nuclear spins at several
evolution times, fit the polarizations and the couplings to the single-spin
averages, and validate the fit at withheld times. \Cref{sec:applications}
discusses the physical systems that supply such data.

\subsection{Sequence and fit}
The spins sit on a graph $G=(V,E)$ with the secular Hamiltonian
$\hat H=\sum_j\omega_jZ_j+\sum_{(j,k)\in E}g_{jk}Z_jZ_k$. A $\pi/2$ pulse,
free evolution for a time $t$ with a refocusing $\pi$ pulse at $t/2$ that
cancels the offsets $\omega_j$, and a second $\pi/2$ pulse implement
\begin{equation}
  \hat U(t)=H^{\otimes n}\,e^{-\ii t\sum_{(j,k)\in E}g_{jk}Z_jZ_k}\,H^{\otimes n},
  \label{eq:molseq}
\end{equation}
the circuit of \cref{eq:U} with edge angles $\theta_{jk}=-g_{jk}t$ and no
vertex phases; the sign of the angles does not change the output probabilities. The initial state is the product
$\bigotimes_j\tfrac12(I+r_jZ_j)$, and \cref{eq:factor} holds at each time,
\begin{equation}
  m_j(t)=r_j\prod_{k\sim j}\cos(2g_{jk}t),\quad
  \frac{m_{jk}(t)}{m_j(t)m_k(t)}=\frac1{\cos^2(2g_{jk}t)} ,
  \label{eq:molfactor}
\end{equation}
where $m_{jk}$ is the pair average and the second relation holds on the
edges of a triangle-free graph by \cref{eq:edgeratio}. The polarization sets
the amplitude of each single-spin curve, and the couplings set its
modulation.

From $M_\ell$ samples at each of $L$ times $t_\ell$ we form the empirical
averages $\mt_j(t_\ell)$ and minimize
\begin{equation}
  \mathcal L(r,g)=\sum_{\ell=1}^{L}M_\ell\sum_{j=1}^{n}
  \big[\mt_j(t_\ell)-r_j\,c_j(t_\ell;g)\big]^2 ,
  \label{eq:molloss}
\end{equation}
with $c_j(t;g)=\prod_{k\sim j}\cos(2g_{jk}t)$. The polarizations enter
linearly and are eliminated in closed form, which leaves a problem in the
$|E|$ couplings.
The weight $M_\ell$ is the inverse of the sampling variance of an average,
so each term of $\mathcal L$ is a squared deviation in units of its
statistical error. At the true parameters the loss is therefore close to
one per data point, and a much larger value signals a wrong minimum.
The loss has many minima in $g$, and we refine
several starting points with L-BFGS-B. On a tree, one start determines the
couplings from the leaves inward, each by a one-dimensional grid fit of one
spin's curve with the known cosine factors divided out. A second start
reads each edge from the pair ratio of \cref{eq:molfactor}, and random
starts are added until the loss per data point is close to one. The pair averages do
not enter the loss. The Jacobian of the predicted averages gives the
Cram\'er--Rao bounds, and a parametric bootstrap with $50$ refits gives
intervals.

From \cref{eq:molfactor} we read off what the data determine. At short times $c_j\to1$, so
the averages at a short time give the polarizations with a standard error
of $M_\ell^{-1/2}$, whether or not the couplings are known. The sensitivity
of $m_j$ to $g_{jk}$ is proportional to $r_j$, so a coupling is learned
through a polarized end, and edges with two weakly polarized ends cost the
most samples. A coupling is resolved only once its cosine has left the
quadratic regime, so the times should reach $t\approx\pi/(2g_{\min})$.

\subsection{Trees of $12$ and $60$ spins}
\paragraph{Setting.}
The registers are trees with a backbone of $n/2$ spins that each carry one
pendant spin, so that $|E|=n-1$. Only the products $g_{jk}t$ matter. We
draw the couplings uniformly from $[0.25,1]\,g_0$, where $g_0$ is the
largest coupling allowed, and quote times as $g_0t$. The polarizations
repeat the values $(0.25,0.30,0.20,0.28,0.05,0.03)$ along the backbone and
$(0.22,0.04,0.06,0.02,0.05,0.03)$ along the pendants, multiplied by a scale
of $1$, $0.3$ or $0.1$. We record ten times between $g_0t=0.11$ and $4.5$. At the longest,
$2g_{jk}t=\pi$ for a coupling of $0.35g_0$. Three further times,
$g_0t=0.68$, $1.9$ and $3.8$, enter no fit. The total number of samples
$M\in\{10^5,10^6,10^7\}$ is split equally over the ten times, or with half
of the samples at the shortest time. At $n=12$ we draw three registers for
each setting and compare full distributions. At $n=60$ we use one register
at scale $0.3$ with half of the samples at the shortest time, draw the
samples with an exact sampler for trees, and compare exact marginals of
three blocks of six spins.
\begin{figure}[t]
  \centering
  \includegraphics[width=\columnwidth]{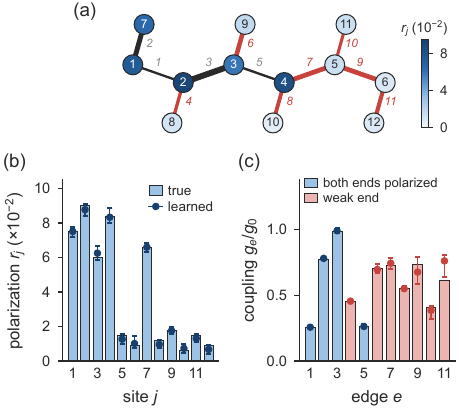}
  \caption{\textbf{A tree of twelve spins} at scale $0.3$ and $10^6$
  samples. (a) The register. Colors: true polarizations. The width of a
  bond grows with its coupling. Red: edges with an end polarized below
  $0.02$. Italic numbers label the edges. (b) True polarizations (bars) and
  recovered values with $95\%$ bootstrap intervals (markers). (c) True
  couplings (bars) and recovered values (markers), colored as in (a).}
  \label{fig:molecular}
\end{figure}
\paragraph{Twelve spins.}
\Cref{fig:molecular} shows one register at scale $0.3$ and $M=10^6$. All
twelve polarizations are recovered to within $0.003$
[\cref{fig:molecular}(b)], including seven between $0.006$ and $0.018$. The
couplings are within $g_0/24\approx0.04g_0$ except on two edges whose ends
are both weakly polarized [\cref{fig:molecular}(c)], and these carry
correspondingly wide intervals. Over the three registers, $91\%$ of the
couplings are within this tolerance and $97\%$ within three Cram\'er--Rao
errors. At scale $0.1$ this accuracy needs $10^7$ samples.

\begin{figure*}[t]
  \centering
  \includegraphics[width=\textwidth]{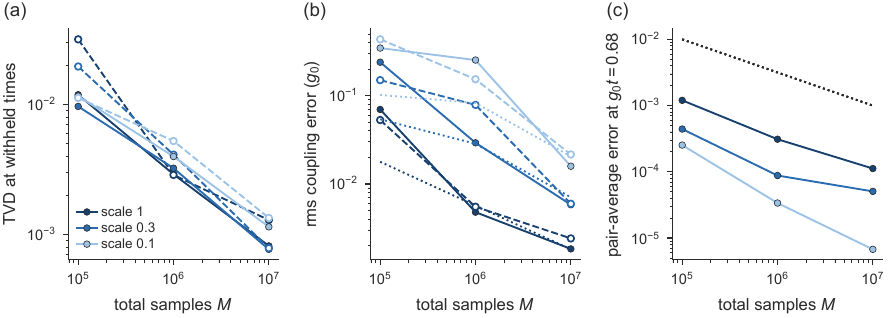}
  \caption{\textbf{Sample budget at twelve spins}, means over three
  registers. (a) Largest exact total variation distance between the fitted
  and the true distribution over the three withheld times, against the
  total number of samples, for three polarization scales. Solid: equal
  split over the times. Dashed, open markers: half of the samples at the
  shortest time. (b) Root-mean-square coupling error. Dotted:
  Cram\'er--Rao bound for the equal split at each scale, the smallest
  error that an unbiased fit can reach on average. At $10^5$ samples the
  errors lie above it because some fits end in a wrong minimum, and from
  $10^6$ samples they follow it within the scatter of three registers. (c) Error of the
  predicted pair averages at the withheld time $g_0t=0.68$ (equal split).
  Dotted: standard error of a direct measurement with the samples of one
  time, shown for comparison and not a bound.}
  \label{fig:molecular_shots}
\end{figure*}
\Cref{fig:molecular_shots} gives the dependence on the number of samples.
The error of the polarizations falls as $M^{-1/2}$ and is the same at every
scale, $0.0015$ in the root mean square at $M=10^6$. The coupling error
follows the Cram\'er--Rao bound once the budget resolves the slow edges
[\cref{fig:molecular_shots}(b)]. From $10^6$ samples and at scales $1$ and
$0.3$ the $95\%$ bootstrap intervals cover the truth in $83$ to $97\%$ of
the cases. Placing half of the samples at the shortest time improves the
polarizations slightly and costs accuracy in the couplings. At the withheld times the fitted distribution is within a total
variation distance (TVD) of $0.001$ to $0.004$ of the truth at scale $0.3$
and $M=10^6$, where the uniform distribution is at $0.026$ to $0.038$
[\cref{fig:molecular_shots}(a)]. At scale $0.1$ the truth is only $0.010$
from uniform, and at $10^5$ samples the fit is no closer than that. At
scales $1$ and $0.3$ a pair average at a withheld time is predicted $8$ to
$36$ times more accurately than a direct measurement with the samples of
one time would give [\cref{fig:molecular_shots}(c)].

\begin{figure*}[t]
  \centering
  \includegraphics[width=\textwidth]{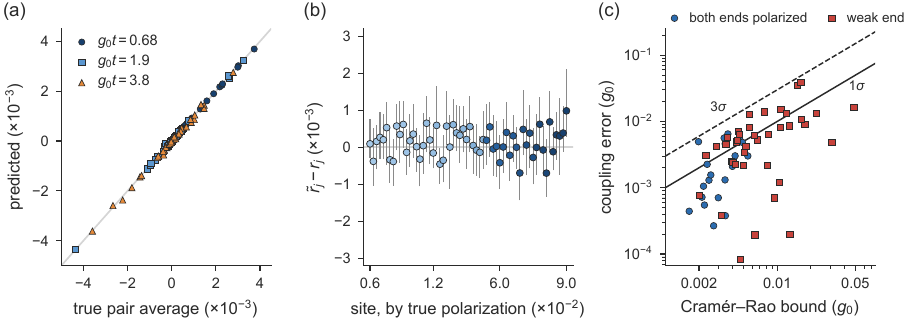}
  \caption{\textbf{Sixty spins} ($10^7$ samples). (a) Predicted against
  true pair averages of the $59$ edges at the three withheld times. (b) Error of the recovered
  polarizations with bootstrap intervals. The spins are ordered by their
  true polarization (darker: larger). (c) Coupling error of each edge
  against its Cram\'er--Rao bound. Solid line: error
  equal to the bound. Dashed line: three times the bound. Red: edges with an
  end polarized below $0.02$.}
  \label{fig:molecular_tree60}
\end{figure*}
\paragraph{Sixty spins.}
At $n=60$ and $M=10^7$ the same fit recovers all polarizations to within
$0.001$ [\cref{fig:molecular_tree60}(b)] and all $59$ couplings to within
$0.039g_0$, each inside three Cram\'er--Rao errors
[\cref{fig:molecular_tree60}(c)]. The $39$ edges with an end polarized below
$0.02$ have a median error of $0.005g_0$ against a median bound of
$0.006g_0$, and the $20$ other edges $0.002g_0$ against $0.003g_0$. The fit
predicts the pair averages at the withheld times
[\cref{fig:molecular_tree60}(a)], and the block marginals are within a TVD
of $0.0002$ to $0.002$ of the truth against $0.007$ to $0.035$ for uniform.
The fit takes $25$~s. At $10^6$ samples $80\%$ of the couplings are within
$g_0/24$.

The fitted model generates bitstrings at any evolution time by the circuit
of \cref{sec:deploy} with angles $g_{jk}t$. Trees are sampled exactly on a
classical computer, and other graphs fall under \cref{sec:sampling}. The
simulation is ideal, without decoherence, pulse errors or residual offsets.

\subsection{Registers with loops}\label{sec:loops}

The first relation of \cref{eq:molfactor} holds on any graph, but the start
from the leaves needs a tree. On a graph with loops, the curve of spin $j$
alone fixes the set of its couplings without their assignment to edges. We
find each set by a grid search with $r_j$ eliminated, assign the values to
the edges by minimizing the mismatch between the two ends of every edge,
and start the joint fit from this assignment. On a ring of four spins \cref{eq:molfactor} agrees with the enumerated distribution to $10^{-12}$, and the fit
recovers the couplings from exact averages to $10^{-4}g_0$.

\begin{figure}[b]
  \centering
  \includegraphics[width=\columnwidth]{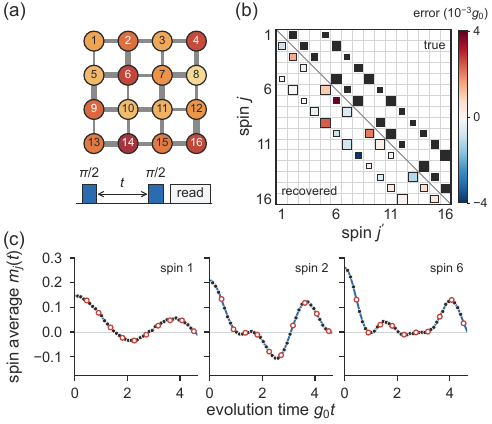}
  \caption{\textbf{Reading a spin register from bitstrings.} (a) A
  $4\times4$ register of nuclear spins and the pulse sequence. Line width
  shows the coupling and color the initial polarization of each spin.
  (b) Couplings between spins $j$ and $j'$. Upper triangle: true values,
  with the area of each square proportional to the coupling. Lower triangle:
  recovered values, colored by their error. (c) Single-spin averages
  $m_j(t)$ for a corner, an edge, and a bulk spin against $g_0t$. Filled
  markers: times used in the fit. Open markers: times withheld. Curves: fit.}
  \label{fig:register}
\end{figure}

\Cref{fig:register}(a) shows a $4\times4$ lattice with couplings drawn from
$[0.25,1]\,g_0$ and polarizations from $[0.05,0.30]$. We sample
$2.5\times10^5$ strings at each of $40$ times between $g_0t=0.11$ and
$4.5$, fit $30$ of them and withhold ten. The fit recovers all $24$
couplings to within $0.004g_0$ [\cref{fig:register}(b)] and all
polarizations to within $0.002$, with a loss of $0.9$ per data point,
and follows the single-spin curves through the withheld times
[\cref{fig:register}(c)]. From random starting points the same fit does not
converge on this lattice. This is one instance, and the assignment can
become ambiguous for nearly equal couplings and for weakly polarized spins.

\subsection{Unknown connectivity}\label{sec:sensing}
When the graph is known only up to a set of candidates, we apply one
known angle $\theta$ on all edges, fit the polarizations for each
candidate and select the graph of largest exact likelihood. On a branched
tree of eight spins with $31$ candidates and polarizations of magnitude $0.6$ to $0.8$, the true graph is
selected in $95\%$ of $20$ runs from $10^3$ samples at $\theta=\pi/8$ and
from $3\times10^3$ at $\pi/12$, the range of angles that
\cref{eq:pairsignal} favors. With a penalty on the number of parameters the
first number becomes $10^4$. For $|r_j|\le0.1$ the fit returns the
polarizations but does not select the graph within $10^5$ samples, since
the pair signal scales as $r_jr_k$. \Cref{sec:encode} repeats the selection
under processor noise.

\section{Processor runs: simulations and further data}\label{sm:hardware}
This section supplements \cref{sec:deploy}, whose notation, processors and
protocol it uses. It contains the test of compensated generation on a noisy
simulator, the rehearsal of the workflow on processor noise models, the thermometry data that the appendix cites without showing them, and the
routed runs that the appendix summarizes. \Cref{tab:runs} lists the
processor runs that enter the paper.
\begin{table*}[t]
\caption{Processor (proc.) runs reported in this work. P: \texttt{ibm\_phoenix}.
C: \texttt{ibm\_chicago}. CZ: controlled-$Z$ gates of the compiled circuit.
Data: folder in \texttt{hardware\_runs/results/} of the
repository~\cite{repo}, given by its leading name. The quoted results are
without error mitigation.}
\label{tab:runs}
\centering\footnotesize
\begin{tabular}{@{}lrrlll@{}}
\toprule
Proc. & Qubits & CZ & \parbox[t]{.665\textwidth}{\raggedright\strut Run and result\strut} & Section & Data\\
\midrule
P & $102$ & $318$ & \parbox[t]{.665\textwidth}{\raggedright\strut Lattice of $159$ couplers, $\theta=\pi/16$. Target spectrum encoded and learned back: all $102$ occupations inside their intervals, rms error $0.004$\strut} & \ref{sec:device} & \texttt{batch9}\\
P, C & $16$--$36$ & $46$--$430$ & \parbox[t]{.665\textwidth}{\raggedright\strut Random regular graphs of degree three to five, routed with SWAP gates. The closed form holds: the device occupation grows with the compiled circuit, from $0.03$--$0.11$ at $16$ qubits to $0.19$--$0.24$ at $36$\strut} & \ref{sec:routed} & \texttt{batch11}--\texttt{25}\\
C & $100$ & $286$ & \parbox[t]{.665\textwidth}{\raggedright\strut Designed graph of $143$ couplers, disordered angles. Spectrum learned back: $98$ of $100$ inside their intervals\strut} & \ref{sec:designed} & \texttt{batch28}\\
C & $100$ & $286$ & \parbox[t]{.665\textwidth}{\raggedright\strut Same graph, $19$ evolution times through zeros and revivals: one occupation per qubit fits all times\strut} & \ref{sec:thermoruns} & \texttt{batch29}\\
C & $100$ & $286$ & \parbox[t]{.665\textwidth}{\raggedright\strut Prepared occupations up to $5/16$ read with gates on and with no gates: correlation $0.986$, no offset\strut} & \ref{sec:thermoruns} & \texttt{batch29}\\
C & $100$ & $306$ & \parbox[t]{.665\textwidth}{\raggedright\strut Graph T of $153$ couplers, two sweeps of a uniform angle: all qubits visible, $142$ couplings learned within $10\%$\strut} & \ref{sec:thermoruns} & \texttt{batch31}, TU\\
C & $100$ & $306$ & \parbox[t]{.665\textwidth}{\raggedright\strut Couplings between $0.024\pi$ and $0.158\pi$: learned values correlate at $0.976$ with the programmed ones\strut} & \ref{sec:thermoruns} & \texttt{batch31}, TH\\
C & $100$ & $306$ & \parbox[t]{.665\textwidth}{\raggedright\strut Prepared occupations $1/64$ to $3/64$ at $\theta=\pi/8$, $5\times10^5$ shots per qubit: resolved in the mean, $0.010$ per qubit\strut} & \ref{sec:thermoruns} & \texttt{batch31}, TU\\
\bottomrule
\end{tabular}
\end{table*}

\subsection{Compensation on a noisy simulator}
\begin{figure}[t]
  \centering
  \includegraphics[width=\columnwidth]{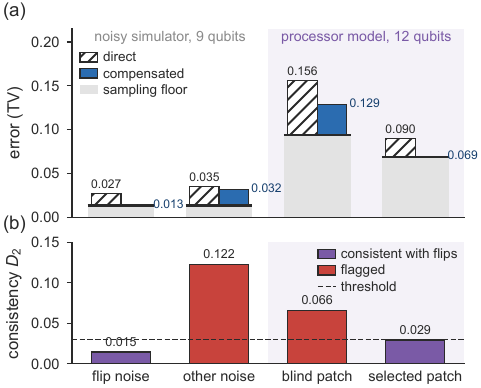}
  \caption{\textbf{Generation on a noisy device.} (a) Empirical total
  variation distance between the device output and the learned model for
  direct (hatched) and compensated (blue) generation. Gray: sampling floor
  at the given number of shots. Left: a $3\times3$ lattice on a noisy
  simulator with bit-flip noise and with other noise (two-qubit depolarizing
  noise and a miscalibrated $ZZ$ angle), $4\times10^5$ shots each. Right: a
  12-qubit heavy-hexagon patch on a processor noise model, chosen blindly
  ($5\times10^4$ shots) and by thermometry ($10^5$ shots). (b) The statistic
  $D_2$ of \cref{eq:d2} from the bare circuit in each setting. Dashed: $D_2=0.03$.}
  \label{fig:deployment}
\end{figure}

We tested the compensation of \cref{eq:compensate} on a $3\times3$ lattice, trained on $2\times10^5$
synthetic samples to an exact total variation distance (TVD) of $0.004$ and
deployed on a noisy simulator with $4\times10^5$ shots
[\cref{fig:deployment}, left]. We compare the empirical TVD between the device output
and the learned model with the sampling floor of $0.014$, the
distance of an exact model from its own samples. With preparation and
readout flips only, direct deployment gives $0.027$ and compensated
deployment $0.013$, at the floor [\cref{fig:deployment}(a)], and the
statistic $D_2$ of \cref{eq:d2} reads $0.015$ [\cref{fig:deployment}(b)].
With two-qubit depolarizing noise and a miscalibrated $ZZ$ angle, which
changes the visibilities, compensation barely helps ($0.035$ to $0.032$),
and $D_2=0.12$ flags the noise as not of bit-flip type.

\subsection{Noisy simulation at small scale}\label{sec:encode}
Before the processor runs we exercised the workflow on calibration-derived
noise models of three heavy-hexagon processors (the \texttt{FakeSherbrooke},
\texttt{FakeTorino} and \texttt{FakeFez} backends of the IBM runtime),
through the sampler primitive that a hardware session uses. The circuits act
on trees of native couplers, with $12$ qubits and $10^5$ shots per run on
the first two models and $16$ qubits and $5\times10^4$ shots on the third.

\emph{Choice of the patch.} A patch chosen blindly on the Sherbrooke model
contains a qubit with a flip rate of $0.26$. It pushes $D_2$ to $0.066$, and
compensated generation stays at a TVD of $0.129$ against a floor of $0.094$
[\cref{fig:deployment}, right]. One bare run on a 16-qubit region and the
exclusion of qubits with $q^{\mathrm{dev}}_j>0.08$ give a patch on which
compensated generation reaches the floor of $0.069$, with $D_2=0.029$ for the patch shown.
Repeating the selection gives other patches with $D_2$ between $0.03$ and
$0.06$, and in four of five repetitions the TVD is within $0.003$ of the
floor. The run of \cref{sec:device} selects its qubits in the same way.

\begin{figure*}[t]
  \centering
  \includegraphics[width=\textwidth]{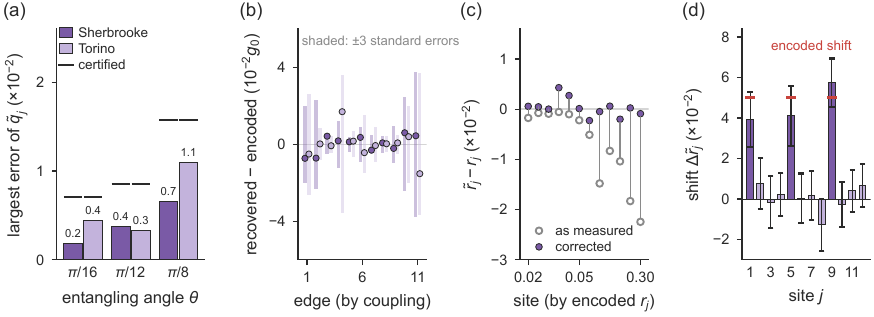}
  \caption{\textbf{Processor-model study} (12-qubit heavy-hexagon patch, $10^5$ shots
  per run; dark: Sherbrooke, light: Torino). (a) Largest error of the learned
  occupations at three angles. Black lines: largest half-width of the
  intervals of \cref{eq:hoeffding}. (b) Recovered minus encoded couplings of
  the encoded register, with the edges ordered from the smallest coupling to
  the largest. Shaded bars span three standard errors of the Cram\'er--Rao
  bound on either side of zero. (c) Polarization errors on Sherbrooke before
  (open) and after (filled) the thermometry correction, with the sites
  ordered by their encoded polarization. (d) Shifts between two preparations
  on Sherbrooke at $\theta=\pi/12$, with bootstrap intervals. Red lines mark
  the encoded shift of $0.05$ on sites $1$, $5$ and $9$ (dark bars).}
  \label{fig:hardware}
\end{figure*}
\emph{Spectrum.} We encode a target spectrum with $q^\star_j\in[0.08,0.16]$
by \cref{eq:compensate} and recover it with \cref{eq:inversion}. On the
Sherbrooke model the largest error of the twelve occupations is $0.002$ at
$\theta=\pi/16$, $0.004$ at $\pi/12$ and $0.007$ at $\pi/8$, against
half-widths of $0.007$, $0.009$ and $0.016$ [\cref{fig:hardware}(a)]. The
other two models also keep every occupation inside its interval. Held-out
correlators of a fresh run agree with the prediction: pairs to a
root-mean-square error of $0.004$ against a sampling error of $0.003$ on
the first model, and sets of two to six qubits within $0.7$ to $1.7$
standard errors on the third.

\emph{Register.} We run the protocol of \cref{sec:molecular} on the
12-qubit tree, with eleven couplings between $0.31g_0$ and $0.97g_0$ in the units of \cref{sec:molecular} and
polarizations between $0.02$ and $0.30$. The fit recovers every coupling to
within $0.008g_0$ on Sherbrooke and $0.017g_0$ on Torino
[\cref{fig:hardware}(b)]. The polarizations read from the device are low by
up to $0.022$, and division by the polarization of the bare circuit returns
them to within $0.004$ of the encoded values [\cref{fig:hardware}(c)]. A
shift of $0.05$ in the polarization of three qubits between two preparations
is recovered as $0.039$, $0.041$ and $0.058$ [\cref{fig:hardware}(d)]. The
bootstrap intervals exclude zero for these three qubits and for one qubit
that was not shifted. 
Among $23$ candidate geometries the encoded tree has the largest likelihood on both models, by a margin far above the sampling error.

\emph{Simulation against device.} The three noise models give mean device occupations of
$0.032$, $0.049$ and $0.017$ and keep every learned occupation inside its
interval. A $4\times4$ block of processor P is the device counterpart of
the 16-qubit simulation. Its mean device occupation is $0.016$, and all
$16$ learned occupations lie inside their intervals. On $100$ and $102$
qubits the device occupations are $0.017$ to $0.021$, inside the range
that the noise models span, and the closed form recovers the prescribed
spectrum as accurately as in simulation, with $98$ of $100$ and $102$ of
$102$ occupations inside their intervals. The noise models contain
no correlated errors and no drift. The processors add both at a small level,
with an excess of a few percent in correlators of five qubits and two
drifting qubits in $100$. In these runs the noisy simulation of a few tens of qubits predicted the occupations and the accuracy on a hundred.

\subsection{Thermometry runs: further data}\label{sm:thermo}
\begin{figure*}[t]
  \centering
  \includegraphics[width=\textwidth]{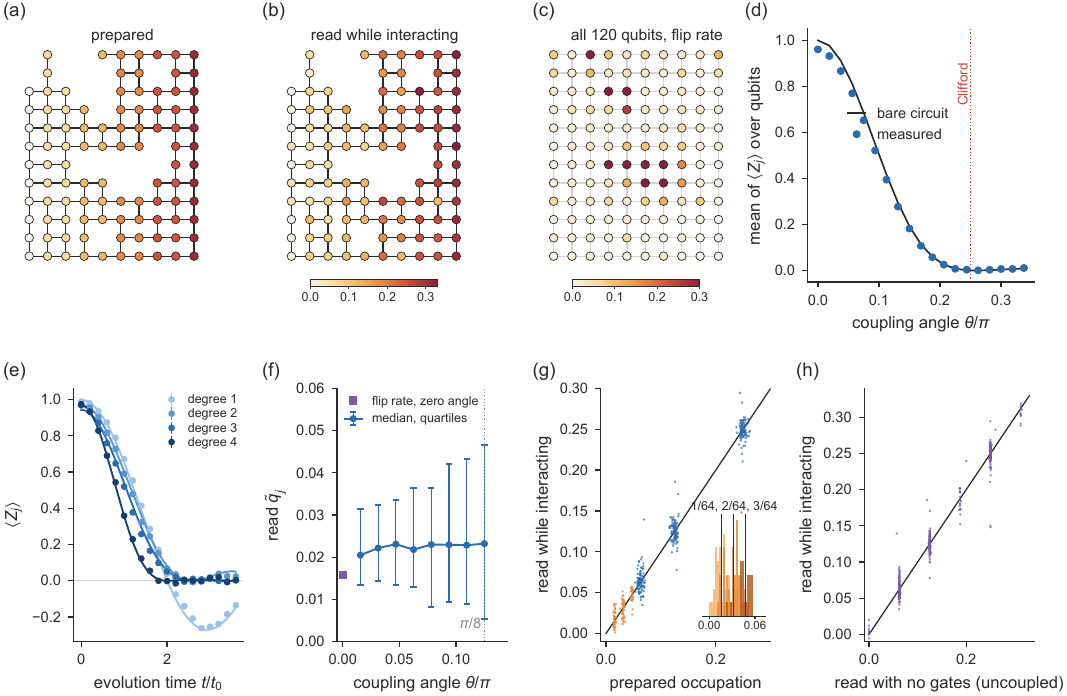}
  \caption{\textbf{Thermometry runs, further data.} Upper row: maps on the
  processor. (a) Occupations prepared on graph G [\cref{fig:rungraph}(a)]
  as a gradient across the processor. (b) The total occupations read in
  the same run with the gates on, which reproduce the gradient. (c) Flip
  rate at zero angle of all $120$ qubits with every coupler in use, from
  which the qubits of graph T [\cref{fig:thermo}(a)] are selected.
  (d) Average of $\langle Z_j\rangle$ over the qubits of graph
  T$_{\mathrm u}$ against the common angle. Curve: bare circuit without
  flips. (e) Single-qubit averages against the evolution time for four
  qubits of degree one to four on graph G. Curves: $c_j(t)(1-2\qt_j)$ with
  the programmed couplings. (f) Occupation read at each angle on graph
  T$_{\mathrm u}$, median and quartiles over the qubits: the reading does
  not depend on the angle. (g) Prepared occupation of each qubit as read
  with the gates on, against the value that was prepared. Points on the
  diagonal are read correctly. Blue: levels $1/16$, $1/8$ and $1/4$ on
  graph G. Orange: levels $1/64$, $2/64$ and $3/64$ on graph
  T$_{\mathrm u}$. Inset: histogram of the readings at these three low
  levels, with lines at the prepared values. (h) Occupation of each qubit
  of graph G read with the gates on, against the same prepared occupation
  read with no gates. Points on the diagonal show that the interactions do
  not change the reading.}
  \label{fig:thermoruns}
\end{figure*}
\Cref{fig:thermoruns} shows the data of the thermometry runs that
\cref{sec:thermoruns} cites. The graphs are T [\cref{fig:thermo}(a)] and G
[\cref{fig:rungraph}(a)]. A sweep has $19$ evolution times or angles with
$8192$ shots each, and a run with prepared occupations has $64$ input
strings with $4096$ shots each ($8192$ for the low occupations). The two
paragraphs below give the sweeps of a uniform angle and the measurements
on the designed graph in full.

\emph{Uniform angle.} On graph T$_{\mathrm u}$ (\cref{sec:thermoruns}) the occupation read at a single angle has a median of $0.021$ to $0.023$ at every angle from
$\pi/64$ to $\pi/8$ [\cref{fig:thermoruns}(f)]. One occupation per qubit
describes each of the two sweeps: the squared deviation per point, in units of the sampling variance, has a median of $1.5$ and $1.6$ over the qubits. Both sweeps pass the Clifford point $\theta=\pi/4$, where every average vanishes [\cref{fig:thermoruns}(d)]. Held-out sets of two to
five qubits exceed the prediction by $1\%$ to $5\%$.

\emph{Designed graph and reference without gates.} We repeated
the time sweep and the prepared occupations on graph G in a later session than the run of
\cref{sec:designed}. In the time sweep the largest angles pass
$\pi/4$ near $t=2t_0$, the single-qubit averages cross zero, and those of
the qubits of degree one return with opposite sign
[\cref{fig:thermoruns}(e)]. One occupation per qubit with the programmed
angles fits all times, with a median squared deviation of $1.9$ per point in the same units. The
occupations are $0.020$ on average, against a flip rate of $0.0195$ at zero
angle and of $0.0205$ in the earlier run. The poorest fits belong to qubits at
the ends of three couplers that the calibration table at the time of the run lists
with errors above $10\%$ or without an entry. For the four prepared
patterns [\cref{fig:thermoruns}(a),(b)] the root-mean-square error per
qubit is $0.013$ to $0.015$, and $90$ to $92$ total occupations lie inside
their intervals. The comparison with the same strings measured without gates is given in \cref{sec:thermoruns} [\cref{fig:thermoruns}(h)].

\subsection{Routed graphs on two lattice processors}\label{sec:routed}
The routed runs summarized in \cref{sec:deploy} use random regular graphs of degree three to five on $16$, $24$ and $36$ qubits, with disordered angles of random sign and
vertex phases $\pm\pi/16$, in compact regions of processors P and C. The runs are calibration sweeps at scale zero and
one with $8192$ shots per run. They compare the flip rate at scale zero
with the occupation that \cref{eq:inversion} returns at scale one, and the
two agree if errors act as flips of the output. The same comparison applies to
the runs at $\theta=0$ in \cref{sec:device}. The flip rate of $0.012$ found
there contains the gates, since the calibration table of that processor
gives $0.003$ for reading a zero as a one. Each model qubit is read out on
the physical qubit where the SWAP gates leave it, and runs with a single
input bit flipped confirm this assignment in every run.

A first design with a least visible qubit of $|c_j|=0.10$ failed on both
processors. The occupations from the closed form scattered between $-0.12$
and $0.17$, because at this visibility an error of $0.02$ in a single-qubit
average changes the occupation by $0.1$. All later designs keep
$|c_j|\ge0.2$ and use the symmetrized readout of \cref{sec:thermoruns}.

\begin{table*}[t]
\caption{Calibration sweeps on processor C with symmetrized readout. Each row
is one graph and one compiled circuit. Lattice: the graph of the processor
on the same $16$ qubits, without SWAP gates. $|c_j|_{\min}$: least visible
qubit. Gates: controlled-$Z$ gates. Layers: depth counted in two-qubit
gates. Flip rate: at scale zero, mean over qubits. Occupation: mean of
\cref{eq:inversion} at scale one. Correlators: least-squares ratio of
measured to predicted held-out correlators of three and of five qubits,
minus one.}
\label{tab:limits}
\begin{ruledtabular}
\begin{tabular}{lccccccccccc}
 & & & & & \multicolumn{4}{c}{Without mitigation} & \multicolumn{3}{c}{With mitigation} \\
Graph & $n$ & $|c_j|_{\min}$ & Gates & Layers & Flip rate & Occupation & 3 qubits & 5 qubits
 & Occupation & 3 qubits & 5 qubits \\
\hline
Lattice & $16$ & $0.3$ & $46$ & $26$ & $0.036$ & $0.035$ & $0\%$ & $+4\%$ & $-0.002$ & $-1\%$ & $-2\%$ \\
Degree 3 & $16$ & $0.3$ & $70$ & $22$ & $0.040$ & $0.026$ & $0\%$ & $+1\%$ & $-0.001$ & $-1\%$ & $-1\%$ \\
Degree 4 & $16$ & $0.3$ & $93$ & $24$ & $0.034$ & $0.039$ & $+3\%$ & $+11\%$ & $0.015$ & $+2\%$ & $+6\%$ \\
Degree 5 & $16$ & $0.3$ & $156$ & $60$ & $0.062$ & $0.053$ & $+2\%$ & $+1\%$ & $0.009$ & $+2\%$ & $+12\%$ \\
Degree 5 & $16$ & $0.3$ & $134$ & $80$ & $0.110$ & $0.107$ & $+6\%$ & $+22\%$ & $0.010$ & $+1\%$ & $+4\%$ \\
Degree 5 & $24$ & $0.3$ & $222$ & $62$ & $0.073$ & $0.081$ & $0\%$ & $+13\%$ & $0.000$ & $+2\%$ & $+14\%$ \\
Degree 5 & $36$ & $0.3$ & $430$ & $105$ & $0.184$ & $0.187$ & $+1\%$ & $-1\%$ & $0.048$ & $0\%$ & $-10\%$ \\
\end{tabular}
\end{ruledtabular}
\end{table*}
\emph{Limits of a routed circuit.} On processor C we varied the degree,
the visibility, the compiled circuit and the number of qubits in twelve
circuits, of which \cref{tab:limits} lists seven. The closed form holds on
all of them: the mean occupation and the mean flip rate differ by $0.025$
at most, and correlators of two and three qubits follow the product form to
within $6\%$. The error follows the compiled circuit and not the angles,
since three sets of angles on one circuit give flip rates within $0.008$ of
each other. Routing a graph of degree three or four adds no measurable error to
the lattice circuit, with flip rates of $0.034$ to $0.040$. Degree-five
circuits have $0.06$ to $0.11$ on $16$ and $24$ qubits and $0.18$ to $0.22$
on $36$. Two compilations of one graph differ by a factor of $1.8$, yet a
router that minimizes layers ($35$, $49$ and $86$ at the three sizes,
against $60$, $62$ and $105$) does not lower the flip rates, which are $0.059$, $0.071$ and $0.22$ against $0.062$, $0.073$ and $0.184$. Neither the gate count nor the depth alone predicts the
error, and we therefore judge each compilation by a calibration run. Mitigation
improves the five-qubit correlators of the deepest $16$-qubit circuit and
over-corrects single qubits at $24$ and $36$ qubits, where it returns
occupations between $-0.64$ and $0.54$.

\emph{Spectrum on a routed graph.} For the degree-five graph on $16$ qubits we ran
the full protocol of \cref{sec:device}, with targets between $0.15$ and
$0.25$. On the circuit of $60$ layers all $16$ learned occupations lie
within the interval of the realized targets, with a root-mean-square
deviation of $0.007$. On the circuit of $80$ layers two qubits have device
occupations above their targets and cannot be compensated, and $11$ of
$16$ lie within the interval.

\emph{Cost of routing.} \Cref{tab:limits} lists the mean device occupations of the routed circuits. At $36$ qubits the mean is $0.19$ and the median is $0.15$.


%
\section{Fitted classical samplers: distances at $24$ qubits}\label{sm:spoofers}
This section supplements \cref{sec:spoofing}. \Cref{tab:spoofers} gives the
numbers behind the test of \cref{sec:spoofscale}: the exact total variation
distance (TVD) between the model and each classical sampler at $24$ qubits,
for six graph families and three occupations. \Cref{fig:spoofers}(c) shows
only the best sampler at each occupation, and the table resolves which
sampler that is and how far the others are.

The statements of \cref{sec:spoofing} can be read off the table. At $q=0$
every sampler stays at a TVD of $0.21$ or more on every graph family. At
$q=0.1$ the network with twelve parents is within $0.04$ to $0.07$ of the
model. Going from eight to twelve parents at $q=0$ gains $0.07$ on the
lattice and $0.02$ on the graphs of degree twelve, such that added
resources return less at larger degree. On the sparse family at $q=0$
no sampler improves on independent bits.
\begin{table}[h!]
\centering\footnotesize
\begin{tabular}{@{}llccccc@{}}
\toprule
$q$ & Graph & Indep. & Fourier & \multicolumn{2}{c}{Network} & Mixture\\
 & & bits & degree 4 & $k=8$ & $k=12$ & \\\midrule
$0$ & lattice & 0.47 & 0.41 & 0.28 & 0.21 & 0.36\\
 & degree 3 & 0.47 & 0.40 & 0.32 & 0.26 & 0.36\\
 & degree 5 & 0.43 & 0.40 & 0.36 & 0.32 & 0.36\\
 & degree 8 & 0.42 & 0.40 & 0.36 & 0.34 & 0.36\\
 & degree 12 & 0.42 & 0.40 & 0.37 & 0.35 & 0.36\\
 & sparse & 0.37 & 0.37 & 0.37 & 0.37 & 0.37\\\midrule
$0.05$ & lattice & 0.30 & 0.23 & 0.13 & 0.09 & 0.19\\
 & degree 3 & 0.30 & 0.22 & 0.15 & 0.11 & 0.18\\
 & degree 5 & 0.25 & 0.20 & 0.17 & 0.14 & 0.16\\
 & degree 8 & 0.24 & 0.20 & 0.16 & 0.14 & 0.16\\
 & degree 12 & 0.22 & 0.18 & 0.16 & 0.14 & 0.15\\
 & sparse & 0.13 & 0.12 & 0.12 & 0.12 & 0.12\\\midrule
$0.1$ & lattice & 0.21 & 0.13 & 0.07 & 0.04 & 0.11\\
 & degree 3 & 0.21 & 0.12 & 0.08 & 0.06 & 0.10\\
 & degree 5 & 0.17 & 0.11 & 0.09 & 0.07 & 0.09\\
 & degree 8 & 0.16 & 0.10 & 0.09 & 0.07 & 0.08\\
 & degree 12 & 0.15 & 0.09 & 0.08 & 0.07 & 0.07\\
 & sparse & 0.06 & 0.04 & 0.04 & 0.04 & 0.04\\
\bottomrule
\end{tabular}
\caption{Exact TVD between the model and classical samplers at $24$ qubits
and a median visibility of $0.2$ (the sparse family keeps its own angles), median of three circuits. The mixture has
$1000$ components and the short fit. The long fit, run on selected circuits, lowers its entries by $0.01$ to $0.04$.}
\label{tab:spoofers}
\end{table}


%
\section{Code, data and checks}\label{app:checks}
The code, the data and the checks behind all results are in a public
repository~\cite{repo}. This section describes its content.

\emph{Package.} All numerical results are generated with the Python
package \texttt{iqpgibbs}. It contains the closed-form training, exact
enumeration, the exact methods of \cref{app:transfer}, the classical
samplers of \cref{sec:sampling,sec:spoofing}, the fits of
\cref{sec:molecular}, and backends for noisy simulators and processors.

\emph{Tests.} The folder \texttt{tests} holds the unit and regression
tests of the package. They compare the formulas with exact enumeration of
the full distribution on small circuits: the coefficients $c_S$
(\cref{app:moments}), the rule for Clifford circuits (\cref{eq:evencut}),
the reduction to the all-zero input (\cref{eq:xorconv}), the bounds of
\cref{eq:tv,eq:budget2app}, the fourth moment of \cref{eq:fourth}, the
likelihoods and the collision ratio of \cref{app:transfer}, and the
samplers. They also recompute stored data of the figures and of two
processor runs from their stored inputs.

\emph{Derivations.} The folder \texttt{verification} holds a Wolfram
Language notebook that repeats the derivations of the appendices and of
this Supplemental Material step by step, symbolically where possible and
with numerical examples otherwise.

\emph{Experiments and figures.} Each numerical experiment is one script
with fixed seeds in \texttt{experiments}, and its output is stored in
\texttt{results}. Each figure is drawn by one script in
\texttt{figure\_scripts} from stored arrays, so a figure can be redrawn
without repeating the calculation.

\emph{Processor data.} The folder \texttt{hardware\_runs} holds the
measured parity averages of every processor run of \cref{tab:runs},
together with the input strings and the compiled gate counts. Individual
bitstrings were not stored.

\end{document}